\documentclass[11pt,letterpaper]{article}
\usepackage[margin=1in]{geometry}
\usepackage[T1]{fontenc}
\usepackage[utf8]{inputenc}
\usepackage{lmodern,amsmath,amssymb,amsthm,mathtools,booktabs,array,graphicx}
\usepackage{xcolor,microtype,enumitem,float,collcell,siunitx,adjustbox,accsupp}
\usepackage{tikz}
\usetikzlibrary{arrows.meta,positioning,fit,backgrounds,calc}
\definecolor{qBlue}{HTML}{0072B2}
\definecolor{qRed}{HTML}{D55E00}
\definecolor{qGreen}{HTML}{009E73}
\definecolor{qAmber}{HTML}{E69F00}
\definecolor{qInk}{HTML}{4D4D4D}
\tikzset{
  qec diagram/.style={x=.062\linewidth,y=1cm,font=\sffamily\scriptsize,
    text=qInk,every node/.style={inner sep=1.4pt},line cap=round,line join=round},
  panel title/.style={anchor=west,font=\sffamily\bfseries\footnotesize,inner sep=0pt,text=black},
  detector/.style={circle,draw=qInk,fill=white,minimum size=4.5pt,inner sep=0pt,line width=.65pt},
  lit detector/.style={detector,fill=qInk},
  branch/.style={draw=qInk!80,line width=.7pt,-{Stealth[length=3.6pt,width=3.4pt]}},
  case box/.style={rounded corners=2pt,align=left,inner xsep=5pt,inner ysep=3pt},
  support box/.style={rounded corners=3pt,line width=.65pt},
  divider/.style={draw=qInk!24,line width=.45pt}
}

\pdftrailerid{}
\usepackage[numbers,sort&compress]{natbib}
\usepackage[hidelinks]{hyperref}
\hypersetup{pdftitle={Structural blind spots and certified logical risk in postselected quantum decoding},pdfauthor={Vicenzo Scavino Alfaro}}
\newcommand{\F}{\mathbb F_2}
\newcommand{\Prob}{\mathbb P}
\newcommand{\score}{\mathsf{pfail}}
\newcommand{\ext}{L_{\mathrm{ext}}}
\newcommand{\dc}{d_{\mathrm{circ}}}
\newcommand{\val}[1]{\csname q:#1\endcsname}
\newcommand{\figfile}[2]{\centering
  \ifcsname figureEdition@#2\endcsname
    \adjustbox{width=\linewidth,max totalheight=#1\textheight}{\csname figureEdition@#2\endcsname}%
  \else\includegraphics[width=\linewidth,height=#1\textheight,keepaspectratio]{figures/#2.pdf}\fi}
\newcommand{\vectorArtwork}[2]{\BeginAccSupp{method=escape,ActualText={#2}}%
  \includegraphics{figures/#1.pdf}\EndAccSupp{}}
\newcommand{\replaceFigureLine}[5]{\put(21,#1){\color{white}\rule{463bp}{#2bp}}%
  \put(22.52,#3){\color{qInk}\sffamily\fontsize{#4bp}{#4bp}\selectfont #5}}
\expandafter\def\csname figureEdition@fig4_hardware_willow_kunlun\endcsname{%
  \setlength{\unitlength}{1bp}\begin{picture}(500.4,730.8)
  \put(0,0){\vectorArtwork{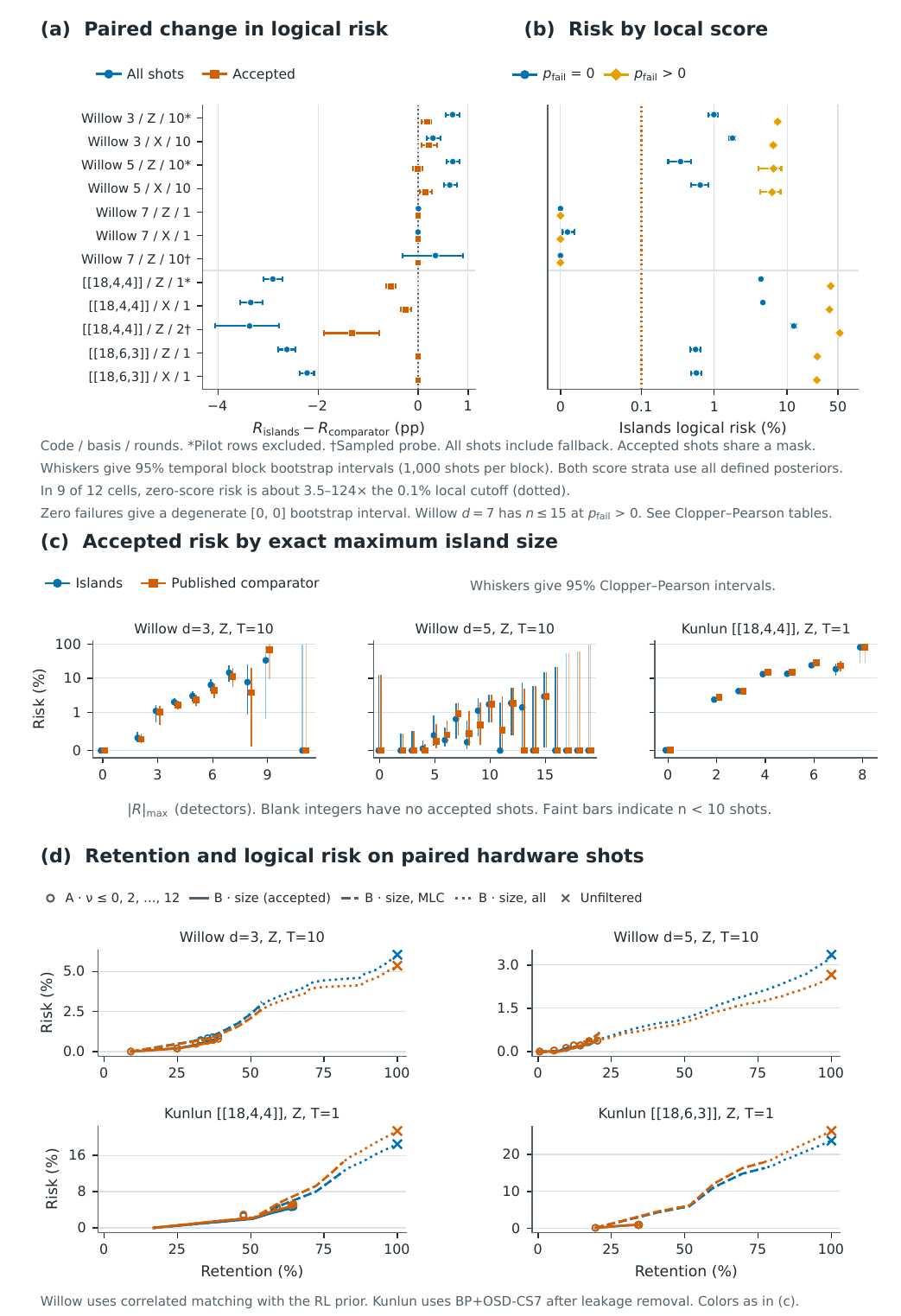}{Paired logical risk on Willow and Kunlun. Panel a shows the island minus comparator risk on all and on accepted shots. Panel b compares zero and positive local scores with 95 percent block intervals and a 0.1 percent reference. Panel c shows accepted risk by exact maximum island size with binomial intervals. Panel d shows both predictors along the retention curves. Exact values appear in Appendix D.}}
  \replaceFigureLine{477.4}{11.2}{480.65}{7.35}{Code / basis / rounds. *Initial shots excluded. \(\dagger\)Random subset. Full sample includes fallback. Accepted shots share a mask.}
  \replaceFigureLine{465.0}{11.2}{468.2}{7.25}{Whiskers show 95\% bootstrap intervals using 1,000 file positions per block. Panel (b) uses all defined posteriors.}
  \end{picture}}
\expandafter\def\csname figureEdition@fig5_rigor_numerico_escala\endcsname{%
  \setlength{\unitlength}{1bp}\begin{picture}(500.4,428.4)
  \put(0,0){\vectorArtwork{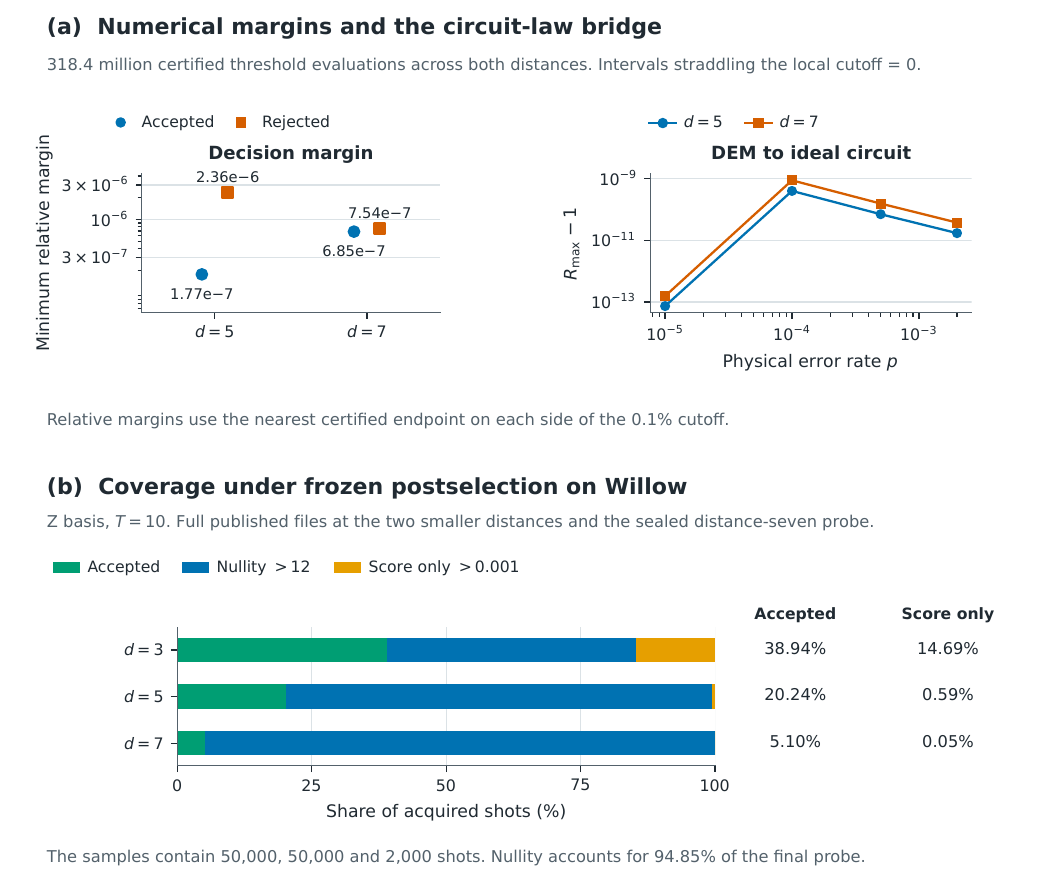}{Numerical precision and retention. Panel a shows the closest certified posterior margins on both sides of the selection cutoff and bounds on the likelihood ratio. Panel b partitions Willow shots by acceptance, excess nullity and excess score at distances three, five and seven.}}
  \replaceFigureLine{187.4}{14.7}{190.55}{10.5}{\bfseries (b) Retention under island postselection on Willow}
  \replaceFigureLine{172.3}{11.5}{174.65}{7.8}{\(Z\) basis, \(T=10\). Full files at distances three and five, random subset at seven.}
  \replaceFigureLine{11.1}{11.9}{13.75}{7.8}{Samples contain 50,000, 50,000 and 2,000 shots. At distance seven, 94.85\% exceed the nullity cap.}
  \end{picture}}
\newcommand{\celltab}{\small\setlength{\tabcolsep}{4pt}\renewcommand{\arraystretch}{1.14}}
\newcommand{\compacttab}{\footnotesize\setlength{\tabcolsep}{3pt}\renewcommand{\arraystretch}{1.04}}
\newtheorem{theorem}{Theorem}
\newtheorem{proposition}{Proposition}
\newtheorem{lemma}{Lemma}
\theoremstyle{remark}
\newtheorem{remark}{Remark}
\newcommand{\xval}[1]{\csname x:#1\endcsname}
\expandafter\def\csname x:bb72Blind\endcsname{98.7}
\expandafter\def\csname x:bbBlind\endcsname{77.8}
\expandafter\def\csname x:bbBoth\endcsname{4/4}
\expandafter\def\csname x:bbGroups\endcsname{5}
\expandafter\def\csname x:bbNew\endcsname{4.50}
\expandafter\def\csname x:bbRelaySafe\endcsname{11.1}
\expandafter\def\csname x:bbSafe\endcsname{2.4}
\expandafter\def\csname x:bbSmallN\endcsname{512}
\expandafter\def\csname x:bbSpeed\endcsname{7.13}
\expandafter\def\csname x:blindFloor\endcsname{98.2}
\expandafter\def\csname x:distanceCap\endcsname{132}
\expandafter\def\csname x:distanceHW\endcsname{102}
\expandafter\def\csname x:islandsBlind\endcsname{95.6}
\expandafter\def\csname x:kAll\endcsname{60/60}
\expandafter\def\csname x:kBlind\endcsname{98.2}
\expandafter\def\csname x:kDEM\endcsname{4.930}
\expandafter\def\csname x:kDiff\endcsname{-0.647}
\expandafter\def\csname x:kExact\endcsname{98.16}
\expandafter\def\csname x:kExteriorRequired\endcsname{46{,}345}
\expandafter\def\csname x:kHalf\endcsname{1.84}
\expandafter\def\csname x:kInterior\endcsname{5{,}622}
\expandafter\def\csname x:kIslandBase\endcsname{94.4}
\expandafter\def\csname x:kIslandBlind\endcsname{87.7}
\expandafter\def\csname x:kNZ\endcsname{51{,}917}
\expandafter\def\csname x:kPositiveRisk\endcsname{7.792}
\expandafter\def\csname x:kSelfBlind\endcsname{50{,}915}
\expandafter\def\csname x:kSelfErrors\endcsname{51{,}884}
\expandafter\def\csname x:kUnanimous\endcsname{51{,}967}
\expandafter\def\csname x:kUnionBase\endcsname{99.52}
\expandafter\def\csname x:kZeroRisk\endcsname{3.301}
\expandafter\def\csname x:kunlunN\endcsname{298{,}109}
\expandafter\def\csname x:oldL\endcsname{5/5}
\expandafter\def\csname x:oldR\endcsname{8/8}
\expandafter\def\csname x:pBand\endcsname{4.48\times10^{-19}}
\expandafter\def\csname x:pBicycle\endcsname{9.31\times10^{-16}}
\expandafter\def\csname x:pKunlun\endcsname{1.13\times10^{-1104}}
\expandafter\def\csname x:pWillow\endcsname{7.79\times10^{-89}}
\expandafter\def\csname x:shots\endcsname{648{,}109}
\expandafter\def\csname x:smallE\endcsname{12.0}
\expandafter\def\csname x:smallER\endcsname{4.33}
\expandafter\def\csname x:smallL\endcsname{5.20}
\expandafter\def\csname x:smallR\endcsname{5.33}
\expandafter\def\csname x:wBlind\endcsname{99.7}
\expandafter\def\csname x:wDEM\endcsname{0.531}
\expandafter\def\csname x:wDiff\endcsname{0.363}
\expandafter\def\csname x:wDistinct\endcsname{44{,}377}
\expandafter\def\csname x:wEighty\endcsname{3.91}
\expandafter\def\csname x:wExact\endcsname{99.72}
\expandafter\def\csname x:wExteriorRequired\endcsname{4{,}881}
\expandafter\def\csname x:wHalf\endcsname{13.25}
\expandafter\def\csname x:wHalfHigh\endcsname{57.94}
\expandafter\def\csname x:wHalfLow\endcsname{6.38}
\expandafter\def\csname x:wInterior\endcsname{1{,}271}
\expandafter\def\csname x:wIslandBase\endcsname{98.3}
\expandafter\def\csname x:wN\endcsname{50{,}000}
\expandafter\def\csname x:wNZ\endcsname{6{,}151}
\expandafter\def\csname x:wNinety\endcsname{2.20}
\expandafter\def\csname x:wPositiveRisk\endcsname{0.996}
\expandafter\def\csname x:wSafeHi\endcsname{39}
\expandafter\def\csname x:wSafeLo\endcsname{37}
\expandafter\def\csname x:wSelfBlind\endcsname{7{,}201}
\expandafter\def\csname x:wSelfErrors\endcsname{7{,}230}
\expandafter\def\csname x:wSevenBlind\endcsname{98.7}
\expandafter\def\csname x:wUnanimous\endcsname{6{,}152}
\expandafter\def\csname x:wUnionBase\endcsname{99.97}
\expandafter\def\csname x:wZeroRisk\endcsname{0.374}
\expandafter\def\csname x:we\endcsname{4}
\expandafter\def\csname x:willowN\endcsname{350{,}000}
\expandafter\def\csname x:wl\endcsname{53}
\expandafter\def\csname x:xCut\endcsname{2{,}841}
\expandafter\def\csname x:xDistinct\endcsname{693}
\expandafter\def\csname x:xTies\endcsname{9{,}172}
\expandafter\def\csname x:xg\endcsname{0.890}
\expandafter\def\csname x:xm\endcsname{1.061}
\expandafter\def\csname q:above\endcsname{9}
\expandafter\def\csname q:band\endcsname{1,080}
\expandafter\def\csname q:bbsmall\endcsname{6}
\expandafter\def\csname q:bootseed\endcsname{420261}
\expandafter\def\csname q:calls\endcsname{318,404,366}
\expandafter\def\csname q:cap\endcsname{12}
\expandafter\def\csname q:census\endcsname{1,827,573}
\expandafter\def\csname q:centers\endcsname{30}
\expandafter\def\csname q:controls\endcsname{28}
\expandafter\def\csname q:deltaA\endcsname{0.999524760}
\expandafter\def\csname q:deltaB\endcsname{0.998100518}
\expandafter\def\csname q:exact\endcsname{768}
\expandafter\def\csname q:excluded\endcsname{46}
\expandafter\def\csname q:exhi\endcsname{12.385}
\expandafter\def\csname q:exlo\endcsname{0.345}
\expandafter\def\csname q:factor\endcsname{25.88}
\expandafter\def\csname q:fourcp\endcsname{39.8}
\expandafter\def\csname q:gainhi\endcsname{1.26}
\expandafter\def\csname q:gainlo\endcsname{799.7}
\expandafter\def\csname q:globalmin\endcsname{6}
\expandafter\def\csname q:heavy\endcsname{7.220568}
\expandafter\def\csname q:high\endcsname{11}
\expandafter\def\csname q:ib\endcsname{20}
\expandafter\def\csname q:ii\endcsname{38}
\expandafter\def\csname q:inside\endcsname{1,3,13,24,25}
\expandafter\def\csname q:k4Z1diff\endcsname{5}
\expandafter\def\csname q:k6X1diff\endcsname{1}
\expandafter\def\csname q:kb\endcsname{85}
\expandafter\def\csname q:kc\endcsname{307}
\expandafter\def\csname q:kd\endcsname{-0.540}
\expandafter\def\csname q:ki\endcsname{[-0.632, -0.451]}
\expandafter\def\csname q:kp\endcsname{1.39}
\expandafter\def\csname q:kshare\endcsname{87.71}
\expandafter\def\csname q:kunlun\endcsname{298,109}
\expandafter\def\csname q:large\endcsname{4,032}
\expandafter\def\csname q:local\endcsname{8}
\expandafter\def\csname q:low\endcsname{9}
\expandafter\def\csname q:margin\endcsname{1.77}
\expandafter\def\csname q:maxnu\endcsname{88}
\expandafter\def\csname q:middle\endcsname{91}
\expandafter\def\csname q:minnu\endcsname{15}
\expandafter\def\csname q:multiple\endcsname{43.8}
\expandafter\def\csname q:new\endcsname{15.7}
\expandafter\def\csname q:nprobe\endcsname{2,000}
\expandafter\def\csname q:old\endcsname{43.6}
\expandafter\def\csname q:outer\endcsname{156}
\expandafter\def\csname q:outside\endcsname{0,3,11,24}
\expandafter\def\csname q:pairs\endcsname{58}
\expandafter\def\csname q:physical\endcsname{55,78,172,211,214,308}
\expandafter\def\csname q:pilot\endcsname{448}
\expandafter\def\csname q:pilotKfour\endcsname{128}
\expandafter\def\csname q:pilotWfive\endcsname{64}
\expandafter\def\csname q:pilotWthree\endcsname{256}
\expandafter\def\csname q:probeseed\endcsname{42026}
\expandafter\def\csname q:projA\endcsname{0.786318}
\expandafter\def\csname q:projB\endcsname{0.036119}
\expandafter\def\csname q:ranks\endcsname{283,454}
\expandafter\def\csname q:rejected\endcsname{1,897}
\expandafter\def\csname q:reps\endcsname{10,000}
\expandafter\def\csname q:retained\endcsname{35,029}
\expandafter\def\csname q:risk\endcsname{8.113364}
\expandafter\def\csname q:rrmax\endcsname{0.275}
\expandafter\def\csname q:rrmin\endcsname{0.021}
\expandafter\def\csname q:sep0\endcsname{5.56333}
\expandafter\def\csname q:sep1\endcsname{5.55829}
\expandafter\def\csname q:sep2\endcsname{2.90216}
\expandafter\def\csname q:sizehi\endcsname{69.5}
\expandafter\def\csname q:sizelo\endcsname{78.5}
\expandafter\def\csname q:small\endcsname{2,988}
\expandafter\def\csname q:speed\endcsname{63.9}
\expandafter\def\csname q:straddle\endcsname{0}
\expandafter\def\csname q:tail\endcsname{1.86865}
\expandafter\def\csname q:tailnine\endcsname{1.526}
\expandafter\def\csname q:ticks\endcsname{3}
\expandafter\def\csname q:total\endcsname{600,109}
\expandafter\def\csname q:w3Z10coverage\endcsname{38.94}
\expandafter\def\csname q:w5Z10coverage\endcsname{20.24}
\expandafter\def\csname q:w7Z10coverage\endcsname{5.10}
\expandafter\def\csname q:willow\endcsname{302,000}
\expandafter\def\csname q:wrong\endcsname{0,1,3,6}
\expandafter\def\csname q:wshare\endcsname{95.61}
\title{\Large\bfseries Structural blind spots and certified logical risk in postselected quantum decoding}

\author{Vicenzo Scavino Alfaro\\[-1pt]\small Independent Researcher, Lima, Peru}
\date{}
\begin{document}
\maketitle
\begin{abstract}
A local decoder can assign zero error probability to a wrong logical prediction. At fixed syndrome, the interior class is unique exactly when \(\ker H_U\subseteq\ker L_U\). Minimum fault weights determine the low-noise limit of conditional failure. Canonical recomposition gives simultaneous risk bounds for multiple local solvers. In three-round surface memory, \(R_5/R_7\ge2.90\) at equal acceptance for three rules at \(p=0.0005\). We study standard predictors on \(\xval{shots}\) hardware shots and island decoding on \(\val{total}\). On Willow and Kunlun, respectively, zero scores covered \(\xval{wIslandBase}\%\) and \(\xval{kIslandBase}\%\) of accepted shots and \(\xval{islandsBlind}\%\) and \(\xval{kIslandBlind}\%\) of accepted failures. At \(90\%\) Lee retention, LSD clusters were unanimous on \(\xval{wUnionBase}\%\) and \(\xval{kUnionBase}\%\) of retained shots, including \(\xval{wBlind}\%\) of Google-RL errors and \(\xval{kBlind}\%\) of BP+OSD-CS-7 errors. On both processors, observed island risk at zero score exceeded the local cutoff. Unanimous failures persisted under matched noise. At half retention on distance-seven Willow, the matching gap reduced Google-RL risk \(\xval{wHalf}\)-fold (95\% CI \([\xval{wHalfLow}, \xval{wHalfHigh}]\), \(\xval{wl}\) versus \(\xval{we}\) errors) relative to Lee. In simulated BB144 at \(p=0.0055\) and \(90\%\) retention, BP+LSD retained 16 errors with selective gap scoring, 18 with full gap scoring and 81 with Lee's score. Scoring only the least confident fifth cut processing time per incoming shot by a factor of \(\xval{bbSpeed}\) relative to full scoring.
\end{abstract}

\section{Introduction}\label{sec:intro}
Suppose no detector fires. A fault-free shot produces that record, but so can a chain of faults that flips an encoded bit. An island decoder opens no search regions and accepts the same prediction for both. In heralded state preparation a discarded shot costs another attempt, while an accepted logical error can pass to the next operation. How many shots does the decoder keep, and how often is it wrong on those shots?

The syndrome \(s\) records which detectors fired. The decoder grows its search regions from those detectors. Write \(U=U(s)\) for the fault labels searched, \(H_U\) for their detector map and \(L_U\) for their logical map. A solution \(y\) to \(H_Uy=s\) establishes that an interior explanation exists. All such explanations form \(y+\ker H_U\) \citep{gottesman,dennis,fowler}. For maximum-likelihood class (MLC) decoding, \(\score\) is the largest local posterior error probability, or zero if no island forms. With a positive prior on every feasible interior history, the exact score satisfies
\[
 \score=0\quad\Longleftrightarrow\quad \ker H_U\subseteq\ker L_U .
\]
All interior explanations then agree on the logical bits. Wolanski and Barber use the equivalent row-space test for unambiguous clusters \citep{ambiguity}. In forced-gap decoding, an apparent infinite gap can arise when searches for an alternative fail to converge \citep{wills}. Confidence scores of both kinds inform postselection and logical-error mitigation \citep{lee,hillmann,meister,smith}. We call an accepted syndrome with exact local agreement a \emph{structural blind spot}. Every error there involves a fault outside \(U(s)\).

Small-set-flip (SSF) decoding on expander codes has rigorous random-error bounds \citep{fawzi}. In one noisy SSF round, an exact decomposition into compatible fault histories bounds the risk after selection \citep{first}. A fault in a multi-round circuit can touch detectors in different rounds, and different faults can cancel at a detector. We keep every detector reached during island growth and every detector touched by a fault, even where flips cancel. We prove that replaying the labelled faults in each connected piece separately reproduces the full prediction and acceptance decision. Solvers that use only the information on their own islands can therefore reuse the catalogue (Table~\ref{tab:papers}).

\begin{table}[!htbp]

\centering\small\setlength{\tabcolsep}{4pt}\renewcommand{\arraystretch}{1.10}
\begin{tabular}{@{}>{\raggedright\arraybackslash}p{.18\linewidth}>{\raggedright\arraybackslash}p{.37\linewidth}>{\raggedright\arraybackslash}p{.39\linewidth}@{}}
\toprule & Prior one-round SSF work \citep{first} & This work\\ \midrule
Model \& rounds & One noisy SSF round, with data and readout faults and an ideal terminal test. & Multi-round labelled detector model, including hyperedges, silent faults and several logical bits.\\
Outer locality \& solvers & Adaptive-support bijection for deterministic SSF (Theorem 4), with exact family resummation (Proposition 8). & Separated pieces reproduce multi-round growth. Local solvers reuse the catalogue for their own predictions and acceptance decisions.\\
Blind-spot theory & The terminal syndrome and logical character identify silent logical failure. & Full-circuit class minima give the low-noise exponent at zero score. Selected checks bound the risk at finite noise.\\
Tail treatment & A finite completeness criterion (Lemma 30) and component bounds sharpen coverage. Unclassified mass enters the bilateral interval at unit cost. & Bounds on accompanying faults and currents at both patch boundaries constrain heavy accepted failures.\\
Numerical rigor & Exact combinatorial identities and bilateral probability bounds for the specified experiment. & Directed rounding resolves surface-code selection decisions. Likelihood ratios relate the two noise laws.\\
Experimental validation & Model calculations for the one-round SSF experiment. & Paired hardware outcomes, active-cluster rank tests and comparisons with samples from the same noise models.\\
\bottomrule
\end{tabular}
\caption{From one noisy round of SSF to postselection on multi-round detector histories.}\label{tab:papers}
\end{table}

Rare-event splitting, Markov chains and dynamical subset sampling estimate logical error rates when direct sampling sees few failures \citep{bravyivargo,mayer,haruna,heussen}. Section~\ref{sec:architecture} bounds the risk left unresolved by a finite catalogue. Section~\ref{sec:blind} follows a single syndrome to its competing logical outcomes, and Section~\ref{sec:heavy} combines contributions to compare two surface-code distances at equal acceptance. Section~\ref{sec:hardware} measures risk and retention on hardware, then tests the same algebraic diagnostic on the active clusters of standard decoders and on samples from their noise models. Section~\ref{sec:discussion} considers extensions.

\section{Exact recomposition for multiple local solvers}\label{sec:architecture}
\begin{figure}[htbp]
\figfile{.77}{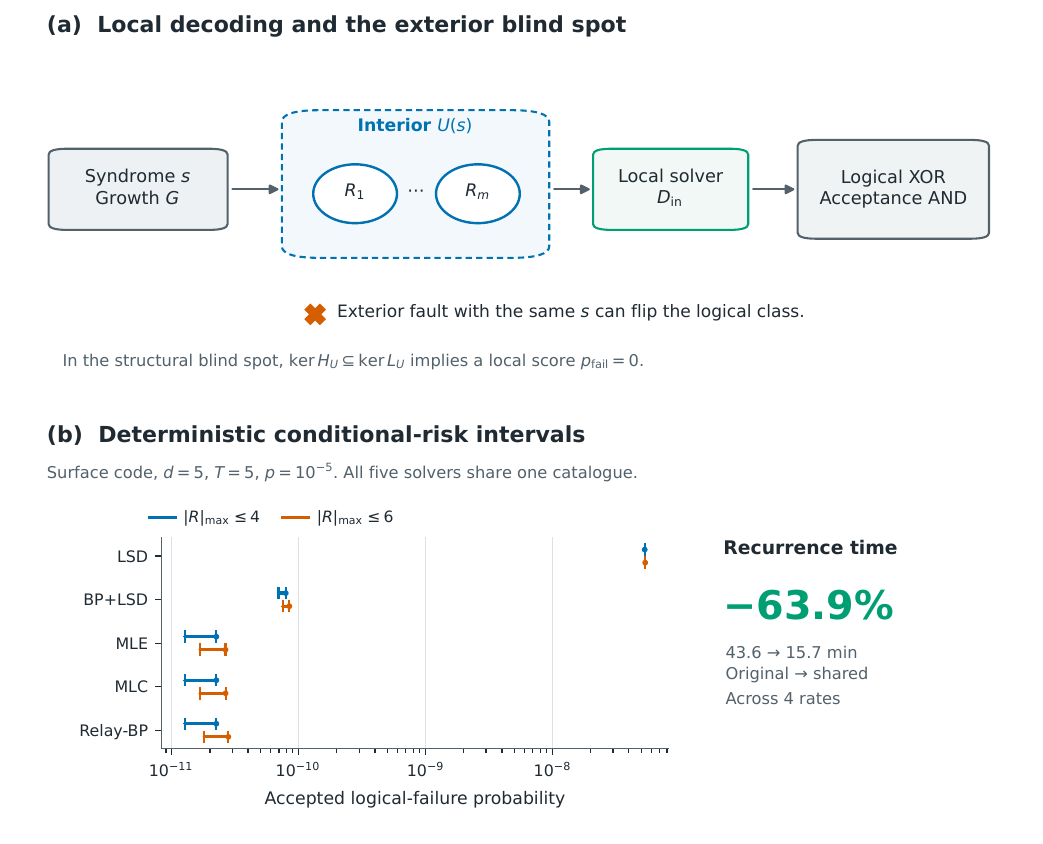}
\caption{(a) Detector growth and the exterior faults that can change the logical class at fixed syndrome. (b) Conditional logical-failure intervals for five solvers on the \(d=5,T=5\) surface circuit at \(p=10^{-5}\). The inset gives recurrence time across four rates.}\label{fig:arch}
\end{figure}

The decoder in Figure~\ref{fig:arch}(a) needs only the syndrome to make a prediction. Counting its failures also requires the physical fault labels, since histories with the same syndrome may have different logical outcomes.
\subsection{A circuit experiment as a labelled binary model}
A finite detector error model (DEM) specifies detectors \(D\), mechanism labels \(E\) and \(k\) logical bits with class space \(\mathcal L=\F^k\). Mechanism \(e\) flips detectors \(\partial e\subseteq D\) and contributes mark \(\ell_e\in\mathcal L\). A history \(x\subseteq E\) has syndrome \(Hx=\bigoplus_{e\in x}\partial e\), mark \(Lx=\bigoplus_{e\in x}\ell_e\) and probability \(\prod_{e\in x}p_e\prod_{e\notin x}(1-p_e)\) under independent faults. We write \(d,T,p\) for code distance, number of measurement rounds and physical error probability.

Columns can connect successive rounds, preparation and terminal readout. Stim derives these flips from noisy stabilizer circuits \citep{stim}. Spacetime codes express related constraints as stabilizer checks \citep{spacetime}, and fault-path propagation gives exact output probabilities for Clifford circuits with separable paths \citep{janardan}. A projection onto one sector uses the joint marginal of its detectors and logical bits. In a coupled \(X,Z\) model, a shared fault retains both marks and their correlations \citep{maan}.

Visible labels \(E_+\) touch detectors. Silent labels \(E_0\) touch none but may flip a logical bit. The growth graph \(G_D\) joins detectors sharing a column, with all hyperedges retained in \(H\). Growth also underlies union--find decoding of topological and quantum low-density parity-check (qLDPC) codes \citep{uf,ufldpc}, with a finite-threshold proof in the topological setting \citep{yoshida}. Here the growth rule returns disjoint detector regions \(R_i\) with union \(D_g(s)\). Each solver receives its island's growth record and the visible columns \(U_i=\{e\in E_+:\partial e\subseteq R_i\}\). When counting full histories, we convolve the silent marks once. The searched columns are \(U(s)=\bigcup_i U_i\), and the nullity \(\nu_i=\dim_{\F}\ker H_{U_i}\) counts independent internal fault combinations with zero detector signature.

Each solver returns a syndrome-matching correction, a logical prediction and an acceptance bit, with a specified local fallback. Predictions add by exclusive OR (XOR). A block accepts if all islands accept, including for an empty family. Rejected shots keep their predictions. Each decision uses only its island record and fixed calibration, including any tie seed. Belief propagation with ordered-statistics decoding (BP+OSD), belief matching, belief find \citep{roffe,belief} and BP with ordered Tanner forests \citep{demarti} all use reliability information. Globally computed reliabilities require a separate factorization across pieces.

\subsection{When island growth separates}
The synchronous growth rule starts from lit detectors (those with syndrome bit one). In each tick, detectors in active regions increment the counters of their incident labels. A label is admitted at \(\max(2,|\partial e|)\) increments, and all touched regions merge in that update. A region with a solvable restricted syndrome stops emitting. If it merges with an active neighbour, solvability is tested on the merged region. Growth ends when all regions are inactive, at which point the solver receives the internal closure of each region. Isolated replay uses the same ambient incidence, including unary boundary columns, the same tie choices and the same solvability tests. Appendix~\ref{app:proof} proves equality of the resulting local records.

For visible faults \(f\), define
\begin{equation}
Y(f)=D_g(Hf)\ \cup\!\!\bigcup_{e\in f}\partial e .\label{eq:enriched}
\end{equation}
The second term keeps the endpoints of occupied faults even when their detector flips cancel. Two supports are compatible if they are disjoint and no ambient edge joins them. A \emph{decoration} is a nonempty set of labelled visible faults with connected \(Y\) in isolation, together with the resulting decoder records. Different decorations may share a support. \emph{Restriction} means that replaying a component of \(G_D[Y(f)]\) alone reproduces its records. \emph{Union} means that compatible components run together reproduce their combined records.

\begin{figure}[!htbp]
\centering
\begin{tikzpicture}[qec diagram]
  \path[use as bounding box] (0,0) rectangle (16,3.44);
  \draw[divider] (7.90,.07) -- (7.90,3.37);
  \node[panel title] at (.05,3.24) {(a) Enriched support \(Y(f)\)};
  \node[panel title] at (8.18,3.24) {(b) Shared recurrence step};
  \draw[support box,draw=qBlue!75,fill=qBlue!6] (.29,1.73) rectangle (2.31,2.89);
  \draw[support box,draw=qGreen!75!black,fill=qGreen!7] (4.44,1.73) rectangle (6.46,2.89);
  \node[text=qBlue!75!black] at (1.30,2.66) {\(\gamma_1\)};
  \node[text=qGreen!60!black] at (5.45,2.66) {\(\gamma_2\)};
  \draw[qInk!52,line width=.7pt] (1.84,2.12) -- (3.37,2.12) -- (4.94,2.12);
  \draw[qBlue,line width=1.5pt] (.78,2.12) -- (1.84,2.12);
  \draw[qGreen!82!black,line width=1.5pt] (4.94,2.12) -- (6.00,2.12);
  \foreach \x in {.78,1.84,4.94,6.00}{\node[lit detector] at (\x,2.12) {};}
  \node[detector] at (3.37,2.12) {};
  \node[anchor=west] at (6.60,2.12) {\(G_D\)};
  \node[anchor=west,inner sep=0pt] at (.30,1.34) {Separate history with two unary faults at \(d\)};
  \draw[qRed,line width=1.35pt] (.48,.66) -- (1.44,.66) -- (2.40,.66);
  \foreach \x in {.48,2.40}{\draw[qRed,line width=1.1pt] (\x,.55) -- (\x,.77);}
  \node[detector] at (1.44,.66) {};
  \node[below] at (1.44,.54) {\(d\) off};
  \node[above] at (.91,.66) {\(e_1\)};
  \node[above] at (1.99,.66) {\(e_2\)};
  \node[anchor=west,align=left] at (2.83,.68)
    {\(Hf=0,\quad D_g(Hf)=\varnothing\)\\[2pt]\(Y(f)=\{d\}\)};
  \node[case box,draw=qInk!55,fill=qInk!4] (pivot) at (9.22,1.83) {Pivot \(v\in S\)};
  \node[case box,anchor=west,draw=qBlue!62,fill=qBlue!5] (vacant) at (11.18,2.47)
    {Leave \(v\) empty\\[2pt]\(S\setminus\{v\}\)};
  \node[case box,anchor=west,draw=qGreen!65!black,fill=qGreen!6] (place) at (11.18,1.22)
    {Place \(\gamma\) with \(v\in V_\gamma\)\\[2pt]\(S\setminus N[V_\gamma]\)};
  \draw[branch] (pivot.east) -- ++(.32,0) |- (vacant.west);
  \draw[branch] (pivot.east) -- ++(.32,0) |- (place.west);
  \node[anchor=west,inner sep=0pt] at (8.43,.34)
    {All local solvers use these same branches.};
\end{tikzpicture}
\caption{Counting histories at a detector. The shaded supports are compatible in \(G_D\) (Theorem~\ref{thm:recompose}). The two unary faults cancel at the detector. Their shared endpoint remains in \(Y(f)\). Choosing a decoration removes its closed neighbourhood from the remaining search for every solver (Proposition~\ref{prop:bilateral}).}\label{fig:tikz_recompose}
\end{figure}
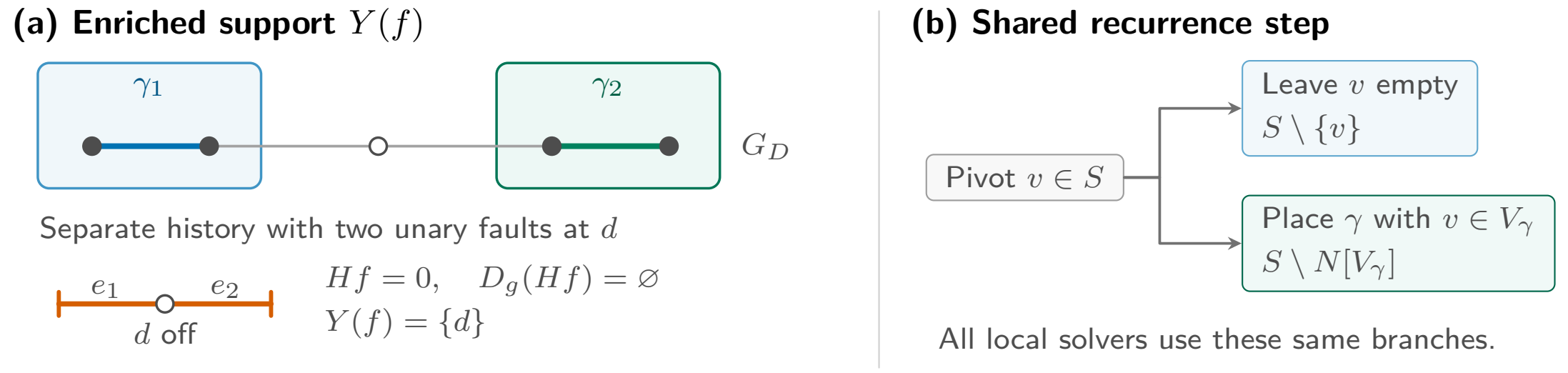

\begin{theorem}[Canonical recomposition]\label{thm:recompose}
Assume restriction, union, coverage of all lit detectors, valid local corrections, and solver predictions and acceptance bits determined by the declared records. Then every history corresponds bijectively to an unordered family of compatible visible decorations and a subset of silent labels. For each admitted solver, the residual logical mark is the XOR of the individual residuals and the active silent marks. Acceptance is the product of the local decisions.
\end{theorem}
\begin{samepage}
Figure~\ref{fig:tikz_recompose} shows how \(Y(f)\) distinguishes a cancelling fault pair from the fault-free history and how compatible supports enter the recurrence. Modular decoding also combines corrections by XOR \citep{modular}. For erasures, a known erased support can be split at its articulation points \citep{yao}. Here the occupied visible faults determine which endpoints enter \(Y(f)\).\par
\end{samepage}

\subsection{One recurrence, several risks}
Let \(A\) denote acceptance and \(B=\{Lx\ne\hat c(Hx)\}\) failure of the predicted logical class \(\hat c\). A catalogue, with exact multiplicities, covers a history whenever it contains all its visible components, even if their total weight exceeds the individual cutoff. Write \(Q\) for covered probability and \(\varepsilon=1-Q\) for the deficit. For a given solver the covered masses of acceptance, accepted failure and all-shot failure are \(b,a,f_{\rm cov}\), respectively.
\begin{proposition}[Simultaneous bilateral certificates]\label{prop:bilateral}
The same catalogue recurrence gives the following three unconditional enclosures for every solver, for all \(b\ge0\) and all product probabilities \(p_e\in[0,1]\):
\[
 \Prob(B)\in[f_{\rm cov},f_{\rm cov}+\varepsilon],\quad
 \Prob(A)\in[b,b+\varepsilon],\quad
 \Prob(A\cap B)\in[a,a+\varepsilon].
\]
If \(b>0\), then \(\Prob(A)>0\) and the conditional risk satisfies
\begin{equation}
 R=\Prob(B\mid A)\in
 \left[\frac{a}{b+\varepsilon},\frac{a+\varepsilon}{b+\varepsilon}\right].
 \label{eq:band}
\end{equation}
The class convolution allows arbitrary finite \(k\), with up to \(2^k\) logical classes.
\end{proposition}

The endpoints of Eq.~\eqref{eq:band} assign all uncovered histories to accepted successes or to accepted failures, respectively. For \(b>0\) the interval has width \(\varepsilon/(b+\varepsilon)\). To count the covered histories, the recurrence leaves a detector empty or places one decoration there and continues outside its closed neighbourhood. It accumulates each solver's residual classes before and after selection. This is algebraic model counting on a smooth deterministic decomposable representation \citep{kimmig}, with inactive-label factors given in Appendix~\ref{app:proof}. The finite sum is exact. Polymer criteria control truncations of partition functions \citep{kp,mann}, and coherent-noise threshold proofs sum configurations disconnected from a chosen cluster \citep{han,tamiya}.

The five solvers in Figure~\ref{fig:arch} are localized statistics decoding (LSD), local BP followed by LSD, maximum-likelihood explanation (MLE), MLC and local Relay-BP \citep{hillmann,relay}. MLE selects a most likely history, whereas MLC sums histories with the same logical class \citep{caoml}. Sharing the recurrence reduces time spent in that step from \val{old} to \val{new} minutes (\val{speed}\%). The full benchmark took 48.2 minutes, down from 75.0, and gave the same risk intervals.

The \([[10,4,2]]\) hypergraph-product code (HGP10), built by pairing the parity-check row \([1\;1\;1]\) with itself, is small enough to compute the full logical-class distribution. Three rounds yield 12 \(Z\) detectors and four logical \(Z\) observables, hence 16 logical classes. Its 64 visible mechanisms include ten degree-three hyperedges. All \val{exact} intervals from the recurrence contain their corresponding exact probabilities.

In the three-round distance-five and distance-seven surface catalogues, \val{straddle} of \val{calls} posterior intervals straddled the \(0.1\%\) cutoff. The smallest relative margin was about \(\val{margin}\times10^{-7}\). For those circuits across four physical rates, the likelihood ratio from the implemented DEM to the \emph{ideal circuit law}, the exact Pauli-channel distribution of the specified noisy circuit, has upper bound \(R_{\max}\) with \(R_{\max}-1<10^{-9}\) (Figure~\ref{fig:scale}(a) and Appendix~\ref{app:numeric}). With the selection decision resolved, the remaining question is which physical histories can overturn a locally certain prediction.

\section{Logical risk at a local blind spot}\label{sec:blind}
\begin{figure}[htbp]
\figfile{.79}{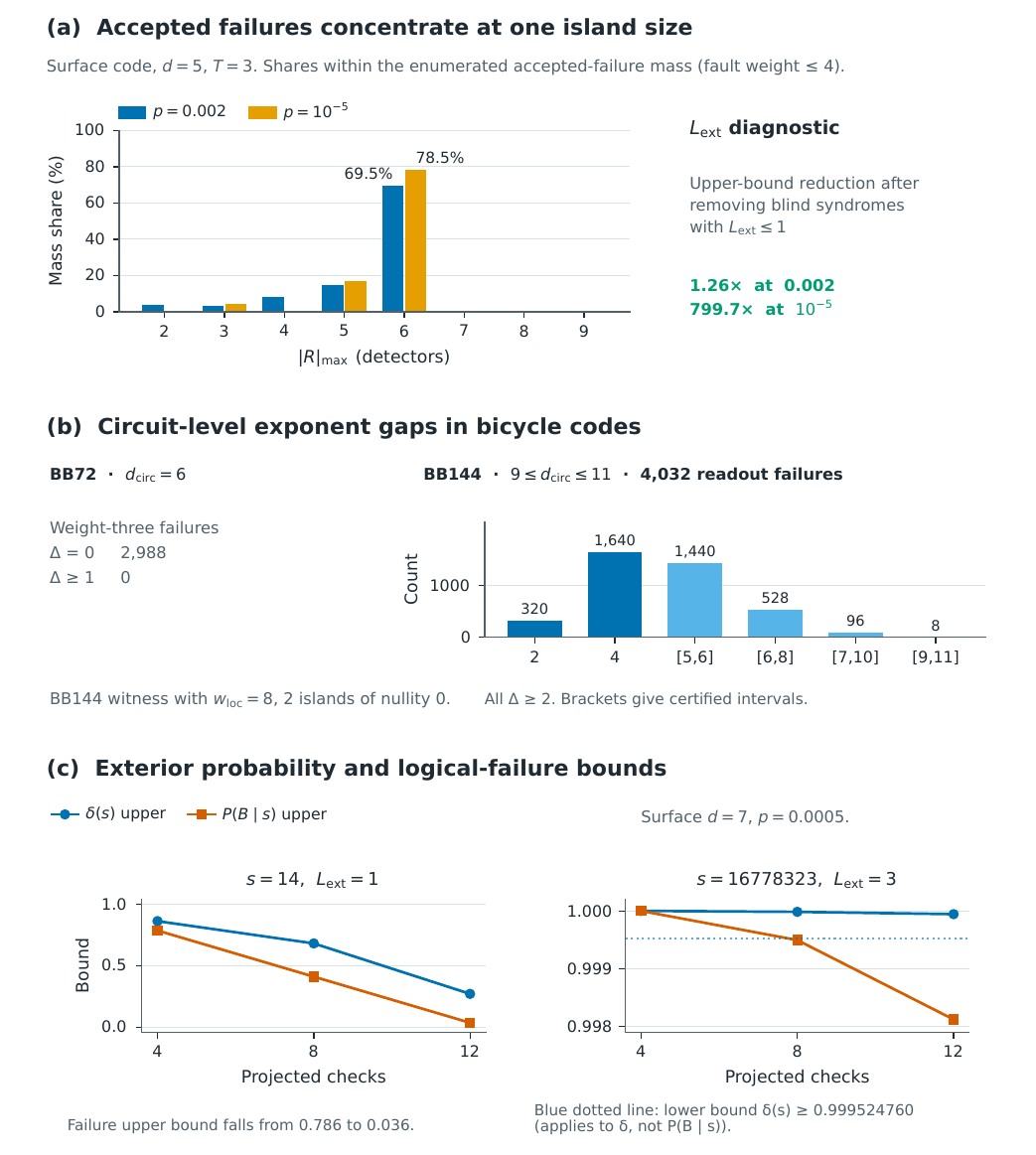}
\caption{(a) Accepted-failure mass by maximum island size in the distance-five catalogue. (b) Circuit-level exponent gaps for labelled bicycle-code histories. (c) Probability ceilings from nested check projections. The blue dotted line bounds \(\delta\) from below for the right-hand syndrome.}\label{fig:blind}
\end{figure}

Fix a syndrome \(s\) that the island decoder accepts. A history confined to the searched columns can fail only if those columns admit a competing logical class. A history using an exterior fault can reproduce \(s\) even when the interior class is unique (Figure~\ref{fig:blind}).

\subsection{Interior and exterior histories}
For a syndrome of positive probability, define \(E_{\rm supp}(s)=\{x:x\subseteq U(s)\}\) and \(\delta(s)=\Prob(E_{\rm supp}(s)^c\mid Hx=s)\). This exterior probability includes histories with the correct logical class. When the interior mass \(a_s=\Prob(Hx=s,x\subseteq U)>0\), the physical product weights on each island's solutions give a normalized class distribution \(\pi_i\). The interior block failure probability is \(q_{\rm XOR}(s)=1-(\pi_1*\cdots*\pi_m)(\hat c)\), with the identity mass for the empty convolution.

Selection uses the calibration weights \(Z_{i,c}\) of class \(c\) on island \(i\). The local score is \(q_i^{\rm cal}=1-\max_c Z_{i,c}/\sum_{c'}Z_{i,c'}\), and \(\score=\max_i q_i^{\rm cal}\), or zero for an empty family. This maximum generally differs from the block's XOR failure probability even at matched calibration and evaluation rates.
Conditioning on whether the entire history lies inside \(U(s)\) gives
\begin{equation}
\Prob(B\mid s)=(1-\delta(s))q_{\rm XOR}(s)
 +\delta(s)\Prob(B\mid s,E_{\rm supp}(s)^c).\label{eq:mix}
\end{equation}
Terms with zero conditioning mass are omitted. At a blind spot the first term vanishes. The second counts only those exterior histories that change the predicted class.

\subsection{Geometry of accepted failure}
Let \( |R|_{\max}=\max_i |R_i|\in\{0,\ldots,|D|\}\) count the detectors in the largest island, with zero for an empty list. Among accepted failures through weight four in the \(d=5,T=3\) surface \(Z\) circuit, islands of maximum size six carry \val{sizehi}\% of the failure mass at \(p=0.002\) and \val{sizelo}\% at \(10^{-5}\). Even a single lit boundary detector can grow into a region of this size, where one exterior mechanism may complete a logical explanation (Figure~\ref{fig:blind}(a)).

Define the exterior distance by
\begin{equation}
\ext(s)=\min_{Hh=0,\,Lh\ne0}|h\setminus U(s)| .\label{eq:lext}
\end{equation}
Here each exterior column has unit cost, and the minimum of an empty set is \(+\infty\). Taking the symmetric difference with an interior solution \(Hy=s\) turns a history at \(s\) into a zero-syndrome cycle and preserves its exterior labels. At a blind spot, \(\ext(s)\) is therefore the fewest exterior columns in any failing history. Vetoing blind shots with \(\ext\le1\) tightens the \(d=5\) risk ceiling by factors of \val{gainlo} at \(10^{-5}\) and \val{gainhi} at \(0.002\), at the acceptance of the modified rule. Cluster-growth scores, extra-cluster distances and surviving-distance bounds also use geometry to rank outcomes \citep{meister,kishi,smith}.

\subsection{Class minima at fixed syndrome}
The low-noise exponent depends on total history weight. Let \(w_s(c)=\min\{|x|:Hx=s,Lx=c\}\), taking an empty minimum as \(+\infty\). The least interior and global weights are \(w_{\rm loc}=\min\{|y|:y\subseteq U,Hy=s\}\) and \(g=\min_c w_s(c)\). A cycle of nonzero class \(c\) has minimum weight \(d(c)=w_0(c)\), giving circuit distance \(\dc=\min_{c\ne0}d(c)\). At an accepted blind syndrome, the lightest correct and failing histories have weights \(C=w_s(\hat c)\) and \(F=w_{\rm ext,fail}=\min_{c\ne\hat c}w_s(c)\). Hence \(g=\min(C,F)\) and
\begin{equation}
\Delta=F-g=\max(0,F-C).\label{eq:gap}
\end{equation}
\begin{theorem}[Structural blind spot and limiting risk]\label{thm:blind-risk}
For local MLC, fix an accepted syndrome with a feasible interior solution and positive calibration weight on every interior solution of \(H_Uy=s\). Then \(\score=0\) if and only if \(\ker H_U\subseteq\ker L_U\). At such a syndrome all failing histories use exterior labels. Keep the decoder, its support and its prediction fixed as \(p\downarrow0\), with independent faults of rates \(p_e=\kappa_e p+O(p^2)\), \(\kappa_e>0\). If \(F<C\), conditional failure tends to one. If \(F=C\), it tends to \(a_F/(a_F+a_C)\in(0,1)\), where \(a_F,a_C\) are the total leading weights of minimum failing and correct histories. If \(C<F<\infty\), it is asymptotic to \((a_F/a_C)p^{F-C}\). If \(F=\infty\), it is zero.
\end{theorem}
With different calibration and physical rates, the criterion applies if both laws give every interior solution positive weight. For common deterministic labels, shift the syndrome and logical mark by their fixed contributions and test the free columns. Table~\ref{tab:blindlimits} gives an example of each finite case.

\begin{lemma}[Exterior gap]\label{lem:exterior-gap}
At an accepted blind syndrome, \(F+C\ge\dc\) and \(\Delta\ge\max(0,\dc-2C)\ge\max(0,\dc-2w_{\rm loc})\). A uniform bound \(w_{\rm loc}\le W\) therefore gives \(\Delta\ge\max(0,\dc-2W)\) throughout that family.
\end{lemma}
\begin{remark}[Half-distance witness]\label{rem:half-distance}
The triangle inequality gives \(2F\ge\dc\) when \(C\le F\). In the other direction, if a failing history \(x\) satisfies \(2|x|\le d(Lx\oplus\hat c)\), then \(F\le C\) and \(\Delta=0\). Strict inequality for the witness gives \(F<C\).
\end{remark}

The circuit distance is \val{bbsmall} for the \([[72,12,6]]\) bivariate bicycle code (BB72) and satisfies \(\val{low}\le\dc\le\val{high}\) for the three-round \(Z\) projection of \([[144,12,12]]\) (BB144) \citep{gross}. At each BB72 syndrome in Table~\ref{tab:blindlimits}, every correct history requires more than three faults. In BB144 eight final-readout histories share the empty syndrome, with gap in \([9,11]\) (Figure~\ref{fig:blind}(b)).

\begin{table}[!htbp]
\centering\small\setlength{\tabcolsep}{4pt}\renewcommand{\arraystretch}{1.15}
\begin{tabular}{@{}>{\raggedright\arraybackslash}p{.15\linewidth}>{\raggedright\arraybackslash}p{.27\linewidth}>{\raggedright\arraybackslash}p{.53\linewidth}@{}}
\toprule Fewest faults & Limit of \(\Prob(B\mid s)\) & Enumerated example\\ \midrule
\(F<C\) & \(1\) & BB72, \val{small} accepted failing triples.\\
\(F=C\) & Strictly between 0 and 1 & Surface \(d=5,T=3\), \(3{,}006\) accepted failing histories with \(F=C=4\).\\
\(C<F<\infty\) & \(0\), at order \(p^{F-C}\) & BB144, \(\Delta\ge2\) at all \(3{,}533\) syndromes of \val{large} accepted final-readout failures.\\
\bottomrule
\end{tabular}
\caption{Failure at a fixed, accepted zero-score syndrome as \(p\downarrow0\). \(F\) and \(C\) count the fewest faults in failing and correct histories. Both of the first two rows have exponent zero.}\label{tab:blindlimits}
\end{table}

The BB144 nullity cap still permits long interior explanations. In a separate example, two islands of nullity zero have unique local explanations of weights seven and one. Together they give \(w_{\rm loc}=\val{local}\), while the global minimum is \val{globalmin}. Since \(\dc\le11\), this example already has \(w_{\rm loc}>\dc/2\). The nullity cap alone therefore leaves open the possibility of exponent zero at another BB144 syndrome.

The gap \(\Delta\) compares classes that explain the same detector record. Fregona et al.\ found a gap across fault weights for BP+OSD under code-capacity noise on BB144. Weight-three failures were separated from higher-weight failures by an empty weight-four stratum, obstructing single-bit walks \citep{fregona}. Trapping sets describe further mechanisms of failure in qLDPC Tanner graphs \citep{raveendran} and circuit detector models \citep{pacenti}.

\subsection{Exterior distance and projected checks}
\begin{figure}[!htbp]
\centering
\begin{tikzpicture}[qec diagram]
  \path[use as bounding box] (0,0) rectangle (16,4.04);
  \draw[divider] (7.90,.06) -- (7.90,3.98);
  \node[panel title] at (.05,3.82) {(a) Blind spot for a prescribed support};
  \node[panel title] at (8.18,3.82) {(b) Obstruction at fixed exterior distance};
  \draw[support box,draw=qBlue,dashed,fill=qBlue!4] (.32,2.06) rectangle (7.48,3.40);
  \node[anchor=west,text=qBlue!72!black] at (.46,3.15) {Prescribed \(U_\star\)};
  \node[anchor=east,text=qBlue!72!black] at (7.33,3.15) {Unique interior \(y\) (\(C=w_{\rm loc}=3\))};
  \draw[qBlue,line width=1.45pt] (.92,2.06) -- (2.87,2.64) -- (4.96,2.64) -- (6.90,2.06);
  \draw[qRed,line width=1.35pt] (.92,2.06) -- (3.92,1.02) -- (6.90,2.06);
  \foreach \pt in {(2.87,2.64),(4.96,2.64),(3.92,1.02)}{\node[detector] at \pt {};}
  \foreach \x in {.92,6.90}{\node[lit detector] at (\x,2.06) {};}
  \draw[qInk,line width=1.1pt] (5.33,1.65) -- (5.46,1.37);
  \node[anchor=west,text=qRed!78!black] at (5.41,1.24) {marked};
  \node[inner sep=1pt,fill=white,text=qRed!78!black] at (3.90,1.69) {Exterior \(x\) (\(F=2\))};
  \node[anchor=west] at (.31,.65) {Filled detectors give the same \(s\) for both paths.};
  \node[anchor=west] at (.31,.22) {\(F<C\ \Longrightarrow\ \Delta=0,\quad \Prob(B\mid s)\to1\) as \(p\downarrow0\).};
  \node[anchor=west] at (8.46,3.23) {Marked core};
  \node[anchor=west] at (11.18,3.23) {\(\ext(0)=3\)};
  \draw[qInk,line width=1pt] (8.71,2.69) -- (13.26,2.69);
  \draw[qRed,line width=1.4pt] (8.71,2.69) -- (10.15,2.69);
  \foreach \x in {8.71,13.26}{\draw[qInk,line width=1pt] (\x,2.57) -- (\x,2.81);}
  \draw[qInk,line width=1.0pt] (9.33,2.84) -- (9.46,2.54);
  \foreach \x in {10.15,11.84}{\node[detector] at (\x,2.69) {};}
  \node[below] at (9.38,2.49) {marked unary};
  \node[below] at (10.99,2.49) {binary};
  \node[below] at (12.59,2.49) {unary};
  \foreach \x in {9.00,10.38,13.03}{
    \draw[qGreen!72!black,line width=.9pt] (\x,1.08) -- ++(.46,.66) -- ++(.46,-.66) -- cycle;
    \node[detector] at (\x,1.08) {};
    \node[detector] at (\x+.46,1.74) {};
    \node[detector] at (\x+.92,1.08) {};
  }
  \node at (12.13,1.33) {\(\cdots\)};
  \node[anchor=west] at (8.47,.66) {\(m\) disjoint unmarked triangles. Rate \(q\) on every edge.};
  \node[anchor=west] at (8.47,.22) {\(\delta_m(0)=1-a c^m\xrightarrow{m\to\infty}1,\quad \Prob(B\mid0)=1-c\).};
\end{tikzpicture}
\caption{Two ways exterior faults affect a prediction. (a) With search confined to the blue path \(U_\star\), \(F=2<C=3\). After two ticks of degree-based growth, the final island closure contains all five edges. At equal rates \(0<p<10^{-3}\), MLC then accepts the marked path with conditional error \(p\). BB72 realizes the strict blind spot under degree-based growth (Table~\ref{tab:blindlimits}). (b) Given zero syndrome, the core and each triangle are independently empty with probability \(a=c\in(0,1)\). Only the core changes the logical bit (Proposition~\ref{prop:obstruction}).}\label{fig:tikz_blind}
\end{figure}
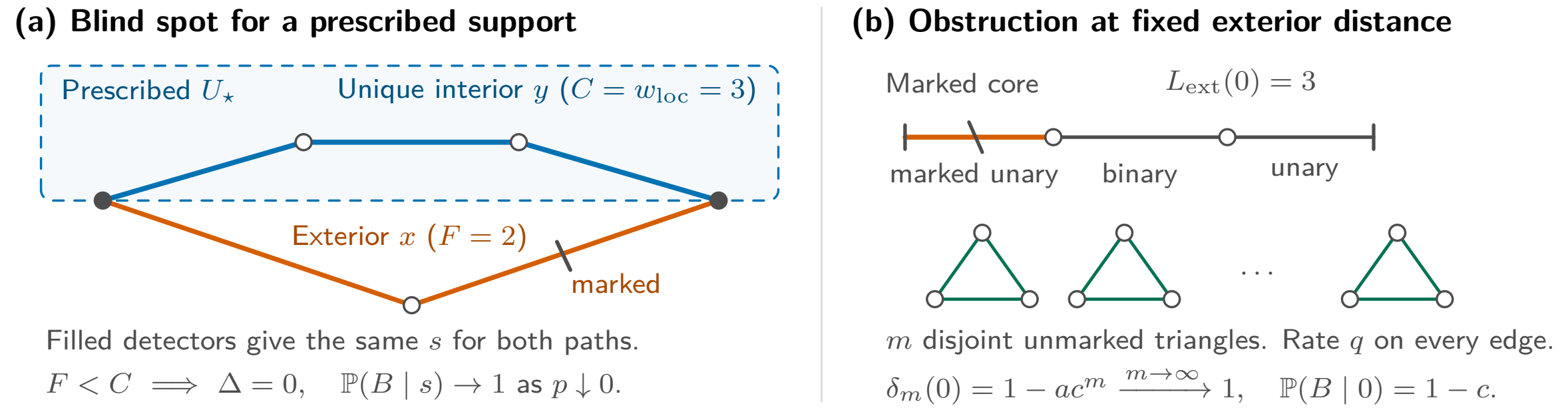

\begin{proposition}[Obstruction at fixed exterior distance]\label{prop:obstruction}
Even at fixed positive mechanism rate, fixed maximum degree and fixed \(\ext(0)\), there is a finite-model sequence with \(\sup_m\delta_m(0)=1\). Thus these three parameters alone cannot give a universal upper bound strictly below one on the posterior probability of exterior support.
\end{proposition}
Unmarked cycles can give the exterior almost all the posterior mass while keeping logical risk fixed (Figure~\ref{fig:tikz_blind} and Appendix~\ref{app:proof}). In the \(d=7\) surface circuit, \(s=16778323\) has \(\ext=3\), yet \(\delta\ge\val{deltaA}\) at \(p=0.0005\) and \(\delta\ge\val{deltaB}\) at \(p=0.002\), with \(\delta\to1\) as \(p\downarrow0\). The shorter exterior explanation in this example predicts the same logical bit as the interior one.

A subset \(J\) of detector checks retains information about the observed syndrome. Assume \(a_s>0\) and let \(u_{J,j}\) be the mass matching \(s\) on \(J\) with at least \(j\) exterior labels. The subscript \(\mathrm{bad}\) further requires \(Lx\ne\hat c\). At a blind syndrome,
\begin{equation}
\delta(s)\le\frac{u_{J,1}}{a_s+u_{J,1}},\qquad
\Prob(B\mid s)\le\frac{u_{J,\ext,\mathrm{bad}}}{a_s+u_{J,\ext,\mathrm{bad}}}.\label{eq:project}
\end{equation}
Adding checks can only tighten these bounds. For \(s=14\), going from four to twelve lowers the failure ceiling from \val{projA} to \val{projB} (Table~\ref{tab:projection}). The extra checks and the logical mark together constrain the probability of a wrong prediction at this syndrome.

\section{Bounding the contribution of heavy surface-code faults}\label{sec:heavy}
A syndrome can account for little of the retained error even when it is likely to be decoded incorrectly. For a fixed syndrome-based rule with \(\Prob(A)>0\), each accepted syndrome contributes in proportion to its frequency,
\[
 \Prob(B\mid A)=\sum_{s\ {\rm accepted}}\Prob(Hx=s\mid A)\,\Prob(B\mid Hx=s),
\]
where the sum runs over syndromes of positive probability. In the three-round distance-seven surface circuit, the catalogue covers every history with at most five faults. Could the remaining histories reverse the comparison with distance five? Charging them all as accepted errors costs the full tail \(T_6\). We narrow that bound by counting which heavy faults can both flip the logical bit and pass selection, together with their possible backgrounds (Table~\ref{tab:scope}).

\subsection{A completion inequality for product models}
A visible decoration is \emph{heavy and malignant} if it has at least six faults and accepts with nonzero residual in isolation. Let \(U_{\rm heavy}\) be the probability of a history containing such a piece, even when another piece cancels it or causes rejection. Write \(N=|x|\) for the number of occupied labels, including marked and unmarked silent ones, \(T_j=\Prob(N\ge j)\), \(P_\varnothing(S)=\prod_{e\in S}(1-p_e)\) and \(P_\varnothing=P_\varnothing(E)\).

\begin{proposition}[Non-neutral completions]\label{prop:completion}
Fix a finite product DEM and any solver satisfying Theorem~\ref{thm:recompose}, with the empty history accepted and its residual zero. For an integer \(K\ge6\) and \(P_\varnothing>0\), suppose \(f_w\ge\Prob(N=w,A\cap B)\) and \(P_\varnothing b_j\ge\Prob(N=j,A^c\cup(A\cap B))\). Then
\begin{equation}
 U_{\rm heavy}\ \le\ T_{K+1}+
 \sum_{w=6}^{K} f_w\left(1+\sum_{j=1}^{K-w}b_j\right).\label{eq:completion}
\end{equation}
\end{proposition}
If the remaining faults accept with zero residual, the full history preserves the piece's error and is already counted at its total weight. The factors \(b_j\) cover backgrounds that reject or change the residual. Mullan et al.\ prune malignant cores and sample subregions with a Markov chain \citep{mullan}. Here the product law bounds all completions. Appendix~\ref{app:tail} gives the proof and a division-free form for deterministic occupied labels. Marked silent faults in histories without a heavy malignant piece enter the remaining risk through the silent convolution.

\begin{table}[!htbp]
\centering\small\setlength{\tabcolsep}{4pt}\renewcommand{\arraystretch}{1.12}
\begin{tabular}{@{}>{\raggedright\arraybackslash}p{.23\linewidth}p{.70\linewidth}@{}}
\toprule Scope & Mechanism and conditions\\\midrule
Level 1. Finite product DEM & Completion uses piece locality and independent labels. Under a nullity veto, a ball whose nullity exceeds the cap forces rejection if it enters \emph{one} final island. Both arguments allow hyperedges, joint \(X+Z\) and any finite number of logical bits.\\
Level 2. Graphlike patch with a boundary-parity mark & The logical bit counts occupied unaries on one of two boundaries modulo two. A zero-syndrome chain with nonzero mark therefore joins the boundaries. The calculation uses \val{outer} mechanisms in each end domain and \val{middle} in the middle. Exact component events \(A_S\) account for paths sharing a support. Screening uses double precision (binary64), and the sum uses rational arithmetic.\\
Open frontiers & At \(p=0.002\), \(T_9\) alone exceeds the R2 budget. Periodic BB72 and BB144 require appropriate homological cuts. A bound uniform as \(d\to\infty\) remains open.\\
\bottomrule
\end{tabular}
\caption{Generalization scope of heavy-tail compression.}\label{tab:scope}
\end{table}

\begin{figure}[htbp]
\figfile{.80}{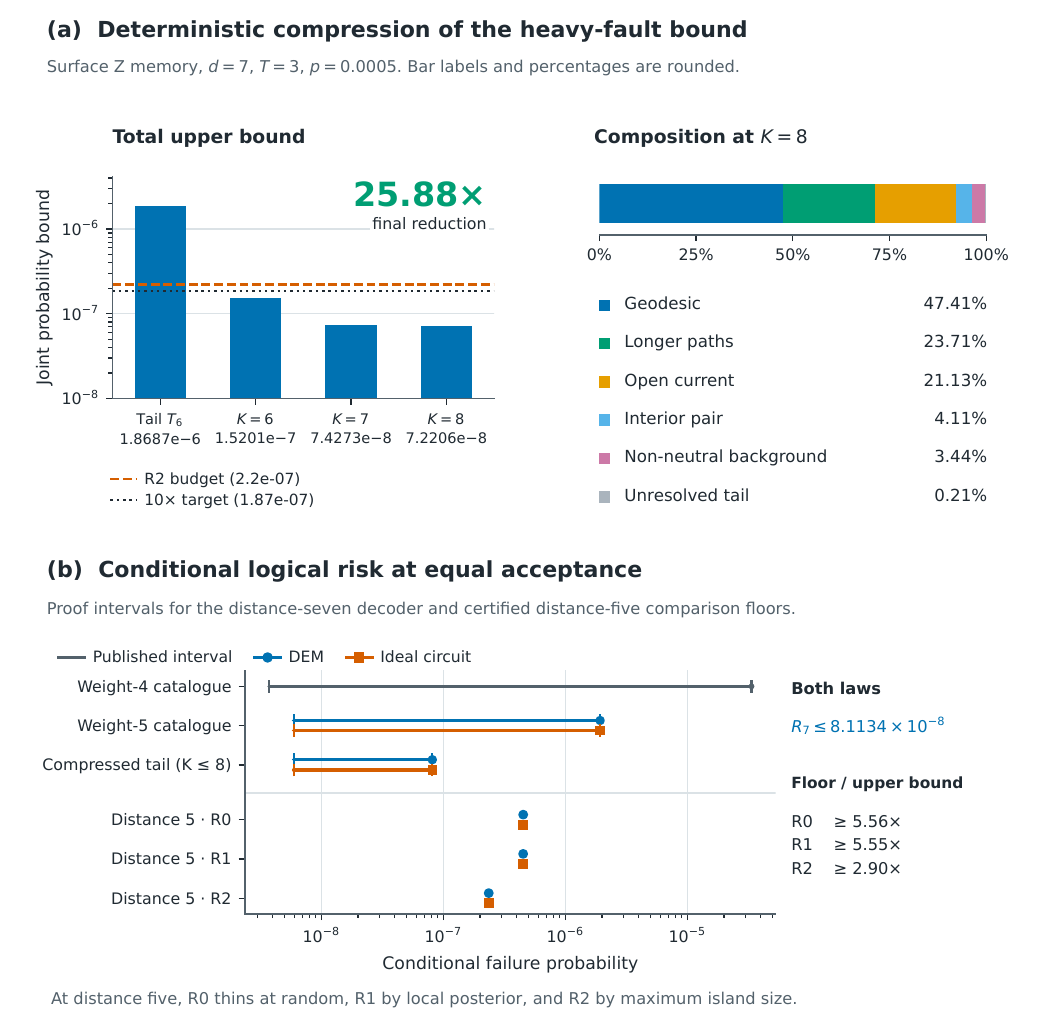}
\caption{Three-round surface circuit at \(p=0.0005\). (a) Heavy-mass ceilings on a logarithmic scale and the additive contributions to the final ceiling on a linear scale. The horizontal lines give the sufficient mass budgets. (b) Distance-seven risk intervals and distance-five lower bounds at matched acceptance for random thinning (R0), score selection (R1) and size selection (R2), under each noise law.}\label{fig:tail}
\end{figure}

\subsection{Growth stopping and the two boundaries}
When a local matrix gains columns and the added rows vanish on its old columns, every old kernel vector extends by zeros. Thus if a later emission forces a detector ball \(N^r[v]\) of internal-column nullity \(\nu(N^r[v])>\nu_{\max}\) into one final island, the nullity veto rejects that trajectory. This binary-rank argument holds for hyperedges. On the distance-seven, three-round rotated \(Z\) patch, the radius-two balls at the \val{centers} eligible interior centres have nullities from \val{minnu} to \val{maxnu}. A fourth active tick would force such a ball into one final island, so every accepted history on this patch stops within \val{ticks} ticks, at any fault weight.

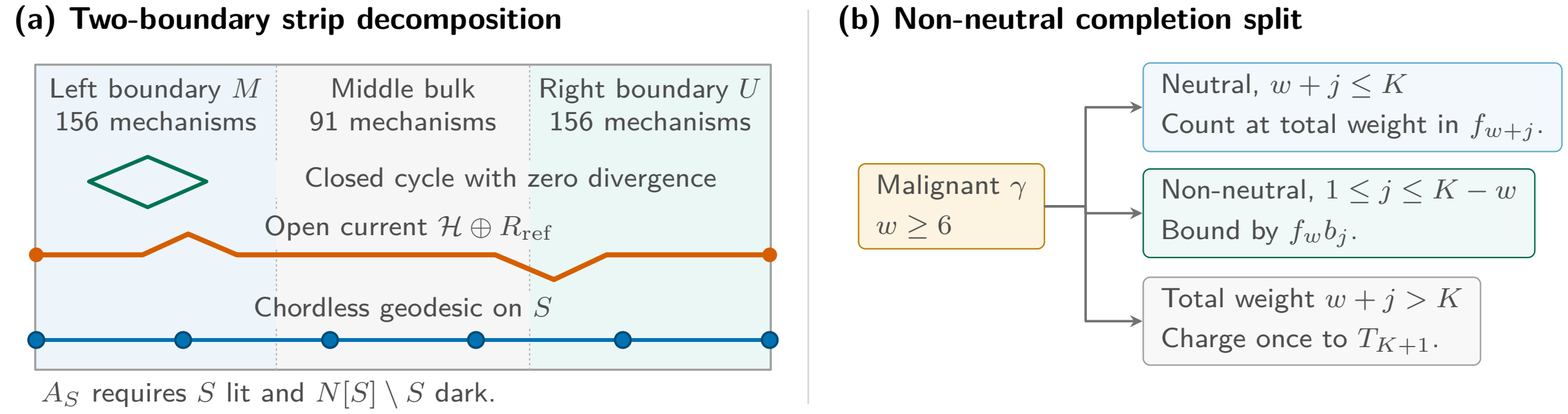
\begin{figure}[!htbp]
\centering
\begin{tikzpicture}[qec diagram]
  \path[use as bounding box] (0,0) rectangle (16,4.12);
  \draw[divider] (7.90,.06) -- (7.90,4.03);
  \node[panel title] at (.05,3.92) {(a) Two-boundary strip decomposition};
  \node[panel title] at (8.18,3.92) {(b) Non-neutral completion split};
  \fill[qBlue!7] (.27,.40) rectangle (2.65,3.48);
  \fill[qInk!5] (2.65,.40) rectangle (5.15,3.48);
  \fill[qGreen!8] (5.15,.40) rectangle (7.53,3.48);
  \draw[qInk!54,line width=.6pt] (.27,.40) rectangle (7.53,3.48);
  \foreach \x in {2.65,5.15}{
    \draw[qInk!40,densely dotted] (\x,.40) -- (\x,.82) (\x,1.20) -- (\x,1.62)
      (\x,2.03) -- (\x,2.13) (\x,2.52) -- (\x,3.48);
  }
  \node[align=center] at (1.46,3.08) {Left boundary \(M\)\\\val{outer} mechanisms};
  \node[align=center] at (3.90,3.08) {Middle bulk\\\val{middle} mechanisms};
  \node[align=center] at (6.34,3.08) {Right boundary \(U\)\\\val{outer} mechanisms};
  \draw[qGreen!72!black,line width=1.1pt] (.80,2.30) -- (1.38,2.55) -- (1.96,2.30) -- (1.38,2.04) -- cycle;
  \node[anchor=west] at (2.87,2.32) {Closed cycle with zero divergence};
  \draw[qRed,line width=1.45pt] (.28,1.56) -- (1.33,1.56) -- (1.78,1.77)
     -- (2.26,1.56) -- (4.81,1.56) -- (5.39,1.31) -- (5.91,1.56) -- (7.52,1.56);
  \foreach \x in {.28,7.52}{\fill[qRed] (\x,1.56) circle (2.1pt);}
  \node[inner sep=1pt] at (3.96,1.83) {Open current \(\mathcal H\oplus R_{\rm ref}\)};
  \draw[qBlue,line width=1.1pt] (.28,.70) -- (7.52,.70);
  \foreach \x in {.28,1.73,3.18,4.62,6.07,7.52}
    {\node[lit detector,draw=qBlue!65!black,fill=qBlue] at (\x,.70) {};}
  \node at (3.90,1.01) {Chordless geodesic on \(S\)};
  \node[anchor=west] at (.27,.15) {\(A_S\) requires \(S\) lit and \(N[S]\setminus S\) dark.};
  \node[case box,anchor=west,fill=qAmber!12,draw=qAmber!80!black] (piece) at (8.39,2.05)
    {Malignant \(\gamma\)\\[2pt]\(w\ge6\)};
  \node[case box,anchor=west,draw=qBlue!62,fill=qBlue!5] (neutral) at (11.20,3.05)
    {Neutral, \(w+j\le K\)\\[2pt]Count at total weight in \(f_{w+j}\).};
  \node[case box,anchor=west,draw=qGreen!65!black,fill=qGreen!6] (nonneutral) at (11.20,1.98)
    {Non-neutral, \(1\le j\le K-w\)\\[2pt]Bound by \(f_w b_j\).};
  \node[case box,anchor=west,draw=qInk!55,fill=qInk!4] (tail) at (11.20,.89)
    {Total weight \(w+j>K\)\\[2pt]Charge once to \(T_{K+1}\).};
  \draw[branch] (piece.east) -- ++(.40,0) |- (neutral.west);
  \draw[branch] (piece.east) -- ++(.40,0) |- (nonneutral.west);
  \draw[branch] (piece.east) -- ++(.40,0) |- (tail.west);
\end{tikzpicture}
\caption{Geometry and completion of heavy histories. (a) The domains partition fault labels. The physical history \(\mathcal H\) and the reference correction have the same syndrome. An open current can join the two physical boundaries, while \(A_S\) specifies an exact lit component. (b) A neutral background accepts with zero residual. The product bound covers backgrounds that reject or have nonzero residual below the tail cutoff (Proposition~\ref{prop:completion}).}\label{fig:tikz_tail}
\end{figure}

\begin{samepage}
An initially odd interior component needs an odd partner, leaving \val{pairs} admissible pairs under the stopping and nullity constraints. If every odd component touches a boundary, compare both the physical history and the decoder with one syndrome-matching reference correction. A logical discrepancy requires open physical current at both boundaries relative to the reference, or a different correction inside an island spanning them (Figure~\ref{fig:tikz_tail}). Appendix~\ref{app:tail} sums the end domains and the intervening faults by weight and accounts for paths sharing a support.\par
\end{samepage}

Of \val{census} candidate supports on six to eight detectors, \val{retained} require physical probability intervals. A binary64 ratio with relative error below \(3.742\times10^{-14}\) eliminates candidates far from the decision threshold, with exact rational comparisons near it. Integer parity counts, Newton identities and rational odds give the remaining sum, including faults outside each support. Surface-code likelihood contraction and tensor-network enumerators also sum classes or weights \citep{bsv,lego}. Compositional enumerators propagate bounds across fault-tolerant gadgets \citep{nguyen}. Here the sum depends on which syndromes the decoder accepts.

\subsection{Conditional risk at equal acceptance}
At \(p=0.0005\), \(T_6\simeq\val{tail}\times10^{-6}\). Summing through \(K=8\) gives \(U_{\rm heavy}\le\val{heavy}\times10^{-8}\), a \(\val{factor}\)-fold reduction. On this patch every accepted failure contains a malignant piece. In the DEM, \(\Prob(A\cap B)\le F_{\le5}^{+}+U_{\rm light}+U_{\rm heavy}\le7.88701119\times10^{-8}\). The catalogue gives \(F_{\le5}^{+}\le5.749913\times10^{-9}\) through weight five. At higher weights \(U_{\rm light}\) covers histories with a malignant piece of at most five faults. Dividing by the acceptance lower bound, with likelihood-ratio transport for the circuit, gives \(R_7\le\val{risk}\times10^{-8}\) under both laws.

To match distance-seven acceptance, we thin the shots already accepted at distance five. R0 thins uniformly. R1 groups positive scores into intervals \((t_{j+1},t_j]\) with edges \(10^{-3},\allowbreak\,{3\times10^{-4}},\allowbreak\,10^{-4},\allowbreak\,\ldots,\allowbreak\,{3\times10^{-14}},\allowbreak\,10^{-14},\allowbreak\,0\). Zero has its own group. R2 groups shots by maximum island size. Both rules discard the highest groups first and independently retain shots in the cutoff group with a common probability. At all four rates under both laws, R1 discards every positive score and thins the zero-score group. At \(p=0.0005\), \(R_5/R_7\) is at least \val{sep0} for R0, \val{sep1} for R1 and \val{sep2} for R2 throughout the distance-seven acceptance interval under each law (Figure~\ref{fig:tail}(b) and Table~\ref{tab:accept}).

At \(p=10^{-4}\) and \(10^{-5}\), the weight-five catalogue already separates both distances under all three rules. At \(p=0.002\), the deterministic intervals overlap and \(T_9\simeq\val{tailnine}\times10^{-5}\) exceeds the R2 budget of about \(9.8\times10^{-6}\). Combining the enumerated masses with simultaneous 99\% Monte Carlo bounds for the circuit gives lower risk at distance seven for R0 and R1. The R2 intervals still overlap. Regev et al.\ use symmetry to count surface-code error patterns under independent physical errors and study extensions to specific correlated models \citep{regev}. A tighter bound here would also have to account for which patterns the decoder accepts.

\section{Logical risk and retention on superconducting processors}\label{sec:hardware}
\begin{figure}[htbp]
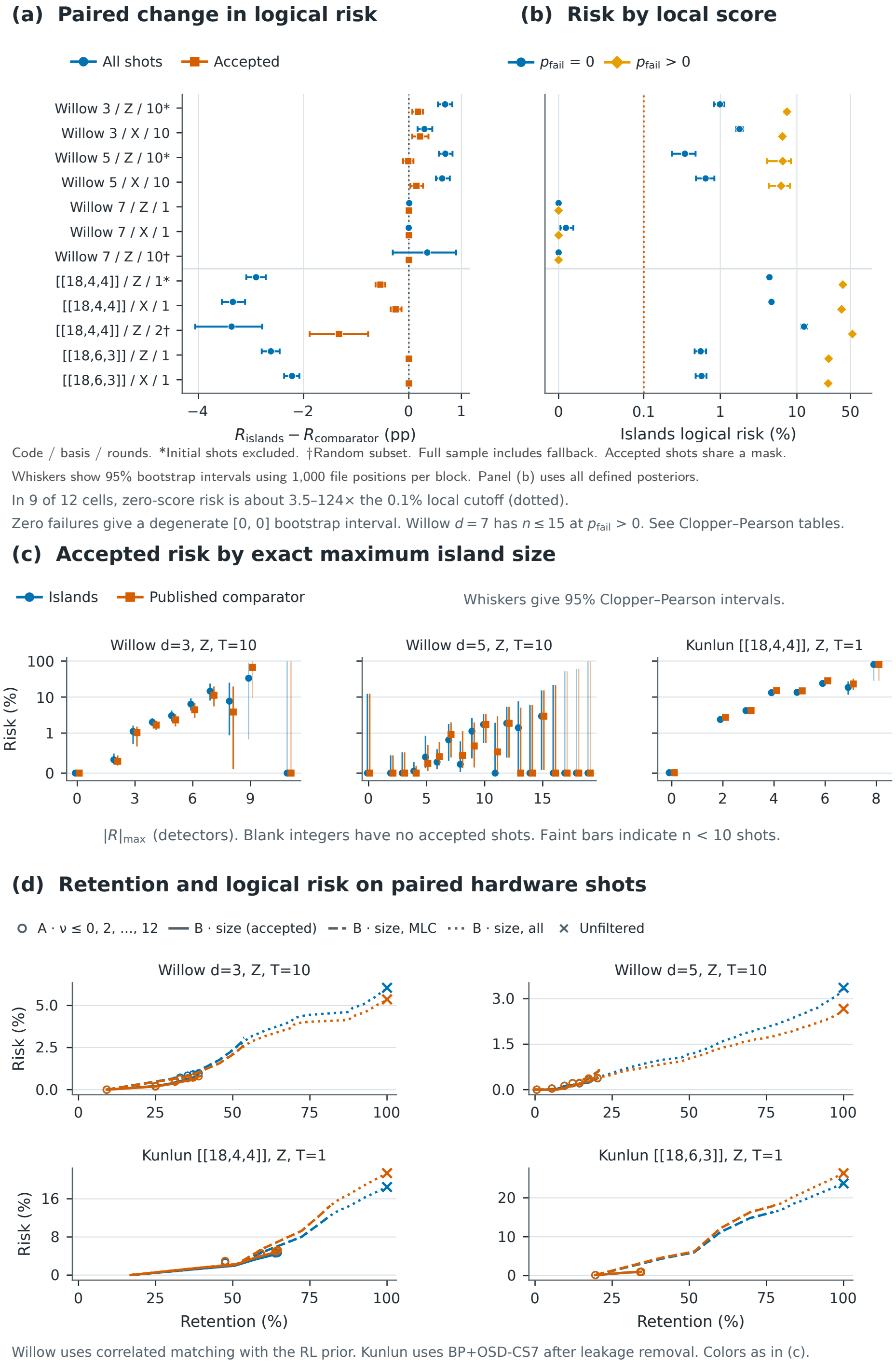

\figfile{.83}{fig4_hardware_willow_kunlun}
\caption{Paired hardware outcomes. (a) Island risk minus comparator risk on all shots and on accepted shots, with block intervals in file order. (b) Island risk by local score among shots with a defined posterior. (c) Accepted risk at each observed maximum island size, with binomial intervals. (d) Both decoders' risks as the fraction of shots retained varies.}\label{fig:hw}
\end{figure}

The circuit models supply the island decoder's priors. The Willow and Kunlun measurements supply the logical outcomes, so we can count failures even on shots with zero local score. Applying the island acceptance rule once gives both decoders the same retained shots (Figure~\ref{fig:hw}). Their measured risks can then be compared at exactly the same retention.

\subsection{Experimental populations and unit of comparison}\label{sec:shots}
The Willow 105-qubit surface-code data contribute \val{willow} shots \citep{willow,willowdata}. We use both bases at distances three (patch \(q4\_5\)) and five (\(q4\_7\)) with ten rounds, and both one-round files at distance seven (\(q6\_7\)). The island decoder and the published correlated-matching comparator use the same reinforcement-learning (RL) prior. All predictions and selection decisions are fixed before comparison with the measured outcomes.

Kunlun contributes \val{kunlun} shots after the authors' leakage filter, including both bases at one round for \([[18,4,4]]\) and \([[18,6,3]]\) \citep{kunlun,kunlundata}. A shot fails if any predicted logical bit differs from its reconstructed outcome. We obtain a paired comparator prediction for each row using belief propagation followed by ordered-statistics decoding with a combination sweep of order seven (BP+OSD-CS7), the released matrices and priors, and \texttt{ldpc 0.1.53}. The authors' one-round aggregate has \val{k4Z1diff} more failures in \([[18,4,4]],Z\) and \val{k6X1diff} more in \([[18,6,3]],X\) than this rowwise reconstruction. All paired comparisons use the rowwise predictions. For models that retain leakage as a physical state, Kwiatkowski and Friedman derive a multi-cycle transfer matrix under Pauli twirling \citep{kwiatkowski}.

Two random subsets (marked by daggers in Figure~\ref{fig:hw}) contribute \val{nprobe} shots on Willow \(d=7,Z,T=10\) and \(10{,}000\) on Kunlun \([[18,4,4]],Z,T=2\). Within each file we sampled without replacement, starting from seed \val{probeseed} and preserving the published row indices. The twelve island-decoder samples contain \val{total} distinct shots. Section~\ref{sec:transfer} extends the ten-round distance-seven file to all \(\xval{wN}\) shots.

Initial software checks used \val{pilot} shots, comprising \val{pilotWthree} on Willow \(d=3,Z,T=10\), \val{pilotWfive} on Willow \(d=5,Z,T=10\) and \val{pilotKfour} on Kunlun \([[18,4,4]],Z,T=1\). Stars identify the estimates obtained after excluding these shots. Appendix~\ref{app:hardware} also gives the full-file estimates.

The island decoder uses degree-based growth without extra ticks and local MLC. It accepts a shot when every island has nullity at most \val{cap}, estimated failure probability at most \(10^{-3}\), and a solution obtained without fallback. Both decoders are evaluated on exactly those accepted shots. For the all-shot comparison we keep every prediction, including any obtained by fallback, giving \(100\%\) retention. Along a retention curve only the set of included shots changes.

\subsection{Paired differences in logical risk}
Let \(b\) and \(c\) count failures unique to islands and the comparator, respectively. On \(n\) common shots, \(\widehat{\Delta R}=(b-c)/n\) estimates \(\Delta R=R_{\rm isl}-R_{\rm cmp}\). Tables~\ref{tab:dt} and~\ref{tab:da} give 95\% bootstrap intervals from \val{reps} resamples of paired outcomes and their selection mask in windows of \(1{,}000\) or \(500\) file positions. Kunlun groups its records by initial preparation.

On accepted Willow shots at distance three, matching has fewer failures in both bases. On Kunlun the island decoder has fewer accepted failures in both one-round \([[18,4,4]]\) bases, and the two decoders fail on exactly the same accepted shots in \([[18,6,3]]\). In the starred \([[18,4,4]],Z,T=1\) sample, \(b=\val{kb}\) and \(c=\val{kc}\), a difference of \(\val{kd}\) percentage points (pp) with block interval \(\val{ki}\) pp. The shorter blocks also favour the island decoder. The exact McNemar \(p\)-value is \(\val{kp}\times10^{-30}\) when discordant signs are independent and equally likely under the null.

\begin{figure}[htbp]
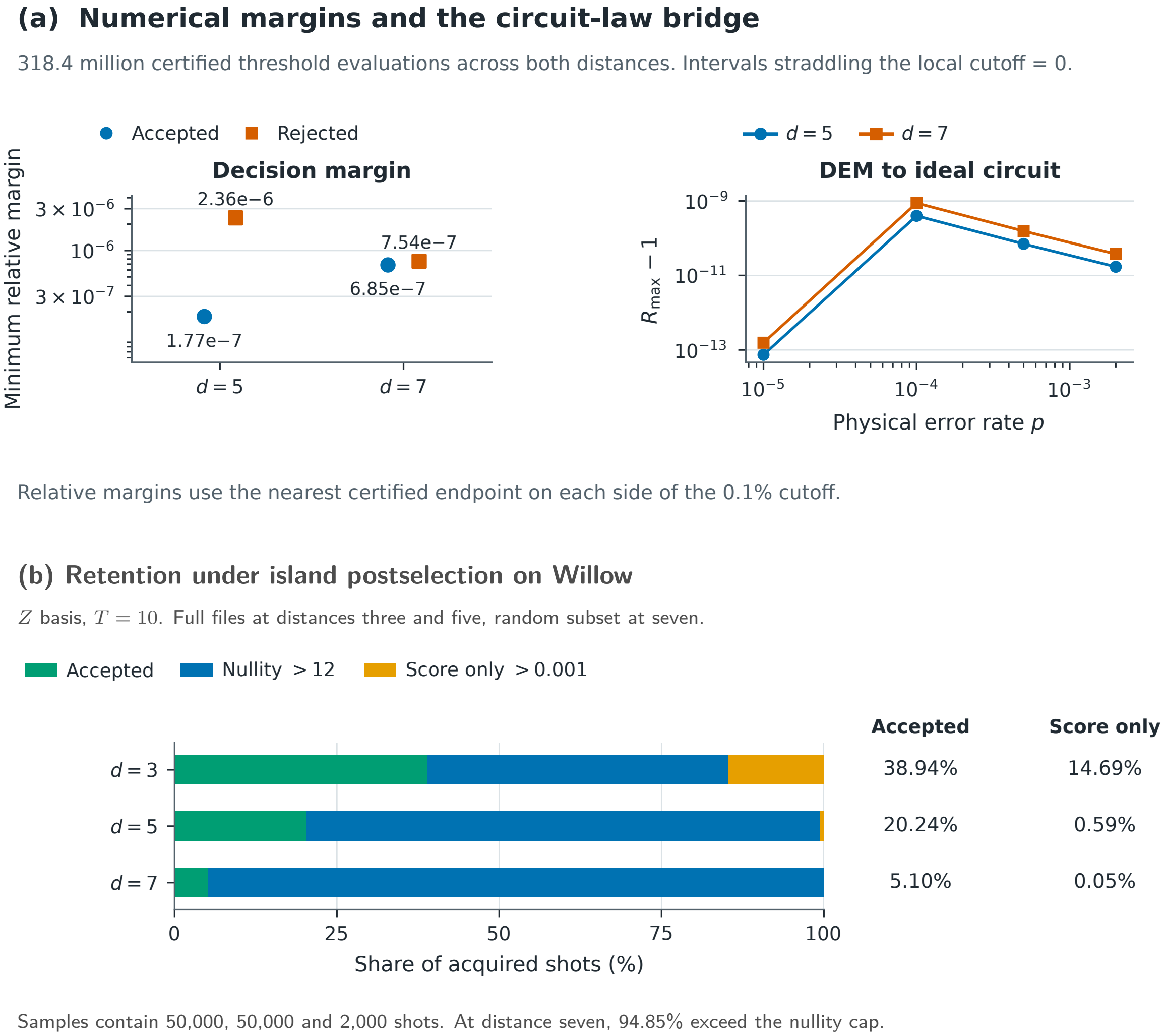

\figfile{.78}{fig5_rigor_numerico_escala}
\caption{(a) Numerical margins for the surface-code selection threshold and bounds on the likelihood ratio between the DEM and ideal circuit laws. (b) Fractions of Willow \(Z,T=10\) shots accepted, rejected by the nullity cap, or rejected by the score alone. The distance-seven fractions use the sampled subset.}\label{fig:scale}
\end{figure}

\subsection{Risk at zero local score}\label{sec:zero-score-risk}
Among shots with a defined posterior, the zero-score group has lower observed island risk in the nine datasets with failures in both groups. Their ratios \(R_{\score=0}/R_{\score>0}\) range from \val{rrmin} to \val{rrmax} (Figure~\ref{fig:hw}(b) and Table~\ref{tab:defined-islands}). Once selection restricts positive scores to at most \(10^{-3}\), the observed ordering can reverse. In starred Willow \(d=3,Z,T=10\) the observed ratio is 1.350 (95\% block interval \(0.72\)--\(3.57\)). The distance-seven positive-score groups are too small to establish an ordering. On all \val{ranks} accepted shots in the twelve unstarred datasets, the rank criterion agrees exactly with the zero-score classification.

In \val{above} of the twelve datasets in Figure~\ref{fig:hw}(b), the observed error rate at zero score is \val{exlo}\% to \val{exhi}\%, about 3.5 to 124 times the local \(0.1\%\) cutoff. In the starred one-round Kunlun \([[18,4,4]],Z\) sample, \(1{,}752/39{,}976\) accepted zero-score shots failed (\(4.38\%\), 95\% block interval \(4.20\%\)--\(4.57\%\)). That rate is \val{multiple} times the cutoff. Most accepted shots had zero score, and this group accounted for \(1{,}752/1{,}915\) accepted failures (\(91.49\%\)).

Pooling the unstarred samples within each processor, \val{wshare}\% of accepted failures on Willow and \val{kshare}\% on Kunlun had zero score. In the one-round Kunlun \([[18,6,3]],Z\) file the fraction was \(125/258\). The blind spot also occurs when detectors fire. The syndrome was nonempty for \(543/544\) of the accepted zero-score failures on Willow and \(4{,}175/4{,}225\) on Kunlun.

The nullity cap limits enumeration inside each island. For one-round Kunlun \([[18,4,4]]\), the island prediction differed from the most probable class under the full product model on \(443/41{,}173\) accepted \(Z\) shots and \(573/39{,}750\) accepted \(X\) shots.

The \(Z\)-basis syndrome \(10776\) occurred once. The island decoder assigned zero local error to class \(7\). In the full model, class \(6\) was most probable and the conditional probability of error for class \(7\) was \(99.3321\%\).

Figure~\ref{fig:hw}(c) shows accepted risk at each observed island size in three datasets. In Willow \(d=7,X,T=1\), the four accepted failures spanned sizes five through eight. This range was identified from the observed failures. For a range specified in advance, four of four would give a 95\% Clopper--Pearson interval of \([\val{fourcp}\%,100\%]\). Appendix~\ref{app:hardware} gives the denominators for the pooled size comparisons.

\subsection{How much of an acquisition is retained?}\label{sec:coverage}
In the Willow \(Z\) basis at ten rounds, the decoder retains \val{w3Z10coverage}\% of shots at distance three, \val{w5Z10coverage}\% at five and \val{w7Z10coverage}\% at seven (Figure~\ref{fig:scale}(b), unstarred samples).

\begin{samepage}
At distance seven, \val{rejected} of \val{nprobe} shots exceed the nullity cap. The sample yielded 102 retained shots, about one per twenty recorded. Both decoders predicted all 102 outcomes correctly. Under an independent binomial model, the two-sided 95\% interval for their failure rate extends to \(3.552\%\). At the same distance, more than nine in ten shots survive in each one-round file (Tables~\ref{tab:dt} and~\ref{tab:da}). Kunlun tests two small bicycle codes. Hardware behaviour in the BB144 regime remains open.\par
\end{samepage}

Heralded preparation or distillation can retry a discarded shot \citep{staples}. In memory storage, rejection consumes cycles and may lose the stored state. Concentrating rejection on high-risk syndromes can improve retained fidelity, as seen in the toric code \citep{chen}.

\subsection{Transfer to deployable decoders and DEM-matched control}\label{sec:transfer}
BP with localized statistics decoding (BP+LSD) supplies Lee's score \citep{lee,hillmann}. A record is \emph{cluster-unanimous} when \(\ker H_{U_c}\subseteq\ker L_{U_c}\) on every active cluster \(U_c\). A record with no active clusters qualifies by convention. At \(90\%\) Lee retention, \(\xval{wUnionBase}\%\) of Willow shots and \(\xval{kUnionBase}\%\) of Kunlun shots retained were unanimous, including \(\xval{wSelfBlind}/\xval{wSelfErrors}\) and \(\xval{kSelfBlind}/\xval{kSelfErrors}\) of BP+LSD's own errors. On each such syndrome its correction lies in the cluster union and the union satisfies the same kernel inclusion. By Theorem~\ref{thm:blind-risk}, none of these failures admits an interior correction compatible with the measurement.

Across \(\xval{willowN}\) Willow and \(\xval{kunlunN}\) leakage-filtered Kunlun shots, \(\xval{wExact}\%\) of Lee-retained Google-RL errors and \(\xval{kExact}\%\) of BP+OSD-CS-7 errors were cluster-unanimous (\(\xval{wNZ}\) and \(\xval{kNZ}\) with nonempty syndrome). In \(\xval{wInterior}/\xval{wUnanimous}\) and \(\xval{kInterior}/\xval{kUnanimous}\), the measured class agrees with the LSD interior and differs from the external prediction. The other \(\xval{wExteriorRequired}\) and \(\xval{kExteriorRequired}\) errors have no compatible interior explanation. Physical fault locations remain unobserved.

For islands, zero scores cover \(\xval{wIslandBase}\%\) and \(\xval{kIslandBase}\%\) of accepted shots, including \(\xval{islandsBlind}\%\) and \(\xval{kIslandBlind}\%\) of their failures. The respective risks at zero score (\(\xval{wZeroRisk}\%\), \(\xval{kZeroRisk}\%\)) fall below those at positive score (\(\xval{wPositiveRisk}\%\), \(\xval{kPositiveRisk}\%\)) yet exceed the local \(0.1\%\) cutoff.

Gidney et al.\ compute the complementary gap in surface codes from the minimum matching weights of the two logical sectors \citep{gidney2023}. Related soft outputs quantify confidence in surface-code decoding \citep{meister,smith}. For Willow, let \(w_j\) be the minimum integer matching cost for logical bit \(j\) on PyMatching's grid \citep{pymatching}. For input edge weights \(\omega_e\) from the published RL prior, the grid unit is \(h=\max_e|\omega_e|/(2^{24}-1)\). The integer difference \(|w_1-w_0|\) determines ranks and ties, and \(G_{\rm MWPM}=h|w_1-w_0|\) expresses the gap in input-weight units. With only detector \(77\) lit at \(d=3,Z,T=10\), the grid gives \(3.761776336\) and the original edge weights give \(3.761776731\).

For qLDPC codes we use a prediction-relative forced gap \citep{wills}. At fixed \(s\), minimize \(w(x)=\sum_{e\in x}\log[(1-p_e)/p_e]\) over the predicted class and over its competitors, allowing all labels. The competing minimum minus the predicted-class minimum gives \(G_{\rm class}\). Both minima are exact on Kunlun.

At row \(516\) (zero-based) in one-round Kunlun \([[18,4,4]],Z\), BP+OSD-CS7 predicted class \(4\) at \(s=7456\). The cheapest competing history uses labels \(\{35,36,64\}\), all inside the active LSD cluster, and gives the measured class \(10\). The global class gap is \(-0.33081\). Requiring the competitor to use an exterior label, with the predicted-class minimum held fixed, changes the gap to \(+0.06504\).

On BB72 and BB144, BP+LSD forces each logical bit in turn away from the prediction. From the cheapest candidate found at the observed syndrome with the opposite bit, we subtract the predictor's feasible correction cost. Either cost can exceed its minimum. This approximate score \(\widetilde G\) is \(+\infty\) if a feasible pair is unavailable. At \(p=0.0055\) the predictors agreed on \(4{,}091\) of \(4{,}440\) BB144 shots. Their scores had opposite signs on \(86\) of them. On shot \(65\) (zero-based), BP+LSD and Relay-BP both predicted class \(3286\) and found the same competing cost. Their reference corrections gave \(-1.95546\) and \(+10.97397\), respectively.

\begin{table}[!htbp]
\centering\footnotesize\setlength{\tabcolsep}{3.3pt}\renewcommand{\arraystretch}{1.1}
\begin{tabular}{@{}lrrrcc@{}}\toprule
Predictor (BB noise rate) & Shots & Kept & Lee / gap errors & \(RR\) [95\% CI] & Cond.\ \(p\)\\\midrule
Kunlun, BP+OSD-CS-7 & 298,109 & 268,298 & 52,939 / 47,642 & \(1.111\;[1.11,1.12]\) & \(< 10^{-15}\) \\
Willow, Google-RL & 350,000 & 315,000 & 6,169 / 4,983 & \(1.238\;[1.21,1.27]\) & \(< 10^{-15}\) \\
BB72, BP+LSD (\(0.004\)) & 6,912 & 6,221 & 77 / 29 & \(2.66\;[2.00,3.84]\) & \(7.99\times10^{-11}\) \\
BB144, BP+LSD (\(0.0055\)) & 4,440 & 3,996 & 81 / 18 & \(4.50\;[3.31,6.01]\) & \(< 10^{-15}\) \\
BB144, Relay-BP (\(0.0055\)) & 4,440 & 3,996 & 23 / 12 & \(1.92\;[1.18,3.55]\) & \(0.0726\) \\
\bottomrule\end{tabular}
\caption{At \(90\%\) retention, \(RR=R_{\rm Lee}/R_{\rm gap}\) compares equal counts per file for one predictor. Gaps use the matching grid (Willow), exact classes (Kunlun), or \(\widetilde G\) (BB). Intervals resample \(1{,}000\)-shot blocks \(4{,}000\) times with fixed masks. Exact conditional hypergeometric tails (three significant figures) are \(\xval{pKunlun}\) (Kunlun), \(\xval{pWillow}\) (Willow), \(\xval{pBicycle}\) (BB144 BP+LSD), and \(\xval{pBand}\) for its band in Table~\ref{tab:matched-dem}(b). These tests assume within-file exchangeability.}\label{tab:transfer}
\end{table}

Each fixed pair of masks leaves \(m\) shots exclusive to each filter. Given \(t\) failures among those \(2m\) shots, exchangeability of their locations within the dataset gives a hypergeometric count for Lee's group, with population \(2m\), \(m\) Lee positions and \(t\) draws. For independent datasets we convolve these counts and take the two-sided tail of the resulting total. Changes in device behavior or initial preparation can violate within-file exchangeability.

On the full Willow \(d=7,Z,T=10\) file, \(\xval{wSevenBlind}\%\) of Lee-retained Google-RL errors had unanimous clusters at \(90\%\) retention. The risk ratio there rose from \(\xval{wNinety}\) at \(90\%\) retention to \(\xval{wEighty}\) at \(80\%\) and \(\xval{wHalf}\) at \(50\%\) (\(\xval{wl}\) versus \(\xval{we}\) errors, \(95\%\) interval \([\xval{wHalfLow},\xval{wHalfHigh}]\)). On Kunlun BP+OSD-CS-7, the gap retained fewer errors in \(\xval{kAll}\) comparisons against Lee and BP convergence across five datasets and six quotas (five fixed retentions and the native BP rate). The Lee/gap ratio reached \(\xval{kHalf}\) for one-round \([[18,4,4]],Z\) at half retention.

In three-round BB72 simulations, \(\xval{bb72Blind}\%\)--\(100\%\) of the Lee-retained failures were cluster-unanimous at \(90\%\) across both noise rates and predictors. At \(p=0.003\), the BP+LSD and Relay-BP risk ratios were \(\xval{smallL}\) and \(\xval{smallR}\) at \(90\%\), then \(\xval{smallE}\) and \(\xval{smallER}\) at \(80\%\). The BB72 comparison at \(p=0.004\) used fewer than the planned \(20{,}000\) gap-scored shots (Table~\ref{tab:transfer}). At this rate, all Lee-retained failures in the full BB144 predictor samples were unanimous (\(\xval{oldL}\) for BP+LSD, \(\xval{oldR}\) for Relay-BP), but its \(\xval{bbSmallN}\) gap-scored rows yielded zero versus zero BP+LSD errors. Independent shots at the calibration-selected \(p=0.0055\) gave the BP+LSD improvement in Table~\ref{tab:transfer}, with \(\xval{bbBlind}\%\) of Lee-retained errors unanimous at \(90\%\) and \(\xval{bbBoth}\) at \(80\%\). For Relay-BP with every shot scored, the conditional test remained inconclusive. Its bootstrap interval uses only \(\xval{bbGroups}\) index blocks.

\begin{table}[!htbp]
\centering\footnotesize\setlength{\tabcolsep}{4.5pt}\renewcommand{\arraystretch}{1.1}
\begin{tabular}{@{}lccc@{}}\toprule
\multicolumn{4}{@{}l}{\textbf{(a) Hardware / matched simulation}, \(Z\) basis}\\
 & Island risk at & Unanimous among & BP+LSD\\
Dataset & zero score (\%) & Lee errors (\%) & \(RR\), Lee/gap\\\midrule
Willow \(d=3\) & 0.994 / 0.631 & 100.0 / 100.0 & 1.246 / 1.191 \\
Willow \(d=5\) & 0.345 / 0.301 & 99.3 / 99.6 & 1.188 / 1.142 \\
Willow \(d=7\) & 0.000 / 0.000 & 98.5 / 98.2 & 1.254 / 1.123 \\
Kunlun \([[18,4,4]]\) & 4.384 / 5.030 & 99.1 / 99.0 & 1.150 / 1.124 \\
Kunlun \([[18,6,3]]\) & 0.554 / 0.598 & 98.6 / 98.5 & 1.061 / 1.063 \\
\addlinespace\midrule
\multicolumn{4}{@{}l}{\textbf{(b) BB144, two-stage filter}, \(p=0.0055\), \(90\%\) retention}\\
Predictor & Errors, band / full & \(RR\) Lee/band (cond.\ \(p\)) & ms/shot, band / full\\\midrule
BP+LSD & 16 / 18 & \(5.06\) (\(< 10^{-15}\)) & 134.53 / 959.14 \\
Relay-BP & 8 / 12 & \(2.88\) (\(0.00197\)) & 148.17 / 972.72 \\
\bottomrule\end{tabular}
\caption{(a) Island risk conditions on accepted zero-score shots. The other columns use BP+LSD at \(90\%\) retention. Willow uses ten rounds and Kunlun one. (b) The band contains the least confident fifth by Lee's score. Full evaluates \(\widetilde G\) on every BB144 shot. Times sum the recorded Lee and prediction costs on every shot (including Relay-BP when used) and the gap calls on the indicated rows, divided by all incoming shots. Both tables use the same conditional test.}\label{tab:matched-dem}
\end{table}

\emph{Matched noise models.} We sampled \(50{,}000\) independent shots per dataset from the same published Willow DEM or independent Kunlun column priors used for decoding. Island decoding used \(2{,}000\) shots at Willow distance seven to match the hardware sample, with zero failures among \(\xval{distanceHW}\) accepted hardware shots and \(\xval{distanceCap}\) accepted model shots. Elsewhere, zero-score errors persisted under the model. Relative to the local \(0.1\%\) cutoff, Willow \(d=3\) already showed \(\xval{wDEM}\) percentage points of excess in simulation, with a further \(\xval{wDiff}\) on hardware. For Kunlun \([[18,4,4]]\), the corresponding differences were \(\xval{kDEM}\) and \(\xval{kDiff}\) points. At least \(\xval{blindFloor}\%\) of Lee-retained BP+LSD errors were cluster-unanimous in every simulated dataset (Table~\ref{tab:matched-dem}a). The hardware differences include sampling variation and leave the physical source of any discrepancy unresolved.

For PyMatching at \(90\%\) retention on the ten-round Willow \(Z\) memories, the Lee/gap risk ratios at \(d=3,5,7\) were 1.413, 2.040 and 3.544 on hardware and 1.436, 2.282 and 3.677 in the matched simulations. The calibrated models reproduce the ordering across the three patches, each of which has its own noise calibration.

\emph{Cost of gap filtering.} The filter accepts the safest \(80\%\) by Lee directly and ranks the remaining fifth by gap. Of the cluster-unanimous failures rejected by full gap filtering, \(\xval{bbSafe}\%\) lay in that safest \(80\%\) for BB144 BP+LSD and \(\xval{bbRelaySafe}\%\) for Relay-BP. On Willow at distances five and seven, the corresponding Google-RL shares were \(\xval{wSafeLo}\%\)--\(\xval{wSafeHi}\%\). The BB144 band thus contained most of the unanimous failures flagged by the full gap.

On Willow \(d=3,X,T=10\), Lee and the gap each retained \(40{,}000\) shots at \(80\%\), with \(34{,}942\) shared and \(5{,}058\) exclusive to each filter. Applying each mask to both predictors gave \(RR=\xval{xm}\) for PyMatching and \(\xval{xg}\) for Google-RL. Only \(\xval{xDistinct}\) gaps occurred (\(\xval{wDistinct}\) on \(d=7,Z,T=10\)). The largest tie contained \(\xval{xTies}\) shots and \(\xval{xCut}\) tied at half retention.

\section{Discussion, limitations and outlook}\label{sec:discussion}
Lee et al.\ ask which circuit properties make cluster scores predictive \citep{lee}. For a locally unanimous prediction, comparing the shortest correct and failing histories in the full circuit gives three distinct low-noise limits (Table~\ref{tab:blindlimits}). At finite noise the number and probabilities of exterior histories also matter. Selected detector checks and the logical bit bound the part of their mass that causes failure. Exterior distance can also refine selection, as the distance-five example shows (Section~\ref{sec:blind}). On hardware, zero-score island failures show that local certainty can accompany a wrong outcome. For an external predictor the cluster test describes the LSD search space. The record identifies the logical error, while attributing it to a particular physical fault history requires a noise model \citep{xiao}.

Reweighted priors and forced alternative classes can rank shots \citep{xie,wills}. Class probabilities can certify an optimal logical decision at fixed syndrome \citep{krish}, and certified non-degenerate optima on sampled shots can bound a decoding benchmark \citep{banfi}. In three-round BB144 \(Z\) memory at \(p=0.002\), the baseline island decoder made 710 errors in evaluation and 724 in validation at full retention. Global Relay-BP made 13 and 21. At \(10\%\) discard, islands made 28 and 24 accepted errors, while Lee and Xie each made zero in both samples. The absolute \(10^{-4}\) noninferiority margin was wide enough to accommodate this excess risk (Appendix~\ref{app:quota}). The baseline is uncompetitive for BB144 memory deployment in this regime. Its strict locality lets us certify its model risk, diagnose blind spots and measure the retention lost to the nullity cap. Postselected thresholds address how retained risk scales across larger code families under specified noise assumptions \citep{english}.

For a searched set \(S\), Theorem~5.6 of Molavi, Saad and Albarghouthi \citep{molavi} gives \(\Prob(B\cap S)\le\Prob(B)\le1-\Prob(S\setminus B)\), which is exactly the marginal failure interval in Proposition~\ref{prop:bilateral}. They estimate unresolved mass by sampling. Their largest completed worst-case rate-drift test used \(d=3,T=3\) (their Sec.~8.2), with larger one-round accuracy tests. In our \(d=7,T=3\) calculation, the product law bounds the faults accompanying a heavy failure. The two boundaries of the patch constrain which heavy failures can occur. The bound on accompanying faults carries over to other finite product models satisfying the same locality conditions.

Kirtchakov computes logical risk from a syndrome-space character sum for a fixed surface-code lookup decoder \citep{kirt}. Our sum tracks which regions a syndrome grows and whether the resulting prediction is accepted. Test generation, decoder-aware code selection and targeted sampling can guide searches for unresolved faults \citep{ye,zhuang,failfast}. Extending exact replay requires tracking information crossing a region boundary, such as messages in autonomous qLDPC decoders \citep{midha} or data shared by adjacent windows \citep{skoric}. In trapped-ion memory simulations, low-confidence windows can invoke a stronger solver \citep{meinking}. A bound for such a scheme would need to reproduce those exchanges or bound how often they change the decision.

On Willow's ten-round distance-seven \(Z\) patch, the nullity cap accounts for most rejections. Running a stronger solver on those records would give two measurable quantities for a preparation that can be retried. How many more shots would be retained, and how often would the additional predictions be wrong?

\paragraph{Acknowledgments.}
I thank my parents, Luigi Stefano Scavino Montero and Isabel Betzabe Alfaro Ninahuanca, for the financial support that gave me time to pursue this research and, above all, for their faith in this project. I thank my sister, Luciana Franceska Scavino Alfaro, for her understanding and support throughout this time.

I am grateful to the people and institutions that make scientific publications and data openly accessible. In particular, I thank Google Quantum AI for releasing the measurement records from its distance-3, -5 and -7 surface-code memory experiments on Willow, and Ke Wang and colleagues for sharing the measurements from their \([[18,4,4]]\) and \([[18,6,3]]\) code experiments on Kunlun. These records allowed me to compare decoders on the same experimental shots and to study when a confident prediction can still be logically wrong.

\paragraph{Data and code availability.}
The Willow and Kunlun deposits provide the experimental records \citep{willowdata,kunlundata}. The accompanying package provides the island decoder, deterministic finite-model calculations, paired hardware counts, comparisons of deployable decoders with first-stage confidence screening and second-stage gap filtering, and synthetic controls matched to the detector error model. Version 1.0.0 is archived on Zenodo (\href{https://doi.org/10.5281/zenodo.24794318}{doi:10.5281/zenodo.24794318}). The corresponding source code is available on \href{https://github.com/vicenzoscavino1999/qec-structural-blind-spots/tree/v1.0.0}{GitHub (v1.0.0)}. Reproduction commands and input hashes appear in Appendix~\ref{app:repro}.

\paragraph{Statement on computational and editorial tooling.}
The author used computer-assisted enumeration, symbolic and numerical calculations, and a language model for computational and editorial assistance. The author takes responsibility for the proofs, code, analyses and text.

\appendix
\section{Proofs and finite witnesses}\label{app:proof}
\subsection{Restriction, union and termination of growth}
The ambient incidence, thresholds and local tie rule stay fixed in an isolated replay. At each tick solvability is tested on \emph{admitted} columns. A region that has stopped can join an active neighbour. Only after growth ends does the solver take the prescribed internal closure, including columns that never fired. An admitted column has all its endpoints inside the resulting island.

\emph{Restriction.} Fix a visible history \(f\) and a component \(V\) of \(G_D[Y(f)]\). The endpoints of each occupied visible label form a clique, so \(f_V=\{e\in f:\partial e\subseteq V\}\) has initial syndrome \(Hf|_V\). Compare the full run with the replay of \(f_V\). For every label incident to \(V\), even one leading outside it, use its counter capped at \(\theta_e=\max(2,|\partial e|)\). With \(A_t\) the emitting detectors in a tick, the capped update is
\[
 c_e(t+1)=\min\{\theta_e,c_e(t)+|\partial e\cap A_t|\}.
\]
Initially the incident counters agree and the active regions in \(V\) coincide. Suppose they still agree before an update. The same local solvability tests select the same emitters in \(V\). If an outside detector \(u\) emitted into any incident label, choose \(v\in\partial e\cap V\). The emitter \(u\) was visited, hence \(u\in Y(f)\), and \(u,v\) share \(e\). The edge \(uv\) in the \emph{induced} graph \(G_D[Y(f)]\) would put \(u\) in \(V\), a contradiction. In the replay there are no outside emitters by induction. The counter increments therefore agree on \emph{every} incident label, pending or admitted. A newly firing label adds all its endpoints in the full run, placing them in \(Y(f)\) and hence in \(V\). The replay makes identical additions, merges and local tests. Induction yields equality of records through stopping, with idle ticks ignored. A cancelled physical component with no seeds has identical empty growth in both runs.

\emph{Union.} Superpose compatible isolated traces. Their detector sets and incident-label sets are disjoint, since two endpoints in a common label would be adjacent. Up to a putative first differing update, each trace has its isolated counters, queues and solvability tests. The same labels therefore fire and add exactly their isolated endpoints, contradicting a first difference. Induction over a finite family gives the union property when solvers use the specified local records and disregard the last global tick.

\emph{Termination.} A tick in an unresolved region either advances a nonsaturated incident counter or all incident labels have fired and their endpoints have joined. In the latter case the region contains its entire ambient incidence component and all its visible columns. A reachable syndrome restricted to those rows is solvable there, contradicting activity. Since the circuit has finitely many bounded counters, growth terminates on every reachable input. The argument allows its duration to depend on the circuit.

\subsection{Proof of Theorem~\texorpdfstring{\ref{thm:recompose}}{1}}
\emph{From a history to its pieces.} Given \(x\), put \(J=x\cap E_0\) and \(f=x\cap E_+\). In each connected component \(V\) of \(Y(f)\) take the labelled set \(f_V\) defined above. Every occupied label lies in exactly one such set. There is no component consisting solely of unattached growth: an observed island descends from a lit detector, which must touch an occupied column. A component with no observed island can still contain a cancelled fault set. By restriction, running \(f_V\) reproduces its records and enriched support \(V\). Thus each \(f_V\) is a decoration. Different components have disjoint supports with no edge between them.

\emph{Inverse and solver outputs.} Let \((\Gamma,J)\) consist of compatible decorations and silent labels. Their visible fault sets are disjoint because a common label would have a detector in both supports. Form their union \(f\). Its syndrome is the XOR of the individual syndromes. Union of the traces reproduces the same records, and \eqref{eq:enriched} gives exactly the union of their connected enriched supports. Compatibility makes those supports precisely its induced connected components. Taking components is inverse to forming their union. Adding \(J\) is independent of both maps. Under both descriptions each solver receives the same labelled record. Valid local corrections extend by zero to a valid sum on every detector row, their marks add in \(\mathcal L\), and silence contributes only its true mark. The acceptance predicate is the conjunction by hypothesis. When \(\Gamma=\varnothing\), \(f=\varnothing\) and \(x=J\) can be any all-silent history, including the empty history. A nonempty visible \(f\) with \(Hf=0\) instead has nonempty enriched support. This is a bijection of labelled sets even if some histories have probability zero. \qed

\subsection{Proof of Proposition~\texorpdfstring{\ref{prop:bilateral}}{1}}
\emph{Count the visible pieces.} For \(p_e<1\) on \(E_+\), factor out the visible empty-history probability \(P_\varnothing(E_+)\) and put \(\lambda_e=p_e/(1-p_e)\). A decoration \(\gamma\) has support \(V_\gamma=Y(\gamma)\), odds \(m_\gamma=\prod_{e\in\gamma}\lambda_e\), and residual mark \(r_\gamma\) for the chosen solver. Let \(t\) specify the solver and the population counted. Set \(h_t(\gamma)=1\) for all shots, or equal to its acceptance bit for accepted shots. For an available detector set \(S\), let \(D_t(S)\) be the odds-weighted class vector of compatible families in \(S\). Write \(N[V]\) for the ambient closed neighbourhood. At \(v\in S\),
\begin{align}
D_t(\varnothing)&=\mathbf e_0,\nonumber\\
D_t(S)&=D_t(S\setminus\{v\})+
 \sum_{\substack{\gamma:\ v\in V_\gamma\\V_\gamma\subseteq S}}
 m_\gamma h_t(\gamma)\,\mathbf e_{r_\gamma}*D_t(S\setminus N[V_\gamma]).\label{eq:dp}
\end{align}
Here \(\mathbf e_r\) is a unit mass and \((a*b)_r=\sum_u a_u b_{r\oplus u}\). Either a family leaves \(v\) unoccupied or it contains exactly one decoration covering \(v\). In the latter case incompatible choices are eliminated by the closed neighbourhood. Conversely every family in the recursive complement can be joined to the chosen decoration. With labelled multiplicities this is a partition, proving the equation by induction on \(|S|\). The same recursion tree accepts any number of solver-dependent label vectors.

\emph{Restore silent faults.} Convolve with the normalized distribution
\[
 \nu_0=\mathop{*}_{e\in E_0}\big[(1-p_e)\mathbf e_0+p_e\mathbf e_{\ell_e}\big].
\]
The class vector is \(P_\varnothing(E_+)\,\nu_0*D_t(D)\). The inactive-factor product appears once, including for an empty family. These vectors count each covered full history exactly once by Theorem~\ref{thm:recompose}. In Boolean-circuit language the branch sums are deterministic and the restricted choices decompose over disjoint live variables. To interpret this as a smooth deterministic decomposable negation-normal form, complete each branch with the absence literals for all excluded labels, or factor their common absence probabilities into \(P_\varnothing(E_+)\) and give the unused literals unit odds weight. Omitting the absence factors from an unnormalized Bernoulli calculation would change \(Q\). If any \(p_e=0\) or \(1\), evaluate the finite Bernoulli sums directly. Equivalently, each class mass is a polynomial on the closed probability cube with the decoder fixed, so take its limit from the interior. No division by a vanishing absence probability is required.

\emph{Bound the missing mass.} Take \(Q\) as the sum of the all-shot vector, \(f_{\rm cov}\) as its mass on nonzero marks, and \(a,b\) from the accepted vector. The uncovered probabilities \(u=\Prob(B\cap A,\mathrm{uncovered})\), \(v=\Prob(A,\mathrm{uncovered})\) obey \(0\le u\le v\le\varepsilon\). The three unconditional bounds follow for any \(b\) by adding at most \(\varepsilon\). For \(b>0\) the conditional risk is \((a+u)/(b+v)\). For fixed \(v\) its minimum occurs at \(u=0\) and its maximum at \(u=v\). Since \(a\le b\), maximizing or minimizing over \(v\) gives exactly \eqref{eq:band}. If \(b=0\), then \(a=0\). A positive uncovered acceptance would define a risk in \([0,1]\), but the covered data alone need not establish any acceptance. With zero total acceptance \(R\) is undefined. \qed

\subsection{Proof of Theorem~\texorpdfstring{\ref{thm:blind-risk}}{2}}
\emph{Conditional law.} Fix \(s\) with \(\Prob(Hx=s)>0\). If \(a_s>0\), suppress all labels outside the interior union. Each island uses disjoint labels with columns supported on its detector rows. Interior solutions to \(Hx=s\) form the Cartesian product of local solution spaces. The product law separates on this event; normalization per island gives independent class variables with distributions \(\pi_i\). Their full interior class is their XOR, with the identity mass for the empty family. Thus the conditional interior failure probability is \(q_{\rm XOR}\). Partitioning the full conditional law on \(E_{\rm supp}\) proves \eqref{eq:mix}. For \(a_s=0\) this conditional interior distribution is unnecessary. For \(s=0\), \(U(0)=\varnothing\) under the stated growth rule, \(a_0=P_\varnothing\), and on the empty interior the predicted and true marks are zero.

\emph{Rank test.} If \(y\) is an interior solution, the full set of interior solutions is \(y+\ker H_U\). They have a single class precisely when \(\ker H_U\subseteq\ker L_U\). The stacked kernel is \(\ker H_U\cap\ker L_U\), a subspace of \(\ker H_U\). Both matrices have the same domain, so rank--nullity makes inclusion equivalent to equality of the two kernel dimensions, or
\[
 {\rm rank}_{\F}\begin{pmatrix}H_U\\L_U\end{pmatrix}={\rm rank}_{\F}H_U.
\]
Under strictly positive local priors every reachable class has positive mass, so the MLC posterior has a class of mass one exactly when that class is unique. If any island admits a second class, fixing all other interior solutions produces a second class on their union. Conversely, unique classes on every island have a unique XOR. A zero local score therefore gives \(q_{\rm XOR}=0\), leaving exterior histories as the sole possible source of conditional failure.

\emph{Exponent and limiting risk.} For a weight-\(j\) history, positive homogeneous scaling gives
\[
 \Prob_p(x)=p^j\!\prod_{e\in x}\kappa_e+O(p^{j+1})
\]
because all absence factors tend to one. There are finitely many histories. Leading coefficients \(a_C,a_F\) obtained by summing over the respective minimum histories are strictly positive whenever the sector exists. Dividing the failing mass by the total syndrome mass gives the three finite cases in Theorem~\ref{thm:blind-risk}. In a tie the limit is \(a_F/(a_C+a_F)\); for \(F>C\) it is asymptotic to \((a_F/a_C)p^{F-C}\). If \(F<C\) the correct term has strictly higher order. We have proved, in this fixed-policy, positive-slope setting,
\[
 w_{\rm ext,fail}< w_s(\hat c) \quad\Longleftrightarrow\quad
 \lim_{p\downarrow0}\Prob_p(B\mid s)=1 .
\]
For \(F=\infty\), \(C\) is finite by interior feasibility, and conditional failure is identically zero on the reachable domain and \(\Delta=+\infty\). If \(\dc=+\infty\) then no competing class exists. The limits above are taken through positive \(p\), even if the syndrome has zero probability at \(p=0\). If a retained mechanism scales with a different power, counting its label with unit cost need not give this exponent. The first-order channel derivatives in the two BB instances were checked against the detector-and-mark signatures of their mechanisms. \qed

\subsection{Exterior distance and the half-distance witness}
\emph{Class distance.} For distinct classes \(c,c'\) attainable at the same syndrome \(s\), choose minimum histories \(x_c,x_{c'}\). Their symmetric difference has zero syndrome and nonzero mark \(c\oplus c'\), giving \(d(c\oplus c')\le |x_c\oplus x_{c'}|\le w_s(c)+w_s(c')\). An unattainable class has weight \(+\infty\) by convention.

\emph{Lemma~\ref{lem:exterior-gap}.} Suppose \(F<\infty\), and choose the failing class attaining \(F\). Apply the class-distance inequality to it and the predicted class. Since \(d(c\oplus\hat c)\ge\dc\), we get \(F+C\ge\dc\). Substitute into \eqref{eq:gap}; a feasible interior solution also gives \(C\le w_{\rm loc}\). If \(F=\infty\), every history has the predicted class at this syndrome and the gap bounds hold trivially.

\emph{Remark~\ref{rem:half-distance}.} Any correct history \(y\) has \(|x|+|y|\ge d(Lx\oplus\hat c)\). Hence \(C\ge d(Lx\oplus\hat c)-|x|\ge|x|\ge F\). Strict inequality in the hypothesis gives \(C>F\). Substituting a uniform upper bound \(W\) for \(w_{\rm loc}\) in Lemma~\ref{lem:exterior-gap} gives its uniform bound. A sampled maximum gives a lower bound on the maximum over the full family.

\begin{table}[!htbp]
\centering\celltab\begin{tabular}{rrr}
\toprule Lower \(\Delta\)&Upper \(\Delta\)&Accepted failing histories\\\midrule
2 & 2 & 320 \\
4 & 4 & 1,640 \\
5 & 6 & 1,440 \\
6 & 8 & 528 \\
7 & 10 & 96 \\
9 & 11 & 8 \\
\bottomrule\end{tabular}
\caption{Certified exponent brackets for individual BB144 final-readout histories. The last row has \(w_{\rm loc}=0\) and uses the circuit-distance lower bound.}\label{tab:gap}
\end{table}
For each bicycle code, a search over syndrome and logical parity excludes cycles below the distance lower bound. Transport within an orbit preserves both the syndrome equations and the comparison with the predicted logical class. An explicit logical cycle supplies the upper bound. At empty syndrome \(C=0\), so the lower bound on circuit distance also bounds the gap in the last row of Table~\ref{tab:gap}.

\subsection{Proof of Proposition~\texorpdfstring{\ref{prop:obstruction}}{2}}
Use a core with two detectors, one binary column between them, and one unary column at each endpoint. Mark exactly one unary. At zero syndrome the kernel consists of the empty set and the full three-label cycle. The latter is logical. The growth rule has no lit detectors and \(U(0)=\varnothing\), so \(\ext(0)=3\). Give each label the same probability \(0<q<1\). Add \(m\) vertex-disjoint triangles, all unmarked, each of whose three edges has rate \(q\). The maximum detector incidence degree is two throughout. Any cycle with nonzero mark must include the core cycle. Adding disjoint triangle edges cannot shorten its exterior weight.

A triangle has zero syndrome if and only if all its edges are absent or all present. Its empty probability conditional on zero syndrome is \(c=(1-q)^3/[(1-q)^3+q^3]\), strictly between zero and one. The syndrome constraints factor by connected components. If \(a\) is the core's conditional empty probability (\(a=c\) in this construction), then
\[
 \Prob(x\subseteq U(0)\mid Hx=0)=a c^m,\qquad
 \delta_m(0)=1-a c^m .
\]
Taking the supremum gives one while keeping \(\ext\), maximum degree and \(q\) fixed. The supremum is never attained at finite \(m\). Only the core carries a logical mark, so the conditional failure remains \(1-c\) at every \(m\). \qed

\subsection{Projection bound and the two surface witnesses}
Assume \(a_s>0\). Write \(x_{\rm out}=\Prob(Hx=s,x\not\subseteq U)\). Its true denominator is \(a_s+x_{\rm out}\). Dropping checks outside \(J\) only enlarges the event in its numerator, giving \(x_{\rm out}\le u_{J,1}\). Since \(t/(a_s+t)\) increases in \(t\), the first bound in \eqref{eq:project} follows. For the second, let \(f=\Prob(Hx=s,B)\). Subtracting a correct interior solution makes every failing history a logical cycle without changing its outside labels. Thus \(f\le u_{J,\ext,\mathrm{bad}}\). The disjoint interior-correct mass \(a_s\) implies \(\Prob(Hx=s)\ge a_s+f\), which completes the proof. If \(\ext=\infty\) the failing event is empty and its projected ceiling can be set to zero. Exterior-correct histories may still contribute to \(\delta\).

Let \(H_{J,e}\) be detector column \(e\) restricted to rows \(J\), and \(\ell_e\) its logical bit on this patch. For each Fourier character indexed by \(\chi\in\F^{|J|+1}\), expand
\[
 \prod_e\left[(1-p_e)+p_e\,(-1)^{\chi\cdot (H_{J,e},\ell_e)}
    t^{\mathbf1_{e\notin U}}\right].
\]
Fourier inversion selects the projected syndrome and class. Sum the coefficients at degrees at least \(j\), or subtract the lower degrees from the total. Summing over the logical bit gives the exterior-only mass. A second calculation uses a positive dynamic program on detector parity, logical parity and an exterior count saturated at \(j\). Columns that change no projected bit contribute a separate positive polynomial in the exterior count. For each other column the absent and present integer weights update the parity distribution with probabilities \(1-p_e,p_e\). Marginalizing the twelve detector bits to each prefix and convolving the two exterior counts yields both masses at four, eight and twelve checks for both syndromes. The integer states sum to the product denominator, and both methods give identical masses. Dropping checks admits histories with other syndromes. The failure ceiling also omits correct exterior histories from its denominator.

\begin{table}[!htbp]
\centering\celltab\begin{tabular}{rrrrr}
\toprule Syndrome & \(\ext\) & Checks & Upper \(\delta(s)\) & Upper \(\Prob(B\mid s)\)\\\midrule
14 & 1 & 4 & 0.862950 & 0.786318 \\
14 & 1 & 8 & 0.681573 & 0.411106 \\
14 & 1 & 12 & 0.271198 & 0.036119 \\
16778323 & 3 & 4 & 1.000000 & 1.000000 \\
16778323 & 3 & 8 & 0.999984 & 0.999493 \\
16778323 & 3 & 12 & 0.999944 & 0.998117 \\
\bottomrule\end{tabular}
\caption{Nested projections in the distance-seven \(Z\) circuit at \(p=0.0005\). Entries are rounded upward. The larger syndrome is the constructive exterior witness.}\label{tab:projection}
\end{table}
For \(s=16778323\), the unique interior solution \(y\) uses labels \(\{\val{inside}\}\). The exterior history \(x=\{\val{outside}\}\) has the same syndrome and correct logical bit. With odds \(o(x)=\prod_{e\in x}p_e/(1-p_e)\), the conditional exterior probability is at least \(o(x)/(o(x)+o(y))\). The positive first-order physical rates give \(o(y)/o(x)=O(p)\), proving the limit. For \(s=14\), the history \(\{\val{wrong}\}\) has physical bit zero and predicted bit one. Retaining the logical bit in the projection excludes correct exterior explanations from the failure bound.

\section{Certified numerical decisions and shared recurrence benchmarks}\label{app:numeric}
\subsection{Threshold decisions in binary64}
Local MLC enumerates the \(2^\nu\) solutions in an island of binary nullity \(\nu\). The numerical decision is whether the posterior error on each island within the nullity cap is at most \(10^{-3}\). In the synthetic surface circuits the decision prior has physical rate \(0.002\) at every evaluation rate. The hardware calculation uses the released prior for each instance.

Subtracting the largest log weight before exponentiation gives positive class terms with exponents \(x\le0\). To enclose the computed exponential, we bound the rounding in each binary64 operation as well as the error of the approximating polynomial. The calculation uses round-to-nearest integer, binary scaling, and separate multiplication and addition without fused contraction.

For \(-745.25\le x\le0\), take \(k=\operatorname{rint}(\mathrm{fl}(x\,\mathrm{fl}(1/\ln2)))\).
Reduce to \(r=\mathrm{fl}((x-kh)-\mathrm{fl}(kl))\) using high and low parts \(h,l\) of \(\ln 2\). The high part has 32 significant bits, so \(kh\) is exact over the necessary range \(|k|\le1076\). For \(k\ne0\), the ratio of \(x\) to \(kh\) lies in the Sterbenz interval, making the first subtraction exact. For \(k=0\) the reduction returns \(r=x\) exactly. Exact rational comparisons with a series enclosure of \(\ln 2=\sum_{j\ge1}2^{-j}/j\) bound both the reduction error \(\eta\) and \(|r|\le\rho\), with \(\rho<0.347\). A geometric bound on the omitted logarithm terms suffices.

Use a degree-fourteen Taylor polynomial in Horner form with \(c_j=\mathrm{fl}(1/j!)\). The truncation and coefficient errors are bounded by \(e^\rho\rho^{15}/15!\) and \(\sum_{j=0}^{14}|c_j-1/j!|\rho^j\). Put \(S_j=\sum_{i=j}^{14}|c_i|\rho^{i-j}\), \(u=2^{-53}\) and \(\lambda=2^{-1075}\). Round-to-nearest satisfies \(|\mathrm{fl}(z)-z|\le u|z|+\lambda\) even for subnormal results. Applying it to the product and then the sum bounds the absolute error \(e_j\) on each Horner suffix by
\[
 e_j\le e_{j+1}\rho(1+u)^2+S_{j+1}\rho u(2+u)+|c_j|u+(2+u)\lambda,\qquad e_{14}=0 .
\]
The addition propagates the product's absolute rounding allowance by at most \(1+u\) and contributes another \(\lambda\). Together these terms add at most \((2+u)\lambda\sum_{i=0}^{13}[\rho(1+u)^2]^i<3.061\lambda\) before rescaling. Convert to relative error using \(e^r\ge e^{-\rho}\) and include the range-reduction error \(\eta\). Scaling by a power of two is exact for normal results. In the subnormal branch only the final scaling can round, with absolute error at most \(\lambda\). Farther into the negative tail, returning zero meets that same absolute bound. Rational evaluation gives
\[
 |\widehat{\exp}(x)-e^x|\le 3.74u\,e^x+2^{-1075}.
\]
After normalization at least one term equals one. The nullity cap limits the sum to \(4096\) terms, so underflow contributes an additive error. Outward rounding of the log weights, exponentials, sums and final ratio encloses the posterior used in each decision. In the surface catalogues every interval lies entirely on one side of the cutoff. The relative decision margin is the distance to the cutoff divided by the cutoff.

A floating-point zero can arise by cancellation. For \(H=[I_7\mid\mathbf 1]\), mark one unary column and set \(s=\mathbf 1\). The two explanations use the seven unaries or the single unmarked column. At \(p=1/500\) the local error probability is \(1/(1+499^6)>0\), although subtracting the largest class mass from the rounded total gives zero.

For the hardware replay, write each binary64 prior exactly as \(p_e=a_e/d_e\). After cancelling the common denominator, a history contributes an integer factor \(a_e\) for each occupied label and \(d_e-a_e\) for each absent one. Sum these products by logical class. If \(Z\) is their total and \(Z_*\) the largest class sum, the inclusive cutoff is exactly \(1000(Z-Z_*)\le Z\). The smallest class mask breaks an exact tie. This comparison matters even for two unaries with different marks at one lit detector. With priors \(1/4\) and the binary64 value one step above the nearest value to \(1/2998\), the exact risk exceeds the cutoff by about \(8.23\times10^{-20}\) and the shot is rejected. Integer evaluation reproduced the predictions, zero scores and acceptance decisions on all \(397{,}920\) hardware shots with a defined posterior.

\subsection{Transport between the implemented and ideal model}
Let \(p_e\) be the implemented binary64 DEM probability treated as an exact rational, and \(q_e\) the corresponding probability derived from the intended circuit channels. On their common support the two finite product laws have likelihood ratio
\[
 \prod_{e\in x}q_e/p_e\ \prod_{e\notin x}(1-q_e)/(1-p_e).
\]
For a two-sided positive finite bound, deterministic labels must agree under both laws and are removed as unit factors. A mismatch of supports precludes such a bound. For the remaining labels, per-label minima and maxima bound this expression by \(R_{\min}\) and \(R_{\max}\) uniformly over histories. Summing preserves the bounds for every event. For a conditional probability one transports numerator and denominator with the appropriate opposite endpoints, or jointly encloses accepted failures and accepted correct shots. The result applies to fixed event definitions, including the decoder's decisions.

For independent components of the depolarizing channels, the circuit probabilities use \((1-4p/3)^{1/2}\) and \((1-16p/15)^{1/8}\). Integer squaring and eighth powers enclose the respective roots between rational endpoints on a \(2^{-320}\) grid. Columns with identical projected detector and logical signatures merge with XOR probability \(q+c-2qc\), monotone in each argument on the interval used here, below one half. Propagating the endpoints gives \([q_e^-,q_e^+]\). For \(R_{\max}\) use \(\max(q_e^+/p_e,(1-q_e^-)/(1-p_e))\) in each factor. For \(R_{\min}\) use \(\min(q_e^-/p_e,(1-q_e^+)/(1-p_e))\).

\begin{table}[!htbp]
\centering\celltab\begin{tabular}{rrrr}\toprule
\(d\)&Physical \(p\)&Upper \(10^{12}(1-R_{\min})\)&Upper \(10^{12}(R_{\max}-1)\)\\\midrule
5 & 0.002 & 0.050815 & 17.096890 \\
5 & 0.0005 & 0.050004 & 70.235564 \\
5 & 0.0001 & 0.058342 & 399.119565 \\
5 & 1e-05 & 5027.038740 & 0.073963 \\
7 & 0.002 & 0.106986 & 37.609045 \\
7 & 0.0005 & 0.106267 & 155.463202 \\
7 & 0.0001 & 0.123267 & 880.084307 \\
7 & 1e-05 & 11074.361425 & 0.156049 \\
\bottomrule\end{tabular}
\caption{Directed likelihood-ratio bounds. Subtract the third column times \(10^{-12}\) from one to obtain a lower bound on \(R_{\min}\). Add the fourth column times \(10^{-12}\) to one for an upper bound on \(R_{\max}\).}\label{tab:bridge}
\end{table}

\subsection{Computational cost of the shared recurrence}
The available detector subset indexes each recurrence state, so all inner solvers share its successors. The residual-class and acceptance weights depend on the solver and selection rule. Table~\ref{tab:bench} gives the resulting conditional-risk intervals at two maximum island sizes, with identical decision rules in the separate and shared calculations.

\begin{table}[!htbp]
\centering\celltab\begin{tabular}{lrr}\toprule
Local solver & \( |R|_{\max}\le4\) & \( |R|_{\max}\le6\)\\\midrule
LSD & [5332.730, 5333.716] & [5380.903, 5381.888] \\
BP+LSD & [6.940, 7.926] & [7.475, 8.460] \\
MLE & [1.264, 2.250] & [1.671, 2.656] \\
MLC & [1.264, 2.250] & [1.674, 2.659] \\
Relay-BP & [1.264, 2.250] & [1.809, 2.794] \\
\bottomrule\end{tabular}
\caption{Accepted-risk enclosures in units of \(10^{-11}\) for the distance-five, five-round surface circuit at \(p=10^{-5}\). Lower endpoints round downward and upper endpoints upward. Some solvers are indistinguishable at the available certificate width.}\label{tab:bench}
\end{table}
On HGP10 the full class distribution gives the exact probabilities for comparison with the intervals, and the shared recurrence agrees exactly with standalone MLC. The timing in Figure~\ref{fig:arch} starts with the catalogue already constructed. For coupled observables the same calculation uses their joint logical map and class vector.

\subsection{Matched discard on simulated BB144 blocks}\label{app:quota}
Evaluation and independent validation each used \(2{,}000{,}000\) three-round BB144 \(Z\) blocks at \(p=0.002\). Within batches of 100, each filter kept its own subset at a common quota, with fallback predictions eligible. At \(10\%\) discard, islands with MLC made 28 errors in evaluation and 24 in validation, out of \(1{,}800{,}000\) retained blocks per method in each sample. Lee and Xie each made zero in both samples \citep{lee,xie}. The absolute margin of \(10^{-4}\) corresponds to 180 excess errors in expectation per \(1{,}800{,}000\) retained blocks. Against either rival, the upper bounds on excess risk were below \(4.74\times10^{-5}\) in evaluation and \(4.44\times10^{-5}\) in validation. This wide absolute margin accommodates the higher island error rate. At Xie's native discard rate, islands made 589 and 603 errors among \(1{,}988{,}567\) and \(1{,}988{,}199\) retained blocks, respectively. Xie again had zero.

With full retention, islands made 710 and 724 errors versus 13 and 21 for global Relay-BP. Islands had lower risk than Union-Find in both samples. Against global BP+LSD, the interval for the excess risk of islands lay entirely above the margin only in validation. For BB144 memory, the baseline's error counts preclude a competitive deployment claim. Its strict locality makes it a test case for exact certification, blind spots and the retention cost of the nullity cap. The island comparisons in Sections~\ref{sec:shots}--\ref{sec:coverage} use a common acceptance mask. Section~\ref{sec:transfer} compares two filters at equal retention for each predictor.

\section{Compression of the distance-seven surface tail}\label{app:tail}
\subsection{A deterministic stopping witness}
In this graphlike model the initial lit components are obtained by admitting binary edges between lit neighbours at the first tick. A component with even charge, or one with an available boundary unary, is solvable on its connected admitted graph. Initially separate even components retain clock one at the second tick: an initial lit neighbour of an odd component would already have belonged to it. An odd component that keeps growing acquires the closed neighbourhoods of its initial centres as their clocks reach two. Each old internal column is zero on every newly adjoined row. Hence every relation among old columns remains a relation after extension by zero on new columns. Thus a connected ball with nullity exceeding twelve forces rejection for any eventual super-region containing it. This argument requires the witness relations to coexist in a single capped island.

The first-neighbourhood computation excludes \val{excluded} detector centres. Suppose an accepted run emitted on a fourth tick. Its emitting region must contain a predecessor that emitted in the third tick, since merges are monotone and new admissions require emissions. The active predecessor had an interior centre with no admitted unary. Continuing growth would supply the two further increments at its neighbours needed to include \(N^2[v]\). Every one of the remaining \val{centers} interior centres has \(\nu(N^2[v])\ge\val{minnu}>12\). This contradicts acceptance. At the third tick the emitting regions have clocks two or zero before their update, so no additional centre reaches two then. The expanded support on accepted histories is covered by the physical support and the closed neighbourhoods of the initially odd components. The rank computation uses the closed columns of the actual decoder. Arbitrary sparse hypergraphs can have a different stopping radius.

\subsection{Conditioning on both syndrome parity and acceptance}
For an odd interior component, final solvability requires a partner. If its eventual region lacks a unary, a second odd charge must supply even total parity. In this finite patch, the stopping test shows that a unary can enter such a region only through an initially odd component touching a boundary. The finite list of admissible second-tick unions is tested against nonadjacency of the initial components and the joint nullity necessary in their eventual region. It leaves \val{ii} interior--interior pairs and \val{ib} interior--boundary pairs. The event charged to each pair forces the centres lit and the outside neighbours dark. Forcing these parities discounts configurations before integrating the remaining columns. Two qualifying pairs in the same history can only make a positive upper sum larger.

When all initially odd components touch a boundary, construct a reference correction by pairing charges on a spanning tree in each lit component and attaching a unary at a chosen boundary of each odd component. This correction has the observed syndrome. Of the 403 columns, 371 are unmarked binary edges. Each boundary carries 16 unaries, and only those on \(M\) are marked. Summing all detector checks of a zero-syndrome difference counts each binary edge twice, so the two unary parities agree. A nonzero logical mark forces both parities odd and hence a path from \(M\) to \(U\). An interior cycle with a marked edge gives a counterexample on a general two-boundary graph. A component confined to a boundary strip has zero net divergence and carries no such open current to the exterior. For each end domain, we sum over compatible reference anchors and allow any syndrome extension outside the strip. We enumerate local weights up to four with the open-current constraint and impose necessary layer coverage at higher weight. The middle domain contributes its weight polynomial. Dropping the current and coverage constraints gives the full weight law by convolution of the three disjoint domains.

A decoder prediction differing from the reference requires a mixed island, since a zero-syndrome difference confined to one side cannot join the two boundaries. The admissible early unions spanning the strip cannot arise solely from boundary odd components. This leaves an initially even, entirely lit component spanning the strip. Its shortest boundary path is chordless. A two-state parity transfer treats six-vertex geodesics. For longer paths, retain the last three positions, require a private fault at each pending vertex and sum the free faults with an elementary symmetric polynomial. This positive upper sum can count several paths in the same component.

\subsection{Exact-support replacement and numerical screening}
For connected \(S\), the event \(A_S\) makes \(S\) lit and \(N[S]\setminus S\) dark, specifying one component. Let \(n_S\) count its geodesics. At total fault weight \(w\), let \(a_{S,w}\) be the mass of \(A_S\) in the upper-odds measure of the geodesic sum \(G_w\), restricted to at most six occupied labels incident to \(N[S]\). Each such history contributes \(n_S\) copies for this component, giving
\[
 G'_w=G_w-\sum_{6\le |S|\le8}n_S a_{S,w}
                +\sum_{\substack{|S|=8\\ S\ \mathrm{retained}}}a_{S,w}.
\]
The all-lit syndrome on each six-detector geodesic has one internal solution per logical bit. Exact odds products on all \(6{,}301\) paths give \(Z_1>Z_0\) on six. The largest ratio satisfies \(\max_S Z_1/Z_0<1.22024<999\), the threshold for accepting class one. A seven-detector component has odd cardinality and this branch requires even cardinality. Each copy removed from \(G_w\) carries its original odds weight. Restoring one per retained eight-detector component suffices and leaves disconnected components free. Histories outside the subtraction keep their original weights.

\begin{table}[!htbp]
\centering\celltab\begin{tabular}{lrr}\toprule
Support and decision & Distinct supports & Path--support pairs\\\midrule
6 & 6,301 & 6,301 \\
7 & 129,172 & 161,140 \\
8, screen below 900 & 1,655,991 & 2,451,486 \\
8, exact review & 1,080 & 1,567 \\
8, retained & 35,029 & 44,404 \\
\bottomrule\end{tabular}
\caption{Exact detector supports and their geodesic multiplicities. The last column counts path--support pairs. Retained supports still have to satisfy their physical syndrome constraints.}\end{table}
Positive calibration odds make a zero class mass equivalent to infeasibility. At a feasible syndrome \(Z_1=0\) excludes class one, and \(Z_0=0\) makes it certain. Both masses are positive on every screened support. Accepting class one requires \(r=Z_1/Z_0\ge999\). For the binary64 screen \(\widehat r<900\), each monomial has at most twenty inputs rounded from rational odds and twenty rounded products. A positive sum of at most 128 terms adds at most 127 roundings per path. In normal range, positivity preserves the extreme relative factors under addition, so an exponent of 168 suffices per class. Including the rounded division gives
\[
 \frac{(1-u)^{169}}{(1+u)^{168}}\le\widehat r/r
 \le\frac{(1+u)^{169}}{(1-u)^{168}},\qquad u=2^{-53}.
\]
Integer evaluation bounds both relative deviations from one by \(3.742\times10^{-14}\), strictly. In particular \(\widehat r<900\) implies \(r<900.000000000034<999\). Exact rational evaluation determines the class ratios of the \val{band} candidates in the intermediate band, both threshold neighbours and the physical witness. The weight-six witness uses mechanisms \(\val{physical}\), has physical bit zero and is accepted with prediction one.

Project the columns onto \(N[S]\) and group identical projections. Branch on the first group supplying an outstanding parity bit and sum over the free groups to obtain integer coefficients at fixed weight. An independent power-sum expansion uses Newton's identities \(j e_j=\sum_{i=1}^j(-1)^{i-1}e_{j-i}t_i\) in the XOR group algebra. The coefficient of the prescribed parity enforces all lit and dark rows. On four supports, both traversal orders reproduced the \val{controls} coefficients at weights zero through six. The full census used the forward order. For each retained support we round the physical odds outward on separate grids. The resulting probability intervals use units of \(P_\varnothing/2^{23w}\) at weight six and \(P_\varnothing/2^{21w}\) at weight seven. Two disjoint eight-detector lit components would require sixteen lit vertices. Seven graphlike faults can light at most fourteen, so the physical intervals at these weights add without double counting.

\subsection{Non-neutral backgrounds and change of acceptance}
\emph{Proof of Proposition~\ref{prop:completion}.} Fix a total ordering of decorations. For a history in the event defining \(U_{\rm heavy}\), choose its first heavy malignant piece \(\gamma\). The complement \(y=x\setminus\gamma\) includes \emph{every} occupied silent label. Recomposition identifies the complement's standalone acceptance and residual with the combined contribution of those remaining labels and pieces.

\emph{(i) Above the cutoff.} Histories of weight \(N>K\) have total probability at most \(T_{K+1}\).

\emph{(ii) Neutral complement.} Suppose \(n=N=w+j\le K\), where \(w=|\gamma|\ge6\) and \(j=|y|\). An empty complement is neutral. A nonempty complement is neutral exactly when it accepts with residual zero, including its silent marks. XOR and conjunction then make the full history an accepted failure of weight \(n\). Charging each full history once, at its total weight, costs at most \(\sum_{n=6}^K f_n\).

\emph{(iii) Non-neutral complement.} Here \(1\le j\le K-w\). Write \(P(x)=\Prob(X=x)\) for a full point mass. Disjoint label sets satisfy \(P(\gamma\cup y)P_\varnothing=P(\gamma)P(y)\). Isolated weight-\(w\) malignant decorations are distinct accepted failing histories, so their standalone masses sum to at most \(f_w\). The weight-\(j\) backgrounds that reject or accept with nonzero residual have standalone mass at most \(P_\varnothing b_j\). For \(P_\varnothing>0\), dropping compatibility and disjointness in the positive product sum costs at most \(f_w b_j\). Summing the three charges gives \eqref{eq:completion}. In the finite calculation \(b_j\) uses the full weight-\(j\) mass less a certified lower bound on its accepted-correct part, divided by \(P_\varnothing\).

If some \(p_e=1\), cases (i) and (ii) still apply verbatim. For (iii) let \(\mathcal M_w\) be the isolated malignant pieces and \(\mathcal D_j\) the standalone non-neutral backgrounds. A division-free upper charge for each \(w,j\) is
\[
 \sum_{\gamma\in\mathcal M_w}
 \ \sum_{\substack{y\in\mathcal D_j\\y\cap\gamma=\varnothing}}
 \prod_{e\in\gamma\cup y}p_e\,\prod_{e\notin\gamma\cup y}(1-p_e).
\]
It contains every selected compatible pair and only nonnegative extra terms. This form covers all Bernoulli endpoints, including a deterministic marked silent fault. The normalized factors in \eqref{eq:completion} require a positive empty-history mass. \qed

\begin{table}[!htbp]
\centering\celltab\begin{tabular}{rrrrr}\toprule
\(K\)&Accepted-failure sum&Non-neutral background&\(T_{K+1}\)&Heavy ceiling\\\midrule
6 & 6.048841 & 0.000000 & 9.152421 & 15.201262 \\
7 & 6.874499 & 0.161349 & 0.391410 & 7.427257 \\
8 & 6.957586 & 0.248142 & 0.014841 & 7.220568 \\
\bottomrule\end{tabular}
\caption{Components of the heavy ceiling in units of \(10^{-8}\). Every column is rounded upward after rational addition. Summing the displayed rounded components can exceed the displayed final ceiling.}\end{table}

\begin{table}[!htbp]
\centering\celltab\begin{tabular}{lrr}\toprule Law & Lower acceptance & Upper acceptance\\\midrule
DEM & 0.972101270750853 & 0.972103139401496 \\
Circuit & 0.972101270750750 & 0.972103139552622 \\
\bottomrule\end{tabular}
\caption{Distance-seven acceptance intervals with outward-rounded endpoints. For example, the DEM upper endpoint near \(0.97210314\) rounds up to \(0.972104\) at six decimals. The distance-five comparison uses the exact intervals.}\label{tab:accept}
\end{table}
For a boundary tie with randomized acceptance, the selected mass and accepted-failure mass are affine in the tie fraction. Their ratio on a segment with positive denominator is monotone or constant, since its derivative has constant sign. It suffices to check segment endpoints and all feasible changes of the active lower envelope when a certified band replaces an exact segment. The global lower bound for the distance-five rule over that domain is divided by the global upper distance-seven risk. This order of extrema gives a factor valid for any compatible actual distance-seven acceptance.

\section{Paired hardware results and variation across records}\label{app:hardware}
\setlength{\intextsep}{8pt plus 2pt minus 2pt}
\setlength{\abovecaptionskip}{5pt}
\subsection{Reading the tables}
W3, W5 and W7 denote Willow at distances three, five and seven. K4 and K6 denote Kunlun \([[18,4,4]]\) and \([[18,6,3]]\). The following letter gives the logical basis, and the final digits the number of rounds. Each starred sample is a subset of its unstarred counterpart (Section~\ref{sec:shots}). The total shot count includes each acquisition only once.

\paragraph{Resampling in file order.} From \(N\) positions draw \(\lfloor N/B\rfloor\) independent, uniformly located, non-wrapping windows of length \(B\) with replacement. If \(r=N\bmod B>0\), draw an independent uniform window of length \(r\). Excluded and unsampled rows keep their positions. Only eligible rows enter the numerator and denominator of each replicate. Endpoints are the \(0.025\) and \(0.975\) inverse empirical quantiles among defined replicates (seed \val{bootseed}). A dash marks an undefined quantity.

\paragraph{Event indicators.} Let \(I_i,C_i\) indicate failure and \(a_i\) inclusion in the common mask, with \(a_i=1\) for the all-shot comparison. Then \(\widehat{\Delta R}=\sum a_i(I_i-C_i)/\sum a_i\). Of the \(n\) included shots, both decoders fail on \(k_I-b=k_C-c\) and both succeed on \(n-k_I-c\), where \(k_I,k_C\) are the marginal failure counts.

\begin{table}[H]
\centering\compacttab\begin{tabular}{lrrrrrrcc}\toprule
Cell&\(n\)&\(k_I\)&\(k_C\)&\(b\)&\(c\)&\(\widehat{\Delta R}\) (pp)&\(B=1{,}000\)&\(B=500\)\\\midrule
W3Z10 & 50000 & 3026 & 2685 & 845 & 504 & 0.682 & [0.550, 0.818] & [0.542, 0.826] \\
W3X10 & 50000 & 3345 & 3196 & 600 & 451 & 0.298 & [0.166, 0.446] & [0.170, 0.444] \\
W5Z10 & 50000 & 1681 & 1333 & 780 & 432 & 0.696 & [0.574, 0.832] & [0.584, 0.828] \\
W5X10 & 50000 & 1964 & 1647 & 844 & 527 & 0.634 & [0.516, 0.780] & [0.498, 0.778] \\
W7Z1 & 50000 & 24 & 20 & 4 & 0 & 0.008 & [0.002, 0.016] & [0.002, 0.016] \\
W7X1 & 50000 & 28 & 29 & 1 & 2 & -0.002 & [-0.010, 0.004] & [-0.010, 0.004] \\
W7Z10 & 2000 & 40 & 33 & 20 & 13 & 0.350 & [-0.305, 0.900] & [-0.261, 0.942] \\
K4Z1 & 63758 & 11775 & 13629 & 950 & 2804 & -2.908 & [-3.095, -2.723] & [-3.096, -2.723] \\
K4X1 & 62429 & 11679 & 13768 & 1143 & 3232 & -3.346 & [-3.556, -3.114] & [-3.546, -3.133] \\
K4Z2 & 10000 & 4245 & 4582 & 376 & 713 & -3.370 & [-4.061, -2.787] & [-4.055, -2.733] \\
K6Z1 & 77397 & 18355 & 20385 & 849 & 2879 & -2.623 & [-2.797, -2.456] & [-2.790, -2.463] \\
K6X1 & 84525 & 20971 & 22847 & 783 & 2659 & -2.219 & [-2.371, -2.081] & [-2.364, -2.075] \\
W3Z10$^*$ & 49744 & 3012 & 2669 & 841 & 498 & 0.690 & [0.553, 0.826] & [0.547, 0.834] \\
W5Z10$^*$ & 49936 & 1678 & 1331 & 778 & 431 & 0.695 & [0.573, 0.831] & [0.582, 0.829] \\
K4Z1$^*$ & 63630 & 11754 & 13602 & 949 & 2797 & -2.904 & [-3.091, -2.719] & [-3.093, -2.718] \\
\bottomrule\end{tabular}
\caption{Paired failures at full retention, including fallback predictions. The observed risk difference \(\widehat{\Delta R}\) (islands minus comparator) and its 95\% block intervals are in percentage points (pp).}\label{tab:dt}
\end{table}
\begin{table}[H]
\centering\compacttab\begin{tabular}{lrrrrrrcc}\toprule
Cell&\(n\)&\(k_I\)&\(k_C\)&\(b\)&\(c\)&\(\widehat{\Delta R}\) (pp)&\(B=1{,}000\)&\(B=500\)\\\midrule
W3Z10 & 19469 & 190 & 156 & 66 & 32 & 0.175 & [0.062, 0.267] & [0.067, 0.269] \\
W3X10 & 15507 & 276 & 243 & 67 & 34 & 0.213 & [0.065, 0.373] & [0.074, 0.355] \\
W5Z10 & 10122 & 38 & 39 & 9 & 10 & -0.010 & [-0.108, 0.088] & [-0.100, 0.080] \\
W5X10 & 9631 & 61 & 47 & 22 & 8 & 0.145 & [0.031, 0.272] & [0.031, 0.270] \\
W7Z1 & 46641 & 0 & 0 & 0 & 0 & 0.000 & [0.000, 0.000] & [0.000, 0.000] \\
W7X1 & 46407 & 4 & 4 & 0 & 0 & 0.000 & [0.000, 0.000] & [0.000, 0.000] \\
W7Z10 & 102 & 0 & 0 & 0 & 0 & 0.000 & [0.000, 0.000] & [0.000, 0.000] \\
K4Z1 & 41173 & 1919 & 2140 & 86 & 307 & -0.537 & [-0.629, -0.446] & [-0.633, -0.442] \\
K4X1 & 39750 & 1988 & 2088 & 172 & 272 & -0.252 & [-0.344, -0.139] & [-0.354, -0.143] \\
K4Z2 & 3614 & 489 & 537 & 25 & 73 & -1.328 & [-1.886, -0.774] & [-1.882, -0.795] \\
K6Z1 & 26584 & 258 & 258 & 0 & 0 & 0.000 & [0.000, 0.000] & [0.000, 0.000] \\
K6X1 & 24454 & 163 & 163 & 0 & 0 & 0.000 & [0.000, 0.000] & [0.000, 0.000] \\
W3Z10$^*$ & 19372 & 188 & 154 & 65 & 31 & 0.176 & [0.067, 0.268] & [0.072, 0.269] \\
W5Z10$^*$ & 10107 & 38 & 39 & 9 & 10 & -0.010 & [-0.108, 0.088] & [-0.100, 0.080] \\
K4Z1$^*$ & 41091 & 1915 & 2137 & 85 & 307 & -0.540 & [-0.632, -0.451] & [-0.637, -0.444] \\
\bottomrule\end{tabular}
\caption{Paired failures under the common acceptance mask. Differences and 95\% block intervals are in pp. When \(b=c=0\), every bootstrap difference is zero. Dividing \(n\) by its Table~\ref{tab:dt} counterpart gives retention.}\label{tab:da}
\end{table}

For independent, identically distributed shot pairs, let \(p_{\rm dis}=\Prob(I_i\ne C_i\mid a_i=1)\) in the selected population. Since \(|\Delta R|\le p_{\rm dis}\), observing zero discordances in \(n>0\) pairs gives the one-sided 95\% binomial upper bound \(1-0.05^{1/n}\) on \(|\Delta R|\). In Table~\ref{tab:da}, the \(26{,}584\) accepted K6Z1 pairs include \(258\) joint failures and zero discordances. The bound is \(0.01127\) pp there and \(2.8943\) pp for the \(102\) accepted W7Z10 pairs.

\subsection{Score strata before and after the acceptance cut}
For each \(k/n\) (failures/shots), TB and CP give 95\% intervals in percent from blocks of 1,000 and Clopper--Pearson, respectively. RR divides zero-score risk by positive-score risk. A dash marks an empty stratum or zero risk in the denominator. Both decoders use the island score before selection (Tables~\ref{tab:defined-islands}--\ref{tab:defined-comparator}) and after it (Tables~\ref{tab:acceptedstrata}--\ref{tab:accepted-comparator}). Table~\ref{tab:score-sensitivity} uses blocks of 500.

With zero failures in \(n>0\) shots, the block interval collapses to \([0,0]\). The two-sided independent-binomial CP upper endpoint \(1-0.025^{1/n}\) can be large in the small distance-seven strata. For \(n=0\) the risk is undefined.
\newcommand{\zeroScoreCounts}[1]{\gdef\zeroScoreFraction{#1}#1}
\newcommand{\positiveScoreCounts}[1]{\gdef\positiveScoreFraction{#1}#1}
\ExplSyntaxOn
\NewDocumentCommand{\scoreRatio}{m}{
  \str_if_eq:nnTF {#1} {--} {--}
    {\num[round-mode=places,round-precision=3]{\fpeval{(\zeroScoreFraction)/(\positiveScoreFraction)}}}
}
\ExplSyntaxOff
\newcolumntype{P}[1]{>{\collectcell#1}r<{\endcollectcell}}
\newcommand{\scorehead}{\toprule &\multicolumn{3}{c}{Local score zero}&\multicolumn{3}{c}{Positive local score}&\multicolumn{1}{r}{}\\
\cmidrule(lr){2-4}\cmidrule(lr){5-7}
Cell&\multicolumn{1}{r}{\(k/n\)}&TB 95\%&CP 95\%&\multicolumn{1}{r}{\(k/n\)}&TB 95\%&CP 95\%&\multicolumn{1}{r}{RR}\\\midrule}
\begin{table}[H]
\centering\scriptsize\setlength{\tabcolsep}{2.7pt}\renewcommand{\arraystretch}{1.08}
\begin{tabular}{lP{\zeroScoreCounts}ccP{\positiveScoreCounts}ccP{\scoreRatio}}\scorehead
W3Z10 & 180/18101 & [0.826, 1.129] & [0.855, 1.150] & 644/8715 & [6.850, 7.934] & [6.849, 7.959] & 0.13 \\
W3X10 & 266/14926 & [1.609, 1.961] & [1.576, 2.007] & 582/8987 & [6.000, 6.933] & [5.976, 7.005] & 0.28 \\
W5Z10 & 34/9867 & [0.233, 0.475] & [0.239, 0.481] & 36/551 & [4.054, 8.348] & [4.618, 8.931] & 0.05 \\
W5X10 & 60/9331 & [0.481, 0.836] & [0.491, 0.827] & 40/642 & [4.306, 8.130] & [4.488, 8.388] & 0.10 \\
W7Z1 & 0/46636 & [0.000, 0.000] & [0.000, 0.008] & 0/15 & [0.000, 0.000] & [0.000, 21.802] & -- \\
W7X1 & 4/46406 & [0.002, 0.017] & [0.002, 0.022] & 0/15 & [0.000, 0.000] & [0.000, 21.802] & -- \\
W7Z10 & 0/102 & [0.000, 0.000] & [0.000, 3.552] & 0/1 & [0.000, 0.000] & [0.000, 97.500] & -- \\
K4Z1 & 1756/40056 & [4.200, 4.572] & [4.185, 4.589] & 4774/11997 & [38.937, 40.648] & [38.916, 40.676] & 0.11 \\
K4X1 & 1791/38424 & [4.405, 4.910] & [4.453, 4.877] & 4665/12173 & [37.434, 39.223] & [37.458, 39.193] & 0.12 \\
K4Z2 & 419/3383 & [11.422, 13.552] & [11.293, 13.543] & 1673/3152 & [50.960, 54.948] & [51.317, 54.832] & 0.23 \\
K6Z1 & 125/22551 & [0.462, 0.652] & [0.462, 0.660] & 9687/37239 & [25.467, 26.539] & [25.568, 26.462] & 0.02 \\
K6X1 & 134/23563 & [0.477, 0.661] & [0.477, 0.673] & 10527/41087 & [25.096, 26.073] & [25.200, 26.046] & 0.02 \\
W3Z10$^*$ & 178/18006 & [0.821, 1.129] & [0.849, 1.144] & 644/8675 & [6.880, 7.968] & [6.881, 7.995] & 0.13 \\
W5Z10$^*$ & 34/9852 & [0.233, 0.476] & [0.239, 0.482] & 36/551 & [4.054, 8.348] & [4.618, 8.931] & 0.05 \\
K4Z1$^*$ & 1752/39976 & [4.199, 4.571] & [4.184, 4.588] & 4766/11974 & [38.939, 40.669] & [38.925, 40.686] & 0.11 \\
\bottomrule\end{tabular}
\caption{Island failures on all shots with a defined posterior. Section~\ref{sec:zero-score-risk} uses one ratio per dataset, starred where available, when both strata contain failures.}\label{tab:defined-islands}
\end{table}
\begin{table}[H]
\centering\scriptsize\setlength{\tabcolsep}{2.7pt}\renewcommand{\arraystretch}{1.08}
\begin{tabular}{lP{\zeroScoreCounts}ccP{\positiveScoreCounts}ccP{\scoreRatio}}\scorehead
W3Z10 & 147/18101 & [0.686, 0.931] & [0.687, 0.954] & 585/8715 & [6.229, 7.198] & [6.196, 7.258] & 0.12 \\
W3X10 & 236/14926 & [1.380, 1.775] & [1.387, 1.794] & 594/8987 & [6.093, 7.104] & [6.104, 7.143] & 0.24 \\
W5Z10 & 35/9867 & [0.223, 0.509] & [0.247, 0.493] & 34/551 & [3.806, 8.133] & [4.311, 8.516] & 0.06 \\
W5X10 & 46/9331 & [0.353, 0.658] & [0.361, 0.657] & 45/642 & [4.893, 9.281] & [5.158, 9.267] & 0.07 \\
W7Z1 & 0/46636 & [0.000, 0.000] & [0.000, 0.008] & 0/15 & [0.000, 0.000] & [0.000, 21.802] & -- \\
W7X1 & 4/46406 & [0.002, 0.017] & [0.002, 0.022] & 0/15 & [0.000, 0.000] & [0.000, 21.802] & -- \\
W7Z10 & 0/102 & [0.000, 0.000] & [0.000, 3.552] & 0/1 & [0.000, 0.000] & [0.000, 97.500] & -- \\
K4Z1 & 1937/40056 & [4.635, 5.044] & [4.628, 5.050] & 5653/11997 & [46.127, 48.086] & [46.224, 48.018] & 0.10 \\
K4X1 & 1856/38424 & [4.556, 5.081] & [4.618, 5.049] & 5586/12173 & [45.072, 46.669] & [45.000, 46.779] & 0.11 \\
K4Z2 & 449/3383 & [12.270, 14.445] & [12.146, 14.462] & 1863/3152 & [57.207, 61.005] & [57.365, 60.828] & 0.22 \\
K6Z1 & 125/22551 & [0.462, 0.652] & [0.462, 0.660] & 10630/37239 & [27.991, 29.112] & [28.087, 29.007] & 0.02 \\
K6X1 & 134/23563 & [0.477, 0.661] & [0.477, 0.673] & 11364/41087 & [27.156, 28.123] & [27.226, 28.094] & 0.02 \\
W3Z10$^*$ & 145/18006 & [0.682, 0.930] & [0.680, 0.947] & 583/8675 & [6.239, 7.215] & [6.202, 7.268] & 0.12 \\
W5Z10$^*$ & 35/9852 & [0.224, 0.510] & [0.248, 0.494] & 34/551 & [3.806, 8.133] & [4.311, 8.516] & 0.06 \\
K4Z1$^*$ & 1934/39976 & [4.637, 5.046] & [4.630, 5.053] & 5642/11974 & [46.116, 48.083] & [46.221, 48.018] & 0.10 \\
\bottomrule\end{tabular}
\caption{Comparator failures on the same defined-posterior shots as Table~\ref{tab:defined-islands}.}\label{tab:defined-comparator}
\end{table}

\begin{table}[H]
\centering\scriptsize\setlength{\tabcolsep}{2.7pt}\renewcommand{\arraystretch}{1.08}
\begin{tabular}{lP{\zeroScoreCounts}ccP{\positiveScoreCounts}ccP{\scoreRatio}}\scorehead
W3Z10 & 180/18101 & [0.826, 1.129] & [0.855, 1.150] & 10/1368 & [0.287, 1.334] & [0.351, 1.340] & 1.36 \\
W3X10 & 266/14926 & [1.609, 1.961] & [1.576, 2.007] & 10/581 & [0.836, 2.773] & [0.828, 3.142] & 1.04 \\
W5Z10 & 34/9867 & [0.233, 0.475] & [0.239, 0.481] & 4/255 & [0.000, 2.867] & [0.429, 3.967] & 0.22 \\
W5X10 & 60/9331 & [0.481, 0.836] & [0.491, 0.827] & 1/300 & [0.000, 1.103] & [0.008, 1.843] & 1.93 \\
W7Z1 & 0/46636 & [0.000, 0.000] & [0.000, 0.008] & 0/5 & [0.000, 0.000] & [0.000, 52.182] & -- \\
W7X1 & 4/46406 & [0.002, 0.017] & [0.002, 0.022] & 0/1 & [0.000, 0.000] & [0.000, 97.500] & -- \\
W7Z10 & 0/102 & [0.000, 0.000] & [0.000, 3.552] & 0/0 & -- & -- & -- \\
K4Z1 & 1756/40056 & [4.200, 4.572] & [4.185, 4.589] & 163/1117 & [13.043, 16.265] & [12.573, 16.801] & 0.30 \\
K4X1 & 1791/38424 & [4.405, 4.910] & [4.453, 4.877] & 197/1326 & [12.899, 16.902] & [12.984, 16.886] & 0.31 \\
K4Z2 & 419/3383 & [11.422, 13.552] & [11.293, 13.543] & 70/231 & [24.762, 35.593] & [24.448, 36.672] & 0.41 \\
K6Z1 & 125/22551 & [0.462, 0.652] & [0.462, 0.660] & 133/4033 & [2.768, 3.838] & [2.768, 3.896] & 0.17 \\
K6X1 & 134/23563 & [0.477, 0.661] & [0.477, 0.673] & 29/891 & [2.083, 4.449] & [2.190, 4.641] & 0.17 \\
W3Z10$^*$ & 178/18006 & [0.821, 1.129] & [0.849, 1.144] & 10/1366 & [0.287, 1.336] & [0.352, 1.342] & 1.35 \\
W5Z10$^*$ & 34/9852 & [0.233, 0.476] & [0.239, 0.482] & 4/255 & [0.000, 2.867] & [0.429, 3.967] & 0.22 \\
K4Z1$^*$ & 1752/39976 & [4.199, 4.571] & [4.184, 4.588] & 163/1115 & [13.076, 16.288] & [12.596, 16.831] & 0.30 \\
\bottomrule\end{tabular}
\caption{Island failures on accepted shots, stratified by local score.}\label{tab:acceptedstrata}
\end{table}
\begin{table}[H]
\centering\scriptsize\setlength{\tabcolsep}{2.7pt}\renewcommand{\arraystretch}{1.08}
\begin{tabular}{lP{\zeroScoreCounts}ccP{\positiveScoreCounts}ccP{\scoreRatio}}\scorehead
W3Z10 & 147/18101 & [0.686, 0.931] & [0.687, 0.954] & 9/1368 & [0.282, 1.158] & [0.301, 1.245] & 1.23 \\
W3X10 & 236/14926 & [1.380, 1.775] & [1.387, 1.794] & 7/581 & [0.490, 2.143] & [0.486, 2.467] & 1.31 \\
W5Z10 & 35/9867 & [0.223, 0.509] & [0.247, 0.493] & 4/255 & [0.000, 2.867] & [0.429, 3.967] & 0.23 \\
W5X10 & 46/9331 & [0.353, 0.658] & [0.361, 0.657] & 1/300 & [0.000, 1.103] & [0.008, 1.843] & 1.48 \\
W7Z1 & 0/46636 & [0.000, 0.000] & [0.000, 0.008] & 0/5 & [0.000, 0.000] & [0.000, 52.182] & -- \\
W7X1 & 4/46406 & [0.002, 0.017] & [0.002, 0.022] & 0/1 & [0.000, 0.000] & [0.000, 97.500] & -- \\
W7Z10 & 0/102 & [0.000, 0.000] & [0.000, 3.552] & 0/0 & -- & -- & -- \\
K4Z1 & 1937/40056 & [4.635, 5.044] & [4.628, 5.050] & 203/1117 & [16.369, 20.286] & [15.954, 20.563] & 0.27 \\
K4X1 & 1856/38424 & [4.556, 5.081] & [4.618, 5.049] & 232/1326 & [15.496, 19.552] & [15.487, 19.650] & 0.28 \\
K4Z2 & 449/3383 & [12.270, 14.445] & [12.146, 14.462] & 88/231 & [32.061, 43.636] & [31.806, 44.695] & 0.35 \\
K6Z1 & 125/22551 & [0.462, 0.652] & [0.462, 0.660] & 133/4033 & [2.768, 3.838] & [2.768, 3.896] & 0.17 \\
K6X1 & 134/23563 & [0.477, 0.661] & [0.477, 0.673] & 29/891 & [2.083, 4.449] & [2.190, 4.641] & 0.17 \\
W3Z10$^*$ & 145/18006 & [0.682, 0.930] & [0.680, 0.947] & 9/1366 & [0.282, 1.160] & [0.302, 1.247] & 1.22 \\
W5Z10$^*$ & 35/9852 & [0.224, 0.510] & [0.248, 0.494] & 4/255 & [0.000, 2.867] & [0.429, 3.967] & 0.23 \\
K4Z1$^*$ & 1934/39976 & [4.637, 5.046] & [4.630, 5.053] & 203/1115 & [16.395, 20.319] & [15.983, 20.599] & 0.27 \\
\bottomrule\end{tabular}
\caption{Comparator failures on the same accepted strata as Table~\ref{tab:acceptedstrata}.}\label{tab:accepted-comparator}
\end{table}
\begin{table}[H]
\centering\scriptsize\setlength{\tabcolsep}{3pt}\renewcommand{\arraystretch}{1.08}
\begin{tabular}{lcccccc}\toprule
&\multicolumn{2}{c}{Zero score}
&\multicolumn{2}{c}{Positive, all defined}
&\multicolumn{2}{c}{Positive, accepted}\\
\cmidrule(lr){2-3}\cmidrule(lr){4-5}\cmidrule(lr){6-7}
Cell&Islands&Comparator&Islands&Comparator&Islands&Comparator\\\midrule
W3Z10 & [0.839, 1.131] & [0.689, 0.930] & [6.833, 7.945] & [6.227, 7.228] & [0.296, 1.248] & [0.284, 1.127] \\
W3X10 & [1.592, 1.978] & [1.380, 1.785] & [5.991, 6.976] & [6.098, 7.138] & [0.817, 2.838] & [0.474, 2.128] \\
W5Z10 & [0.231, 0.475] & [0.226, 0.506] & [4.278, 8.621] & [3.970, 8.231] & [0.358, 3.162] & [0.358, 3.162] \\
W5X10 & [0.482, 0.817] & [0.351, 0.643] & [4.288, 8.125] & [4.964, 9.254] & [0.000, 1.087] & [0.000, 1.087] \\
W7Z1 & [0.000, 0.000] & [0.000, 0.000] & [0.000, 0.000] & [0.000, 0.000] & [0.000, 0.000] & [0.000, 0.000] \\
W7X1 & [0.002, 0.017] & [0.002, 0.017] & [0.000, 0.000] & [0.000, 0.000] & [0.000, 0.000] & [0.000, 0.000] \\
W7Z10 & [0.000, 0.000] & [0.000, 0.000] & [0.000, 0.000] & [0.000, 0.000] & -- & -- \\
K4Z1 & [4.181, 4.593] & [4.618, 5.052] & [38.868, 40.619] & [46.109, 48.038] & [12.828, 16.515] & [16.182, 20.333] \\
K4X1 & [4.412, 4.887] & [4.571, 5.053] & [37.463, 39.161] & [45.068, 46.682] & [12.847, 16.901] & [15.401, 19.666] \\
K4Z2 & [11.366, 13.521] & [12.241, 14.411] & [51.230, 54.873] & [57.360, 60.919] & [24.645, 35.859] & [31.559, 44.156] \\
K6Z1 & [0.461, 0.652] & [0.461, 0.652] & [25.536, 26.512] & [28.043, 29.063] & [2.772, 3.870] & [2.772, 3.870] \\
K6X1 & [0.475, 0.664] & [0.475, 0.664] & [25.148, 26.055] & [27.188, 28.105] & [2.148, 4.437] & [2.148, 4.437] \\
W3Z10$^*$ & [0.835, 1.128] & [0.684, 0.926] & [6.867, 7.982] & [6.236, 7.238] & [0.297, 1.249] & [0.284, 1.129] \\
W5Z10$^*$ & [0.232, 0.476] & [0.226, 0.507] & [4.278, 8.621] & [3.970, 8.231] & [0.358, 3.162] & [0.358, 3.162] \\
K4Z1$^*$ & [4.180, 4.591] & [4.620, 5.054] & [38.881, 40.630] & [46.101, 48.047] & [12.858, 16.537] & [16.224, 20.362] \\
\bottomrule\end{tabular}
\caption{File-order bootstrap intervals (95\%, in percent) at \(B=500\). Tables~\ref{tab:defined-islands}--\ref{tab:accepted-comparator} give denominators and intervals at \(B=1{,}000\). The zero-score groups coincide before and after selection.}\label{tab:score-sensitivity}
\end{table}
For the all-shot risk in Table~\ref{tab:dt}, the denominator also includes shots on which the posterior is undefined.

\subsection{Variation by file position and maximum island size}
We split each file at row \(\lfloor N/2\rfloor\). Kunlun supplies no timestamps across preparations. In K4Z1 the groups have \(31{,}741\) and \(32{,}017\) rows. The midpoint is \(138\) rows into the second group, so a difference between halves can reflect preparation. The last column gives the sample SD of \(\widehat{\Delta R}\) over complete, disjoint windows of \(1{,}000\) positions with positive selected counts.
\newcommand{\drifthead}{\toprule &\multicolumn{2}{c}{First half (\%)}&\multicolumn{2}{c}{Second half (\%)}&\\
\cmidrule(lr){2-3}\cmidrule(lr){4-5}Cell&Islands&Comparator&Islands&Comparator&SD of \(\widehat{\Delta R}\) (pp)\\\midrule}
\begin{table}[H]
\centering\celltab\begin{tabular}{lrrrrr}\drifthead
W3Z10 & 6.004 & 5.292 & 6.100 & 5.448 & 0.473 \\
W3X10 & 6.840 & 6.436 & 6.540 & 6.348 & 0.466 \\
W5Z10 & 3.244 & 2.680 & 3.480 & 2.652 & 0.439 \\
W5X10 & 3.980 & 3.336 & 3.876 & 3.252 & 0.500 \\
W7Z1 & 0.040 & 0.036 & 0.056 & 0.044 & 0.027 \\
W7X1 & 0.056 & 0.060 & 0.056 & 0.056 & 0.025 \\
W7Z10 & 1.749 & 1.543 & 2.237 & 1.751 & 1.994 \\
K4Z1 & 19.452 & 22.350 & 17.485 & 20.402 & 0.787 \\
K4X1 & 19.145 & 22.753 & 18.270 & 21.355 & 0.956 \\
K4Z2 & 43.361 & 46.310 & 41.544 & 45.333 & 2.207 \\
K6Z1 & 24.226 & 26.795 & 23.205 & 25.882 & 0.750 \\
K6X1 & 25.758 & 27.831 & 23.862 & 26.229 & 0.663 \\
W3Z10$^*$ & 5.998 & 5.282 & 6.113 & 5.449 & 0.476 \\
W5Z10$^*$ & 3.243 & 2.683 & 3.477 & 2.648 & 0.439 \\
K4Z1$^*$ & 19.459 & 22.353 & 17.486 & 20.400 & 0.788 \\
\bottomrule\end{tabular}
\caption{All-shot risk by file half, including fallback predictions.}
\end{table}
\begin{table}[H]
\centering\celltab\begin{tabular}{lrrrrr}\drifthead
W3Z10 & 0.860 & 0.768 & 1.093 & 0.835 & 0.374 \\
W3X10 & 1.806 & 1.618 & 1.759 & 1.526 & 0.548 \\
W5Z10 & 0.378 & 0.319 & 0.372 & 0.451 & 0.324 \\
W5X10 & 0.831 & 0.665 & 0.436 & 0.311 & 0.452 \\
W7Z1 & 0.000 & 0.000 & 0.000 & 0.000 & 0.000 \\
W7X1 & 0.009 & 0.009 & 0.009 & 0.009 & 0.000 \\
W7Z10 & 0.000 & 0.000 & 0.000 & 0.000 & 0.000 \\
K4Z1 & 4.832 & 5.407 & 4.496 & 4.996 & 0.421 \\
K4X1 & 5.148 & 5.440 & 4.860 & 5.073 & 0.437 \\
K4Z2 & 13.598 & 15.165 & 13.465 & 14.559 & 1.984 \\
K6Z1 & 1.097 & 1.097 & 0.851 & 0.851 & 0.000 \\
K6X1 & 0.634 & 0.634 & 0.697 & 0.697 & 0.000 \\
W3Z10$^*$ & 0.854 & 0.751 & 1.088 & 0.839 & 0.371 \\
W5Z10$^*$ & 0.379 & 0.319 & 0.373 & 0.451 & 0.324 \\
K4Z1$^*$ & 4.830 & 5.411 & 4.497 & 4.999 & 0.422 \\
\bottomrule\end{tabular}
\caption{Accepted risk by file half. Each denominator counts the shots accepted in that half.}
\end{table}

\begin{table}[H]
\centering\celltab\begin{tabular}{lrrr rrr}\toprule
&\multicolumn{3}{c}{Islands}&\multicolumn{3}{c}{Comparator}\\
\cmidrule(lr){2-4}\cmidrule(lr){5-7}
Cell&\(k/n\), size \(>4\)&Lift vs 0&Lift vs \(\le4\)&\(k/n\), size \(>4\)&Lift vs 0&Lift vs \(\le4\)\\\midrule
W3Z10 & 77/1659 & -- & 7.32 & 58/1659 & -- & 6.35 \\
W3X10 & 73/979 & 289.61 & 5.34 & 60/979 & 238.04 & 4.87 \\
W5Z10 & 37/6520 & -- & 20.44 & 39/6520 & -- & -- \\
W5X10 & 56/5619 & -- & 8.00 & 44/5619 & -- & 10.47 \\
W7Z1 & 0/6327 & -- & -- & 0/6327 & -- & -- \\
W7X1 & 4/8049 & -- & -- & 4/8049 & -- & -- \\
W7Z10 & 0/94 & -- & -- & 0/94 & -- & -- \\
K4Z1 & 748/4860 & 1660.84 & 4.77 & 840/4860 & 1865.11 & 4.83 \\
K4X1 & 960/5247 & 937.86 & 6.14 & 1057/5247 & 1032.62 & 6.74 \\
K4Z2 & 332/1151 & -- & 4.53 & 360/1151 & -- & 4.35 \\
K6Z1 & 0/0 & -- & -- & 0/0 & -- & -- \\
K6X1 & 0/0 & -- & -- & 0/0 & -- & -- \\
W3Z10$^*$ & 76/1646 & -- & 7.31 & 57/1646 & -- & 6.33 \\
W5Z10$^*$ & 37/6511 & -- & 20.43 & 39/6511 & -- & -- \\
K4Z1$^*$ & 745/4846 & 1656.03 & 4.76 & 838/4846 & 1862.76 & 4.83 \\
\bottomrule\end{tabular}
\caption{Lift in accepted risk for \(|R|_{\max}>4\) relative to an empty island list or to all accepted shots with \(|R|_{\max}\le4\). Entries are formed by adding exact integer strata before division. A dash denotes an undefined ratio.}\label{tab:lift}
\end{table}
An empty island list gives few or no failures in some datasets, making a ratio to its risk unstable or undefined. Table~\ref{tab:lift} therefore also compares larger islands with all accepted shots of sizes up to four. Figure~\ref{fig:hw}(c) shows individual sizes for three datasets. Counts, binomial intervals and both risk ratios at every observed size are available in the accompanying data.

\subsection{Complete retention--risk curves}
Family A varies the maximum nullity through \(0,2,\ldots,12\) at \(\score\le10^{-3}\). Family B varies the integer ceiling on \(|R|_{\max}\) among accepted shots, among all shots with a defined posterior, and among all shots including fallback. Each curve shows every observed threshold with a positive denominator and uses the same shots for both decoders. Retention is the fraction of the dataset kept. A curve restricted to accepted shots ends at their retention, and the unfiltered point includes all available predictions.

\newcommand{\curvepanel}[3]{\begin{minipage}{.475\linewidth}\centering
\setlength{\unitlength}{1bp}\begin{picture}(212,105)(-24,-14)
\put(90,79){\makebox(0,0){\small\bfseries #1}}
\put(-3,70){\makebox(0,0)[r]{\scriptsize #2\%}}
\put(-3,0){\makebox(0,0)[r]{\scriptsize 0}}
\put(0,-7){\makebox(0,0){\scriptsize 0}}
\put(90,-7){\makebox(0,0){\scriptsize 50\%}}
\put(180,-7){\makebox(0,0){\scriptsize 100\%}}
\put(0,0){\pdfliteral{q #3 Q}}
\end{picture}\end{minipage}}
\newcommand{\curvekey}{\small \textcolor[rgb]{.09,.35,.57}{Blue denotes islands}
and \textcolor[rgb]{.71,.22,.18}{red the comparator}. Squares and solid lines show the nullity filter.
Dashed, dotted and dash--dot lines show the size filters on accepted, defined-posterior and all shots, respectively.
A cross marks the unfiltered risk. Axes give retention and logical risk on a panel-specific linear scale.}
\par\medskip
\noindent{\large\bfseries Retention and risk on Willow}\par\smallskip
\noindent\curvekey\par\medskip
\noindent
\curvepanel{W3Z10}{7}{0.82 G 0.35 w 0 0 m 0 70 l 180 70 l S 0 0 m 180 0 l S 90 0 m 90 -2 l S
0.09 0.35 0.57 RG 0.75 w
[] 0 d 16.4484 0.0000 m 44.8776 2.0857 l 56.3436 5.3671 l 59.2956 7.1641 l 63.6192 8.4314 l 66.7764 9.1110 l 70.0884 9.7591 l S
15.8484 -0.6000 1.2 1.2 re S
44.2776 1.4857 1.2 1.2 re S
55.7436 4.7671 1.2 1.2 re S
58.6956 6.5641 1.2 1.2 re S
63.0192 7.8314 1.2 1.2 re S
66.1764 8.5110 1.2 1.2 re S
69.4884 9.1591 1.2 1.2 re S
[4 2] 0 d 16.4484 0.0000 m 44.7120 2.0934 l 53.5032 3.6334 l 64.1160 6.3448 l 68.1768 7.8150 l 69.6564 8.9927 l 69.9804 9.6198 l 70.0740 9.7097 l 70.0848 9.7596 l 70.0884 9.7591 l S
[1 1.4] 0 d 16.4484 0.0000 m 50.3892 5.7155 l 64.3968 8.2737 l 82.1916 17.6514 l 90.8244 24.0596 l 94.8204 27.9813 l 96.0300 29.8407 l 96.4368 30.4241 l 96.5160 30.6229 l 96.5340 30.7291 l 96.5376 30.7279 l S
[4 1 1 1] 0 d 16.4484 0.0000 m 50.3892 5.7155 l 64.3968 8.2737 l 82.1916 17.6514 l 91.4652 24.8750 l 100.2888 31.3016 l 108.8964 35.1417 l 124.0128 40.4668 l 125.4132 42.3400 l 129.3516 43.5835 l 134.6004 44.4248 l 156.9780 46.0498 l 158.2704 46.6973 l 159.8040 48.4794 l 161.8812 49.1027 l 163.7892 49.8934 l 165.8988 50.5826 l 168.0264 51.8276 l 169.9740 53.1823 l 171.4428 54.0495 l 173.1384 55.0796 l 174.4344 56.4659 l 175.5216 56.9161 l 176.3208 57.4135 l 177.0732 58.1454 l 177.6888 58.4302 l 178.0488 58.7771 l 178.3836 58.9090 l 178.6248 59.1318 l 178.9020 59.4024 l 179.1144 59.5329 l 179.3016 59.7719 l 179.4492 59.9635 l 179.5860 60.0982 l 179.6868 60.2248 l 179.7588 60.2607 l 179.7948 60.2687 l 179.8452 60.2919 l 179.8776 60.3010 l 179.8956 60.2950 l 179.9208 60.3265 l 179.9316 60.3429 l 179.9496 60.3969 l 179.9712 60.4297 l 179.9784 60.4673 l 179.9820 60.4860 l 179.9928 60.5224 l 179.9964 60.5212 l 180.0000 60.5200 l S
[] 0 d 178.3 59.1200 m 181.7 61.9200 l 178.3 61.9200 m 181.7 59.1200 l S
0.71 0.22 0.18 RG 0.75 w
[] 0 d 16.4484 0.0000 m 44.8776 1.8450 l 56.3436 4.7920 l 59.2956 6.3141 l 63.6192 6.7904 l 66.7764 7.2241 l 70.0884 8.0127 l S
15.8484 -0.6000 1.2 1.2 re S
44.2776 1.2450 1.2 1.2 re S
55.7436 4.1920 1.2 1.2 re S
58.6956 5.7141 1.2 1.2 re S
63.0192 6.1904 1.2 1.2 re S
66.1764 6.6241 1.2 1.2 re S
69.4884 7.4127 1.2 1.2 re S
[4 2] 0 d 16.4484 0.0000 m 44.7120 1.8519 l 53.5032 3.2970 l 64.1160 5.5025 l 68.1768 6.5477 l 69.6564 7.3906 l 69.9804 7.8708 l 70.0740 7.9116 l 70.0848 8.0131 l 70.0884 8.0127 l S
[1 1.4] 0 d 16.4484 0.0000 m 50.3892 5.5012 l 64.3968 7.9942 l 82.1916 15.6366 l 90.8244 21.4039 l 94.8204 24.8301 l 96.0300 26.3543 l 96.4368 26.9524 l 96.5160 27.1913 l 96.5340 27.2982 l 96.5376 27.2971 l S
[4 1 1 1] 0 d 16.4484 0.0000 m 50.3892 5.5012 l 64.3968 7.9942 l 82.1916 15.6366 l 91.4652 22.2380 l 100.2888 28.3581 l 108.8964 31.9019 l 124.0128 36.7220 l 125.4132 38.6084 l 129.3516 39.8263 l 134.6004 40.4130 l 156.9780 41.4173 l 158.2704 42.0799 l 159.8040 43.6585 l 161.8812 44.2324 l 163.7892 44.9920 l 165.8988 45.6133 l 168.0264 46.5784 l 169.9740 47.8026 l 171.4428 48.6110 l 173.1384 49.4864 l 174.4344 50.5221 l 175.5216 50.8450 l 176.3208 51.2679 l 177.0732 51.8430 l 177.6888 52.0686 l 178.0488 52.3677 l 178.3836 52.4510 l 178.6248 52.6422 l 178.9020 52.8826 l 179.1144 53.0209 l 179.3016 53.1462 l 179.4492 53.3232 l 179.5860 53.4028 l 179.6868 53.5331 l 179.7588 53.5518 l 179.7948 53.5811 l 179.8452 53.6061 l 179.8776 53.6165 l 179.8956 53.6111 l 179.9208 53.6436 l 179.9316 53.6604 l 179.9496 53.6550 l 179.9712 53.6686 l 179.9784 53.6864 l 179.9820 53.7054 l 179.9928 53.7021 l 179.9964 53.7011 l 180.0000 53.7000 l S
[] 0 d 178.3 52.3000 m 181.7 55.1000 l 178.3 55.1000 m 181.7 52.3000 l S} \hfill
\curvepanel{W3X10}{7}{0.82 G 0.35 w 0 0 m 0 70 l 180 70 l S 0 0 m 180 0 l S 90 0 m 90 -2 l S
0.09 0.35 0.57 RG 0.75 w
[] 0 d 13.9824 0.2575 m 37.6344 8.6091 l 46.3968 13.5009 l 48.9096 15.0155 l 52.2900 16.3855 l 54.5760 16.8865 l 55.8252 17.7984 l S
13.3824 -0.3425 1.2 1.2 re S
37.0344 8.0091 1.2 1.2 re S
45.7968 12.9009 1.2 1.2 re S
48.3096 14.4155 1.2 1.2 re S
51.6900 15.7855 1.2 1.2 re S
53.9760 16.2865 1.2 1.2 re S
55.2252 17.1984 1.2 1.2 re S
[4 2] 0 d 13.9824 0.2575 m 37.5228 8.5388 l 43.6896 8.6519 l 52.3008 13.9730 l 54.1728 15.6831 l 55.4328 16.9503 l 55.7064 17.7071 l 55.7964 17.8076 l 55.8108 17.8030 l 55.8252 17.7984 l S
[1 1.4] 0 d 13.9824 0.2575 m 44.4060 10.8634 l 57.8700 11.8818 l 74.5596 23.2727 l 80.8056 28.4238 l 84.5388 32.6193 l 85.6404 34.3856 l 85.9860 35.2941 l 86.0508 35.3930 l 86.0832 35.4634 l 86.0868 35.4619 l S
[4 1 1 1] 0 d 13.9824 0.2575 m 44.4060 10.8634 l 57.8700 11.8818 l 74.5596 23.2727 l 81.4824 29.6457 l 91.8864 36.5147 l 96.4692 40.4523 l 113.0472 47.9906 l 114.4512 49.9182 l 128.9448 49.8074 l 134.0244 50.6863 l 155.9340 53.4688 l 156.7908 54.4394 l 158.6808 55.6740 l 160.6932 57.3067 l 162.3708 57.9119 l 164.8008 58.9803 l 167.2200 60.0431 l 169.0308 60.8481 l 171.1260 61.9333 l 172.7712 63.3856 l 174.0636 63.9697 l 175.1040 64.2475 l 176.0148 64.6514 l 176.8032 64.9536 l 177.4872 65.3118 l 177.8544 65.6829 l 178.2324 65.9274 l 178.5096 66.0872 l 178.7760 66.2102 l 178.9992 66.2886 l 179.1972 66.4765 l 179.3196 66.5516 l 179.4672 66.6573 l 179.5716 66.6987 l 179.6616 66.7254 l 179.7300 66.8002 l 179.7840 66.8002 l 179.8308 66.8028 l 179.8632 66.7908 l 179.8992 66.8574 l 179.9208 66.8494 l 179.9280 66.8467 l 179.9424 66.8814 l 179.9460 66.8801 l 179.9532 66.8774 l 179.9568 66.8961 l 179.9676 66.8920 l 179.9748 66.8894 l 179.9784 66.8880 l 179.9892 66.9040 l 179.9928 66.9027 l 179.9964 66.9013 l 180.0000 66.9000 l S
[] 0 d 178.3 65.5000 m 181.7 68.3000 l 178.3 68.3000 m 181.7 65.5000 l S
0.71 0.22 0.18 RG 0.75 w
[] 0 d 13.9824 0.2575 m 37.6344 9.5657 l 46.3968 12.0267 l 48.9096 13.6906 l 52.2900 14.4578 l 54.5760 14.9736 l 55.8252 15.6703 l S
13.3824 -0.3425 1.2 1.2 re S
37.0344 8.9657 1.2 1.2 re S
45.7968 11.4267 1.2 1.2 re S
48.3096 13.0906 1.2 1.2 re S
51.6900 13.8578 1.2 1.2 re S
53.9760 14.3736 1.2 1.2 re S
55.2252 15.0703 1.2 1.2 re S
[4 2] 0 d 13.9824 0.2575 m 37.5228 9.4982 l 43.6896 9.4759 l 52.3008 12.5964 l 54.1728 14.0218 l 55.4328 14.8721 l 55.7064 15.5099 l 55.7964 15.6784 l 55.8108 15.6744 l 55.8252 15.6703 l S
[1 1.4] 0 d 13.9824 0.2575 m 44.4060 11.9173 l 57.8700 12.8771 l 74.5596 22.5001 l 80.8056 27.8892 l 84.5388 31.8102 l 85.6404 33.6290 l 85.9860 34.5405 l 86.0508 34.6818 l 86.0832 34.7106 l 86.0868 34.7092 l S
[4 1 1 1] 0 d 13.9824 0.2575 m 44.4060 11.9173 l 57.8700 12.8771 l 74.5596 22.5001 l 81.4824 29.1155 l 91.8864 35.4568 l 96.4692 39.2954 l 113.0472 46.2709 l 114.4512 48.0624 l 128.9448 47.8530 l 134.0244 48.9672 l 155.9340 50.9754 l 156.7908 51.8449 l 158.6808 53.0650 l 160.6932 54.6408 l 162.3708 55.2513 l 164.8008 56.2060 l 167.2200 57.3305 l 169.0308 58.1220 l 171.1260 59.1774 l 172.7712 60.6143 l 174.0636 61.1363 l 175.1040 61.3898 l 176.0148 61.7062 l 176.8032 62.0419 l 177.4872 62.4113 l 177.8544 62.6872 l 178.2324 62.8977 l 178.5096 63.0622 l 178.7760 63.2501 l 178.9992 63.3120 l 179.1972 63.5233 l 179.3196 63.6205 l 179.4672 63.7086 l 179.5716 63.7517 l 179.6616 63.7799 l 179.7300 63.8358 l 179.7840 63.8566 l 179.8308 63.8800 l 179.8632 63.8685 l 179.8992 63.8758 l 179.9208 63.8881 l 179.9280 63.8856 l 179.9424 63.9205 l 179.9460 63.9192 l 179.9532 63.9166 l 179.9568 63.9353 l 179.9676 63.9315 l 179.9748 63.9290 l 179.9784 63.9277 l 179.9892 63.9238 l 179.9928 63.9226 l 179.9964 63.9213 l 180.0000 63.9200 l S
[] 0 d 178.3 62.5200 m 181.7 65.3200 l 178.3 65.3200 m 181.7 62.5200 l S} \par
\curvepanel{W5Z10}{4}{0.82 G 0.35 w 0 0 m 0 70 l 180 70 l S 0 0 m 180 0 l S 90 0 m 90 -2 l S
0.09 0.35 0.57 RG 0.75 w
[] 0 d 0.9864 0.0000 m 9.8136 0.6420 l 17.1612 2.2026 l 21.8988 3.7399 l 25.9128 3.6468 l 31.2948 6.0393 l 36.4392 6.5698 l S
0.3864 -0.6000 1.2 1.2 re S
9.2136 0.0420 1.2 1.2 re S
16.5612 1.6026 1.2 1.2 re S
21.2988 3.1399 1.2 1.2 re S
25.3128 3.0468 1.2 1.2 re S
30.6948 5.4393 1.2 1.2 re S
35.8392 5.9698 1.2 1.2 re S
[4 2] 0 d 0.1008 0.0000 m 3.1032 0.0000 l 5.6484 0.0000 l 12.9672 0.4858 l 17.4780 2.1627 l 25.3512 2.9821 l 27.9576 4.0561 l 31.2336 4.0341 l 32.8284 4.7977 l 34.5024 6.0257 l 35.1828 5.9091 l 35.7588 6.3425 l 36.0144 6.4724 l 36.2268 6.4345 l 36.3492 6.5861 l 36.4032 6.5763 l 36.4212 6.5731 l 36.4356 6.5705 l 36.4392 6.5698 l S
[1 1.4] 0 d 0.1008 0.0000 m 3.1032 0.0000 l 5.6484 0.0000 l 13.0248 0.4837 l 17.5968 2.1481 l 25.5780 3.2020 l 28.3176 5.3394 l 31.7808 6.5417 l 33.4908 8.0888 l 35.2872 9.6409 l 36.0504 9.9611 l 36.7164 10.4667 l 36.9972 10.7278 l 37.2384 11.1659 l 37.3824 11.4599 l 37.4508 11.7754 l 37.4832 11.7653 l 37.4976 11.7608 l 37.5012 11.7596 l 37.5048 11.7585 l S
[4 1 1 1] 0 d 0.1008 0.0000 m 3.1032 0.0000 l 5.6484 0.0000 l 13.0248 0.4837 l 17.6544 2.1411 l 26.2872 3.3552 l 30.7404 5.5334 l 43.1820 9.0454 l 52.2360 12.0606 l 62.6904 14.8731 l 73.5660 17.2131 l 85.3380 18.6037 l 89.0208 20.3818 l 93.6756 21.3193 l 98.0784 23.1244 l 101.7828 24.2015 l 105.0120 25.9770 l 108.2772 27.4628 l 110.9664 28.6141 l 113.7168 29.4732 l 116.5356 30.2740 l 118.8648 31.3238 l 121.4604 32.4698 l 123.8328 32.9162 l 126.3456 33.5081 l 128.7576 34.5440 l 131.0292 35.1471 l 133.0848 35.2196 l 135.0720 36.1007 l 136.7496 36.6253 l 138.3876 37.0113 l 139.9752 37.4916 l 141.4980 38.0677 l 142.9272 38.6127 l 144.3132 39.1586 l 145.6344 39.5387 l 147.0024 40.1565 l 148.2804 40.4902 l 149.5800 40.9807 l 150.8328 41.6428 l 152.0532 42.0958 l 153.1440 42.5776 l 154.2132 43.0586 l 155.2824 43.5735 l 156.2436 43.9506 l 157.2552 44.1887 l 158.0760 44.5172 l 159.0768 44.8708 l 159.9156 45.2264 l 160.7688 45.7701 l 161.6112 46.1552 l 162.4212 46.4681 l 163.2168 46.6662 l 163.8864 46.9368 l 164.5992 47.1545 l 165.2904 47.6815 l 165.8628 48.1627 l 166.4964 48.4713 l 167.0796 49.0186 l 167.6412 49.2301 l 168.2604 49.5732 l 168.7356 49.8816 l 169.2720 50.1701 l 169.7616 50.4337 l 170.2152 50.5584 l 170.6904 51.0820 l 171.1836 51.2292 l 171.5724 51.4436 l 172.0044 51.7539 l 172.3932 51.9661 l 172.7496 52.3694 l 173.0628 52.4931 l 173.4300 52.7089 l 173.7576 52.8633 l 174.0636 53.0961 l 174.3228 53.3063 l 174.6252 53.4304 l 174.8520 53.6133 l 175.0896 53.7205 l 175.3272 53.9711 l 175.5936 54.1404 l 175.8744 54.2330 l 176.0652 54.3889 l 176.2272 54.4819 l 176.3928 54.6451 l 176.5692 54.7689 l 176.7204 54.9359 l 176.9292 55.1204 l 177.1344 55.2699 l 177.2388 55.3440 l 177.3612 55.4479 l 177.4908 55.5139 l 177.5880 55.5899 l 177.6996 55.6614 l 177.8076 55.8047 l 177.8832 55.9227 l 177.9480 55.9023 l 178.0596 56.0795 l 178.1100 56.1344 l 178.1964 56.1425 l 178.2720 56.2248 l 178.3836 56.5074 l 178.4664 56.5871 l 178.5348 56.6360 l 178.6104 56.7179 l 178.7004 56.9361 l 178.7724 57.1246 l 178.8480 57.2061 l 178.9164 57.2899 l 178.9920 57.3361 l 179.0640 57.3834 l 179.1036 57.5466 l 179.1360 57.5362 l 179.1828 57.5211 l 179.2224 57.5787 l 179.2584 57.7078 l 179.3196 57.7232 l 179.3664 57.7784 l 179.4024 57.8019 l 179.4420 57.7891 l 179.4600 57.7834 l 179.4960 57.8771 l 179.5248 57.9730 l 179.5536 57.9988 l 179.5716 57.9930 l 179.5788 57.9907 l 179.5932 58.0562 l 179.6184 58.1533 l 179.6328 58.1486 l 179.6436 58.2153 l 179.6652 58.2433 l 179.6760 58.2398 l 179.6904 58.2352 l 179.7012 58.3018 l 179.7156 58.2971 l 179.7300 58.2924 l 179.7444 58.3228 l 179.7552 58.3193 l 179.7732 58.3485 l 179.8020 58.4093 l 179.8272 58.4361 l 179.8308 58.4349 l 179.8560 58.4968 l 179.8596 58.5307 l 179.8668 58.5283 l 179.8740 58.5260 l 179.8776 58.5248 l 179.8884 58.5213 l 179.8956 58.5540 l 179.9100 58.5843 l 179.9172 58.6520 l 179.9208 58.6858 l 179.9280 58.6835 l 179.9316 58.6823 l 179.9352 58.7161 l 179.9424 58.7488 l 179.9496 58.8165 l 179.9532 58.8153 l 179.9568 58.8141 l 179.9604 58.8129 l 179.9712 58.8094 l 179.9748 58.8082 l 179.9784 58.8421 l 179.9820 58.8409 l 179.9928 58.8374 l 179.9964 58.8362 l 180.0000 58.8350 l S
[] 0 d 178.3 57.4350 m 181.7 60.2350 l 178.3 60.2350 m 181.7 57.4350 l S
0.71 0.22 0.18 RG 0.75 w
[] 0 d 0.9864 0.0000 m 9.8136 0.6420 l 17.1612 2.2026 l 21.8988 3.7399 l 25.9128 3.8900 l 31.2948 6.4420 l 36.4392 6.7427 l S
0.3864 -0.6000 1.2 1.2 re S
9.2136 0.0420 1.2 1.2 re S
16.5612 1.6026 1.2 1.2 re S
21.2988 3.1399 1.2 1.2 re S
25.3128 3.2900 1.2 1.2 re S
30.6948 5.8420 1.2 1.2 re S
35.8392 6.1427 1.2 1.2 re S
[4 2] 0 d 0.1008 0.0000 m 3.1032 0.0000 l 5.6484 0.0000 l 12.9672 0.0000 l 17.4780 1.0814 l 25.3512 2.9821 l 27.9576 4.2815 l 31.2336 4.6392 l 32.8284 4.9896 l 34.5024 6.2083 l 35.1828 6.2673 l 35.7588 6.6949 l 36.0144 6.6473 l 36.2268 6.6084 l 36.3492 6.7594 l 36.4032 6.7494 l 36.4212 6.7461 l 36.4356 6.7434 l 36.4392 6.7427 l S
[1 1.4] 0 d 0.1008 0.0000 m 3.1032 0.0000 l 5.6484 0.0000 l 13.0248 0.0000 l 17.5968 1.0741 l 25.5780 3.2020 l 28.3176 6.0069 l 31.7808 6.7399 l 33.4908 7.9007 l 35.2872 9.4624 l 36.0504 9.9611 l 36.7164 10.4667 l 36.9972 10.5576 l 37.2384 11.1659 l 37.3824 11.2914 l 37.4508 11.6072 l 37.4832 11.5972 l 37.4976 11.5927 l 37.5012 11.5916 l 37.5048 11.5905 l S
[4 1 1 1] 0 d 0.1008 0.0000 m 3.1032 0.0000 l 5.6484 0.0000 l 13.0248 0.0000 l 17.6544 1.0706 l 26.2872 3.5949 l 30.7404 5.9433 l 43.1820 8.1701 l 52.2360 10.8546 l 62.6904 12.5617 l 73.5660 14.7296 l 85.3380 16.3889 l 89.0208 17.7633 l 93.6756 19.1000 l 98.0784 20.3623 l 101.7828 21.6019 l 105.0120 23.0974 l 108.2772 23.9136 l 110.9664 24.6967 l 113.7168 25.2074 l 116.5356 25.8410 l 118.8648 26.7127 l 121.4604 27.5423 l 123.8328 28.0830 l 126.3456 28.4719 l 128.7576 29.2107 l 131.0292 29.4736 l 133.0848 29.6337 l 135.0720 30.1306 l 136.7496 30.3138 l 138.3876 30.6834 l 139.9752 30.9655 l 141.4980 31.4782 l 142.9272 31.9127 l 144.3132 32.4357 l 145.6344 32.7903 l 147.0024 32.9566 l 148.2804 33.1399 l 149.5800 33.5680 l 150.8328 34.2498 l 152.0532 34.7207 l 153.1440 34.8025 l 154.2132 35.2149 l 155.2824 35.5810 l 156.2436 35.9266 l 157.2552 36.2964 l 158.0760 36.6261 l 159.0768 36.7521 l 159.9156 36.9138 l 160.7688 37.4233 l 161.6112 37.6570 l 162.4212 38.0123 l 163.2168 38.1744 l 163.8864 38.4028 l 164.5992 38.4662 l 165.2904 38.7246 l 165.8628 39.0467 l 166.4964 39.1630 l 167.0796 39.6296 l 167.6412 39.7599 l 168.2604 40.0255 l 168.7356 40.1368 l 169.2720 40.1957 l 169.7616 40.3395 l 170.2152 40.5651 l 170.6904 40.7475 l 171.1836 40.8141 l 171.5724 41.0153 l 172.0044 41.2786 l 172.3932 41.4413 l 172.7496 41.7205 l 173.0628 41.7906 l 173.4300 41.9564 l 173.7576 42.0948 l 174.0636 42.2742 l 174.3228 42.5366 l 174.6252 42.5351 l 174.8520 42.6601 l 175.0896 42.7461 l 175.3272 42.9397 l 175.5936 43.1257 l 175.8744 43.2001 l 176.0652 43.2965 l 176.2272 43.3639 l 176.3928 43.5018 l 176.5692 43.6367 l 176.7204 43.6707 l 176.9292 43.7260 l 177.1344 43.9954 l 177.2388 44.0050 l 177.3612 44.1168 l 177.4908 44.1555 l 177.5880 44.1668 l 177.6996 44.2455 l 177.8076 44.3957 l 177.8832 44.4477 l 177.9480 44.4315 l 178.0596 44.5452 l 178.1100 44.6033 l 178.1964 44.6878 l 178.2720 44.7395 l 178.3836 44.9940 l 178.4664 45.1144 l 178.5348 45.1324 l 178.6104 45.2191 l 178.7004 45.3726 l 178.7724 45.5305 l 178.8480 45.5817 l 178.9164 45.5995 l 178.9920 45.7210 l 179.0640 45.8082 l 179.1036 45.8332 l 179.1360 45.8250 l 179.1828 45.8482 l 179.2224 45.8732 l 179.2584 45.9342 l 179.3196 45.9537 l 179.3664 45.9768 l 179.4024 45.9676 l 179.4420 45.9926 l 179.4600 45.9880 l 179.4960 46.0138 l 179.5248 46.0766 l 179.5536 46.0693 l 179.5716 46.0646 l 179.5788 46.0628 l 179.5932 46.0591 l 179.6184 46.0877 l 179.6328 46.0840 l 179.6436 46.1163 l 179.6652 46.1809 l 179.6760 46.1781 l 179.6904 46.1744 l 179.7012 46.2067 l 179.7156 46.2030 l 179.7300 46.1993 l 179.7444 46.2306 l 179.7552 46.2279 l 179.7732 46.2583 l 179.8020 46.3210 l 179.8272 46.3145 l 179.8308 46.3135 l 179.8560 46.3070 l 179.8596 46.3411 l 179.8668 46.3393 l 179.8740 46.3725 l 179.8776 46.3715 l 179.8884 46.3687 l 179.8956 46.4019 l 179.9100 46.4682 l 179.9172 46.5014 l 179.9208 46.5355 l 179.9280 46.5336 l 179.9316 46.5327 l 179.9352 46.5668 l 179.9424 46.5999 l 179.9496 46.5980 l 179.9532 46.5971 l 179.9568 46.6312 l 179.9604 46.6303 l 179.9712 46.6275 l 179.9748 46.6265 l 179.9784 46.6606 l 179.9820 46.6597 l 179.9928 46.6569 l 179.9964 46.6559 l 180.0000 46.6550 l S
[] 0 d 178.3 45.2550 m 181.7 48.0550 l 178.3 48.0550 m 181.7 45.2550 l S} \hfill
\curvepanel{W5X10}{4}{0.82 G 0.35 w 0 0 m 0 70 l 180 70 l S 0 0 m 180 0 l S 90 0 m 90 -2 l S
0.09 0.35 0.57 RG 0.75 w
[] 0 d 1.1772 0.0000 m 10.8756 2.8964 l 18.9720 6.3093 l 24.5664 8.7192 l 28.8792 9.1623 l 32.2056 10.5634 l 34.6716 11.0840 l S
0.5772 -0.6000 1.2 1.2 re S
10.2756 2.2964 1.2 1.2 re S
18.3720 5.7093 1.2 1.2 re S
23.9664 8.1192 1.2 1.2 re S
28.2792 8.5623 1.2 1.2 re S
31.6056 9.9634 1.2 1.2 re S
34.0716 10.4840 1.2 1.2 re S
[4 2] 0 d 0.1476 0.0000 m 3.3408 0.0000 l 6.3648 0.9898 l 14.4432 2.1810 l 17.9460 3.5105 l 24.0408 4.7170 l 26.7264 6.3645 l 30.0168 6.9261 l 31.5036 9.5989 l 32.8968 9.7669 l 33.6060 9.9357 l 34.0524 10.3605 l 34.3044 10.6517 l 34.5096 11.1360 l 34.5888 11.1105 l 34.6284 11.0978 l 34.6536 11.0898 l 34.6608 11.0875 l 34.6644 11.0863 l 34.6680 11.0852 l 34.6716 11.0840 l S
[1 1.4] 0 d 0.1476 0.0000 m 3.3408 0.0000 l 6.3648 0.9898 l 14.4936 2.1734 l 18.0540 3.8385 l 24.3468 6.7278 l 27.2016 9.4958 l 30.7008 11.4916 l 32.3568 14.6028 l 33.8904 14.8715 l 34.6680 15.4465 l 35.1792 16.2966 l 35.4744 16.6937 l 35.7120 17.4647 l 35.8056 17.4191 l 35.8524 17.3963 l 35.8812 17.3824 l 35.8920 17.5527 l 35.8956 17.5509 l 35.8992 17.5491 l 35.9028 17.5474 l S
[4 1 1 1] 0 d 0.1476 0.0000 m 3.3408 0.0000 l 6.3648 0.9898 l 14.4936 2.1734 l 18.0972 4.1774 l 26.2836 7.4305 l 31.4172 10.0264 l 46.3248 12.9196 l 55.4868 17.8259 l 64.3536 19.5793 l 73.5372 22.8741 l 86.5764 24.9595 l 91.0476 27.5394 l 95.1444 29.3995 l 98.8380 30.8505 l 102.5424 31.8249 l 105.5484 32.8882 l 109.0548 33.9105 l 111.8124 35.4406 l 114.3684 36.5215 l 117.1800 37.7419 l 119.4480 38.7131 l 121.8456 39.5542 l 124.3332 40.2322 l 126.8568 40.7231 l 129.2328 41.5343 l 131.6772 42.1508 l 133.6860 42.8369 l 135.7308 43.3984 l 137.4156 43.8291 l 138.9384 44.5276 l 140.4648 45.3445 l 141.8796 46.1356 l 143.3376 47.0288 l 144.6408 47.6940 l 146.0268 48.4062 l 147.3876 48.6859 l 148.6620 49.1585 l 149.8788 49.3899 l 150.9948 49.8593 l 152.1108 50.6118 l 153.3672 51.3884 l 154.4112 52.0202 l 155.3508 52.4761 l 156.3984 52.8899 l 157.3200 53.5011 l 158.2848 54.0109 l 159.1524 54.5081 l 159.9984 54.7712 l 161.0028 55.3295 l 161.7912 55.6439 l 162.4968 56.0614 l 163.2240 56.3520 l 163.9944 56.5483 l 164.7144 56.7218 l 165.4164 57.2047 l 166.1292 57.4143 l 166.7088 57.8950 l 167.4144 58.4412 l 167.9400 58.8585 l 168.5664 59.0509 l 169.1280 59.2273 l 169.6212 59.3151 l 170.0748 59.7126 l 170.5032 60.0798 l 170.9424 60.4046 l 171.3168 60.6771 l 171.7380 60.8951 l 172.1484 61.2989 l 172.5012 61.6483 l 172.8360 61.9298 l 173.1240 62.1907 l 173.4696 62.3936 l 173.7108 62.4883 l 174.0276 62.5556 l 174.2904 62.6420 l 174.5280 62.9177 l 174.7908 63.3637 l 175.0644 63.6246 l 175.3092 63.8232 l 175.5324 63.9933 l 175.7628 64.1245 l 176.0364 64.4185 l 176.2488 64.5911 l 176.4108 64.7460 l 176.5404 64.8056 l 176.7384 64.9825 l 176.9076 65.0984 l 177.0804 65.2839 l 177.2676 65.4993 l 177.4584 65.6064 l 177.5916 65.9119 l 177.7140 65.8665 l 177.8076 65.9381 l 177.9048 66.0437 l 178.0128 66.1452 l 178.1208 66.3174 l 178.2360 66.3805 l 178.3332 66.3443 l 178.4052 66.3176 l 178.4880 66.3574 l 178.5600 66.4718 l 178.6428 66.5468 l 178.7184 66.6949 l 178.7652 66.7831 l 178.8444 66.8240 l 178.9020 66.8377 l 178.9884 66.8758 l 179.0172 67.0410 l 179.0856 67.1913 l 179.1720 67.2644 l 179.2260 67.3496 l 179.2512 67.4456 l 179.2836 67.5037 l 179.3232 67.4888 l 179.3664 67.5428 l 179.3916 67.5684 l 179.4276 67.6250 l 179.4744 67.6074 l 179.5068 67.7005 l 179.5428 67.8273 l 179.5824 67.9176 l 179.5932 67.9135 l 179.6112 67.9418 l 179.6364 68.0374 l 179.6544 68.0306 l 179.6868 68.0534 l 179.6940 68.0507 l 179.7084 68.0803 l 179.7228 68.0748 l 179.7336 68.0707 l 179.7624 68.1299 l 179.7804 68.1932 l 179.7948 68.2578 l 179.7984 68.2564 l 179.8056 68.3238 l 179.8164 68.3197 l 179.8308 68.3492 l 179.8344 68.3479 l 179.8416 68.3802 l 179.8524 68.4461 l 179.8632 68.4420 l 179.8812 68.4702 l 179.8920 68.4661 l 179.8956 68.4997 l 179.9028 68.5320 l 179.9100 68.5643 l 179.9136 68.5629 l 179.9172 68.5615 l 179.9244 68.5938 l 179.9280 68.5924 l 179.9316 68.5911 l 179.9352 68.5897 l 179.9424 68.5869 l 179.9460 68.5856 l 179.9568 68.6165 l 179.9676 68.6824 l 179.9784 68.6782 l 179.9820 68.6769 l 179.9856 68.7105 l 179.9892 68.7091 l 179.9928 68.7427 l 179.9964 68.7414 l 180.0000 68.7400 l S
[] 0 d 178.3 67.3400 m 181.7 70.1400 l 178.3 70.1400 m 181.7 67.3400 l S
0.71 0.22 0.18 RG 0.75 w
[] 0 d 1.1772 0.0000 m 10.8756 0.5793 l 18.9720 3.3207 l 24.5664 5.6419 l 28.8792 6.1082 l 32.2056 8.0203 l 34.6716 8.5401 l S
0.5772 -0.6000 1.2 1.2 re S
10.2756 -0.0207 1.2 1.2 re S
18.3720 2.7207 1.2 1.2 re S
23.9664 5.0419 1.2 1.2 re S
28.2792 5.5082 1.2 1.2 re S
31.6056 7.4203 1.2 1.2 re S
34.0716 7.9401 1.2 1.2 re S
[4 2] 0 d 0.1476 0.0000 m 3.3408 0.0000 l 6.3648 0.9898 l 14.4432 1.3086 l 17.9460 2.1063 l 24.0408 3.1447 l 26.7264 4.2430 l 30.0168 4.8273 l 31.5036 6.5992 l 32.8968 7.0858 l 33.6060 7.4987 l 34.0524 8.1404 l 34.3044 8.0806 l 34.5096 8.3977 l 34.5888 8.3784 l 34.6284 8.3689 l 34.6536 8.3628 l 34.6608 8.3610 l 34.6644 8.5419 l 34.6680 8.5410 l 34.6716 8.5401 l S
[1 1.4] 0 d 0.1476 0.0000 m 3.3408 0.0000 l 6.3648 0.9898 l 14.4936 1.3040 l 18.0540 2.4427 l 24.3468 5.1752 l 27.2016 7.4113 l 30.7008 9.2343 l 32.3568 11.6822 l 33.8904 12.6407 l 34.6680 13.6293 l 35.1792 14.8639 l 35.4744 14.9178 l 35.7120 15.7006 l 35.8056 15.6596 l 35.8524 15.6391 l 35.8812 15.6266 l 35.8920 15.7974 l 35.8956 15.9713 l 35.8992 15.9697 l 35.9028 15.9681 l S
[4 1 1 1] 0 d 0.1476 0.0000 m 3.3408 0.0000 l 6.3648 0.9898 l 14.4936 1.3040 l 18.0972 2.4368 l 26.2836 5.5129 l 31.4172 7.8206 l 46.3248 9.6557 l 55.4868 13.5113 l 64.3536 15.3698 l 73.5372 18.1622 l 86.5764 20.5934 l 91.0476 22.7650 l 95.1444 24.3010 l 98.8380 25.3050 l 102.5424 26.1726 l 105.5484 27.3969 l 109.0548 28.0758 l 111.8124 29.2427 l 114.3684 30.4621 l 117.1800 31.4516 l 119.4480 32.2785 l 121.8456 33.0394 l 124.3332 33.8984 l 126.8568 34.4656 l 129.2328 35.2944 l 131.6772 35.8832 l 133.6860 36.7578 l 135.7308 36.9467 l 137.4156 37.3189 l 138.9384 37.8168 l 140.4648 38.4822 l 141.8796 39.2974 l 143.3376 39.9086 l 144.6408 40.7250 l 146.0268 41.2876 l 147.3876 41.4194 l 148.6620 41.7423 l 149.8788 41.8658 l 150.9948 42.3074 l 152.1108 42.9910 l 153.3672 43.6247 l 154.4112 44.1458 l 155.3508 44.6493 l 156.3984 44.7530 l 157.3200 45.2117 l 158.2848 45.5331 l 159.1524 45.9974 l 159.9984 46.2661 l 161.0028 46.7992 l 161.7912 47.1942 l 162.4968 47.4157 l 163.2240 47.5904 l 163.9944 47.8279 l 164.7144 47.9630 l 165.4164 48.3308 l 166.1292 48.6922 l 166.7088 49.0142 l 167.4144 49.4097 l 167.9400 49.7053 l 168.5664 50.0064 l 169.1280 50.1384 l 169.6212 50.2154 l 170.0748 50.2667 l 170.5032 50.5469 l 170.9424 50.6013 l 171.3168 50.8216 l 171.7380 51.0271 l 172.1484 51.3813 l 172.5012 51.7144 l 172.8360 51.9788 l 173.1240 52.3290 l 173.4696 52.4426 l 173.7108 52.6237 l 174.0276 52.8537 l 174.2904 52.9186 l 174.5280 53.0631 l 174.7908 53.4159 l 175.0644 53.5483 l 175.3092 53.7610 l 175.5324 53.8721 l 175.7628 53.9090 l 176.0364 54.1473 l 176.2488 54.1893 l 176.4108 54.2824 l 176.5404 54.3139 l 176.7384 54.5382 l 176.9076 54.7710 l 177.0804 54.9310 l 177.2676 55.0862 l 177.4584 55.0625 l 177.5916 55.1276 l 177.7140 55.0896 l 177.8076 55.0961 l 177.9048 55.2430 l 178.0128 55.4219 l 178.1208 55.4236 l 178.2360 55.4938 l 178.3332 55.5696 l 178.4052 55.5471 l 178.4880 55.6626 l 178.5600 55.7812 l 178.6428 55.8965 l 178.7184 55.9786 l 178.7652 56.0696 l 178.8444 56.1153 l 178.9020 56.1676 l 178.9884 56.3517 l 179.0172 56.4834 l 179.0856 56.5322 l 179.1720 56.5752 l 179.2260 56.5934 l 179.2512 56.6205 l 179.2836 56.6806 l 179.3232 56.6681 l 179.3664 56.6895 l 179.3916 56.7167 l 179.4276 56.7755 l 179.4744 56.7958 l 179.5068 56.7856 l 179.5428 56.8093 l 179.5824 56.9371 l 179.5932 56.9337 l 179.6112 56.9630 l 179.6364 57.0252 l 179.6544 57.0195 l 179.6868 57.1144 l 179.6940 57.1121 l 179.7084 57.1426 l 179.7228 57.2081 l 179.7336 57.2047 l 179.7624 57.3357 l 179.7804 57.3650 l 179.7948 57.3604 l 179.7984 57.3592 l 179.8056 57.3569 l 179.8164 57.3535 l 179.8308 57.3839 l 179.8344 57.3828 l 179.8416 57.4155 l 179.8524 57.4121 l 179.8632 57.4086 l 179.8812 57.4379 l 179.8920 57.4695 l 179.8956 57.4683 l 179.9028 57.4660 l 179.9100 57.4987 l 179.9136 57.4976 l 179.9172 57.4964 l 179.9244 57.5292 l 179.9280 57.5280 l 179.9316 57.5269 l 179.9352 57.5257 l 179.9424 57.5234 l 179.9460 57.5223 l 179.9568 57.5538 l 179.9676 57.6204 l 179.9784 57.6169 l 179.9820 57.6158 l 179.9856 57.6146 l 179.9892 57.6135 l 179.9928 57.6473 l 179.9964 57.6462 l 180.0000 57.6450 l S
[] 0 d 178.3 56.2450 m 181.7 59.0450 l 178.3 59.0450 m 181.7 56.2450 l S} \par
\curvepanel{W7Z1}{0.05}{0.82 G 0.35 w 0 0 m 0 70 l 180 70 l S 0 0 m 180 0 l S 90 0 m 90 -2 l S
0.09 0.35 0.57 RG 0.75 w
[] 0 d 118.9836 0.0000 m 144.4320 0.0000 l 146.9556 0.0000 l 153.5760 0.0000 l 167.4720 0.0000 l 167.7456 0.0000 l 167.9076 0.0000 l S
118.3836 -0.6000 1.2 1.2 re S
143.8320 -0.6000 1.2 1.2 re S
146.3556 -0.6000 1.2 1.2 re S
152.9760 -0.6000 1.2 1.2 re S
166.8720 -0.6000 1.2 1.2 re S
167.1456 -0.6000 1.2 1.2 re S
167.3076 -0.6000 1.2 1.2 re S
[4 2] 0 d 57.5928 0.0000 m 131.3712 0.0000 l 133.0416 0.0000 l 145.1304 0.0000 l 151.3728 0.0000 l 167.0724 0.0000 l 167.3208 0.0000 l 167.7924 0.0000 l 167.8320 0.0000 l 167.8860 0.0000 l 167.9040 0.0000 l 167.9076 0.0000 l S
[1 1.4] 0 d 57.5928 0.0000 m 131.3712 0.0000 l 133.0416 0.0000 l 145.1304 0.0000 l 151.3728 0.0000 l 167.0976 0.0000 l 167.3460 0.0000 l 167.8248 0.0000 l 167.8644 0.0000 l 167.9220 0.0000 l 167.9400 0.0000 l 167.9436 0.0000 l S
[4 1 1 1] 0 d 57.5928 0.0000 m 131.3712 0.0000 l 133.0416 0.0000 l 145.1304 0.0000 l 151.3728 0.0000 l 167.0976 0.0000 l 167.3460 0.0000 l 167.8248 0.0000 l 168.2280 0.0000 l 169.7616 0.0000 l 170.2800 0.0000 l 171.4104 0.0000 l 172.7352 5.8355 l 173.6136 11.6120 l 175.9320 11.4590 l 176.7924 14.2540 l 177.0732 14.2314 l 177.6168 22.7006 l 177.8724 22.6679 l 178.2684 22.6176 l 178.6140 25.3955 l 178.8480 28.1804 l 179.0496 28.1486 l 179.2548 28.1164 l 179.4384 30.8964 l 179.5176 30.8828 l 179.5968 30.8691 l 179.6796 30.8549 l 179.7588 33.6451 l 179.8020 36.4401 l 179.8200 36.4364 l 179.8560 44.8359 l 179.8812 50.4333 l 179.9028 53.2287 l 179.9136 56.0269 l 179.9424 56.0179 l 179.9568 58.8141 l 179.9676 61.6111 l 179.9748 61.6086 l 179.9784 61.6074 l 179.9892 64.4039 l 179.9964 67.2013 l 180.0000 67.2000 l S
[] 0 d 178.3 65.8000 m 181.7 68.6000 l 178.3 68.6000 m 181.7 65.8000 l S
0.71 0.22 0.18 RG 0.75 w
[] 0 d 118.9836 0.0000 m 144.4320 0.0000 l 146.9556 0.0000 l 153.5760 0.0000 l 167.4720 0.0000 l 167.7456 0.0000 l 167.9076 0.0000 l S
118.3836 -0.6000 1.2 1.2 re S
143.8320 -0.6000 1.2 1.2 re S
146.3556 -0.6000 1.2 1.2 re S
152.9760 -0.6000 1.2 1.2 re S
166.8720 -0.6000 1.2 1.2 re S
167.1456 -0.6000 1.2 1.2 re S
167.3076 -0.6000 1.2 1.2 re S
[4 2] 0 d 57.5928 0.0000 m 131.3712 0.0000 l 133.0416 0.0000 l 145.1304 0.0000 l 151.3728 0.0000 l 167.0724 0.0000 l 167.3208 0.0000 l 167.7924 0.0000 l 167.8320 0.0000 l 167.8860 0.0000 l 167.9040 0.0000 l 167.9076 0.0000 l S
[1 1.4] 0 d 57.5928 0.0000 m 131.3712 0.0000 l 133.0416 0.0000 l 145.1304 0.0000 l 151.3728 0.0000 l 167.0976 0.0000 l 167.3460 0.0000 l 167.8248 0.0000 l 167.8644 0.0000 l 167.9220 0.0000 l 167.9400 0.0000 l 167.9436 0.0000 l S
[4 1 1 1] 0 d 57.5928 0.0000 m 131.3712 0.0000 l 133.0416 0.0000 l 145.1304 0.0000 l 151.3728 0.0000 l 167.0976 0.0000 l 167.3460 0.0000 l 167.8248 0.0000 l 168.2280 0.0000 l 169.7616 0.0000 l 170.2800 0.0000 l 171.4104 0.0000 l 172.7352 2.9178 l 173.6136 8.7090 l 175.9320 8.5942 l 176.7924 11.4032 l 177.0732 11.3851 l 177.6168 19.8630 l 177.8724 19.8344 l 178.2684 19.7904 l 178.6140 22.5738 l 178.8480 25.3623 l 179.0496 25.3338 l 179.2548 25.3048 l 179.4384 28.0876 l 179.5176 28.0752 l 179.5968 28.0629 l 179.6796 28.0499 l 179.7588 30.8413 l 179.8020 33.6370 l 179.8200 33.6336 l 179.8560 42.0336 l 179.8812 47.6314 l 179.9028 50.4272 l 179.9136 53.2255 l 179.9424 53.2170 l 179.9568 53.2128 l 179.9676 56.0101 l 179.9748 56.0078 l 179.9784 56.0067 l 179.9892 56.0034 l 179.9964 56.0011 l 180.0000 56.0000 l S
[] 0 d 178.3 54.6000 m 181.7 57.4000 l 178.3 57.4000 m 181.7 54.6000 l S} \hfill
\curvepanel{W7X1}{0.06}{0.82 G 0.35 w 0 0 m 0 70 l 180 70 l S 0 0 m 180 0 l S 90 0 m 90 -2 l S
0.09 0.35 0.57 RG 0.75 w
[] 0 d 118.9728 3.5302 m 138.0348 3.0427 l 139.7772 3.0048 l 149.2236 2.8146 l 166.7088 10.0775 l 166.9572 10.0625 l 167.0652 10.0560 l S
118.3728 2.9302 1.2 1.2 re S
137.4348 2.4427 1.2 1.2 re S
139.1772 2.4048 1.2 1.2 re S
148.6236 2.2146 1.2 1.2 re S
166.1088 9.4775 1.2 1.2 re S
166.3572 9.4625 1.2 1.2 re S
166.4652 9.4560 1.2 1.2 re S
[4 2] 0 d 58.4460 0.0000 m 125.3160 0.0000 l 126.7596 0.0000 l 138.0888 0.0000 l 147.1536 0.0000 l 166.3884 7.5726 l 166.5828 7.5638 l 166.9500 10.0629 l 167.0148 10.0590 l 167.0652 10.0560 l S
[1 1.4] 0 d 58.4460 0.0000 m 125.3160 0.0000 l 126.7596 0.0000 l 138.0888 0.0000 l 147.1536 0.0000 l 166.4172 7.5713 l 166.6116 7.5625 l 166.9896 10.0605 l 167.0580 10.0564 l 167.1156 10.0529 l S
[4 1 1 1] 0 d 58.4460 0.0000 m 125.3160 0.0000 l 126.7596 0.0000 l 138.0888 0.0000 l 147.1536 0.0000 l 166.4172 7.5713 l 166.6116 7.5625 l 166.9896 10.0605 l 167.8212 10.0107 l 168.7212 9.9573 l 169.3656 9.9194 l 170.5428 9.8509 l 171.6588 9.7869 l 172.4508 12.1774 l 174.6324 16.8354 l 175.9212 19.0995 l 176.2704 19.0616 l 176.8032 21.3797 l 177.1236 26.0835 l 177.8328 33.0648 l 178.2288 35.3478 l 178.5348 37.6397 l 178.6932 39.9568 l 178.9092 39.9085 l 179.0856 42.2144 l 179.2080 44.5293 l 179.3124 46.8456 l 179.4420 46.8118 l 179.5320 49.1277 l 179.6184 56.1190 l 179.6940 56.0954 l 179.7444 56.0796 l 179.8164 60.7286 l 179.8452 60.7189 l 179.8956 60.7019 l 179.9100 63.0315 l 179.9244 63.0265 l 179.9352 63.0227 l 179.9568 63.0151 l 179.9640 65.3464 l 179.9676 65.3451 l 179.9820 65.3399 l 179.9892 65.3373 l 179.9964 65.3346 l 180.0000 65.3333 l S
[] 0 d 178.3 63.9333 m 181.7 66.7333 l 178.3 66.7333 m 181.7 63.9333 l S
0.71 0.22 0.18 RG 0.75 w
[] 0 d 118.9728 3.5302 m 138.0348 3.0427 l 139.7772 3.0048 l 149.2236 2.8146 l 166.7088 10.0775 l 166.9572 10.0625 l 167.0652 10.0560 l S
118.3728 2.9302 1.2 1.2 re S
137.4348 2.4427 1.2 1.2 re S
139.1772 2.4048 1.2 1.2 re S
148.6236 2.2146 1.2 1.2 re S
166.1088 9.4775 1.2 1.2 re S
166.3572 9.4625 1.2 1.2 re S
166.4652 9.4560 1.2 1.2 re S
[4 2] 0 d 58.4460 0.0000 m 125.3160 0.0000 l 126.7596 0.0000 l 138.0888 0.0000 l 147.1536 0.0000 l 166.3884 7.5726 l 166.5828 7.5638 l 166.9500 10.0629 l 167.0148 10.0590 l 167.0652 10.0560 l S
[1 1.4] 0 d 58.4460 0.0000 m 125.3160 0.0000 l 126.7596 0.0000 l 138.0888 0.0000 l 147.1536 0.0000 l 166.4172 7.5713 l 166.6116 7.5625 l 166.9896 10.0605 l 167.0580 10.0564 l 167.1156 10.0529 l S
[4 1 1 1] 0 d 58.4460 0.0000 m 125.3160 0.0000 l 126.7596 0.0000 l 138.0888 0.0000 l 147.1536 0.0000 l 166.4172 7.5713 l 166.6116 7.5625 l 166.9896 10.0605 l 167.8212 10.0107 l 168.7212 9.9573 l 169.3656 9.9194 l 170.5428 9.8509 l 171.6588 12.2336 l 172.4508 14.6129 l 174.6324 19.2404 l 175.9212 21.4869 l 176.2704 21.4443 l 176.8032 23.7552 l 177.1236 28.4547 l 177.8328 35.4265 l 178.2288 37.7043 l 178.5348 39.9922 l 178.6932 42.3071 l 178.9092 42.2561 l 179.0856 44.5597 l 179.2080 46.8729 l 179.3124 49.1879 l 179.4420 49.1524 l 179.5320 51.4671 l 179.6184 58.4573 l 179.6940 58.4327 l 179.7444 58.4163 l 179.8164 63.0643 l 179.8452 63.0542 l 179.8956 63.0366 l 179.9100 65.3660 l 179.9244 65.3608 l 179.9352 65.3569 l 179.9568 65.3490 l 179.9640 65.3464 l 179.9676 65.3451 l 179.9820 67.6734 l 179.9892 67.6707 l 179.9964 67.6680 l 180.0000 67.6667 l S
[] 0 d 178.3 66.2667 m 181.7 69.0667 l 178.3 69.0667 m 181.7 66.2667 l S} \par
\curvepanel{W7Z10}{3}{0.82 G 0.35 w 0 0 m 0 70 l 180 70 l S 0 0 m 180 0 l S 90 0 m 90 -2 l S
0.09 0.35 0.57 RG 0.75 w
[] 0 d 0.0900 0.0000 m 0.7200 0.0000 l 1.7100 0.0000 l 2.7900 0.0000 l 4.2300 0.0000 l 8.1000 0.0000 l 9.1800 0.0000 l S
-0.5100 -0.6000 1.2 1.2 re S
0.1200 -0.6000 1.2 1.2 re S
1.1100 -0.6000 1.2 1.2 re S
2.1900 -0.6000 1.2 1.2 re S
3.6300 -0.6000 1.2 1.2 re S
7.5000 -0.6000 1.2 1.2 re S
8.5800 -0.6000 1.2 1.2 re S
[4 2] 0 d 0.1800 0.0000 m 0.2700 0.0000 l 0.7200 0.0000 l 0.8100 0.0000 l 3.5100 0.0000 l 4.3200 0.0000 l 5.5800 0.0000 l 6.2100 0.0000 l 7.4700 0.0000 l 7.8300 0.0000 l 8.6400 0.0000 l 8.8200 0.0000 l 9.0000 0.0000 l 9.1800 0.0000 l S
[1 1.4] 0 d 0.1800 0.0000 m 0.2700 0.0000 l 0.7200 0.0000 l 0.8100 0.0000 l 3.5100 0.0000 l 4.3200 0.0000 l 5.5800 0.0000 l 6.2100 0.0000 l 7.4700 0.0000 l 7.8300 0.0000 l 8.6400 0.0000 l 8.9100 0.0000 l 9.0900 0.0000 l 9.2700 0.0000 l S
[4 1 1 1] 0 d 0.1800 0.0000 m 0.2700 0.0000 l 0.7200 0.0000 l 0.8100 0.0000 l 3.6000 0.0000 l 4.9500 0.0000 l 7.3800 0.0000 l 11.8800 0.0000 l 16.2900 0.0000 l 20.5200 0.0000 l 26.3700 0.0000 l 30.0600 0.0000 l 32.8500 0.0000 l 35.5500 0.0000 l 38.7000 0.0000 l 41.4900 0.0000 l 45.1800 0.0000 l 47.8800 0.0000 l 51.4800 0.0000 l 53.3700 0.0000 l 55.5300 0.0000 l 58.0500 0.0000 l 61.9200 0.0000 l 65.1600 6.4457 l 68.4900 6.1323 l 70.7400 5.9372 l 72.2700 8.7173 l 74.5200 8.4541 l 77.0400 10.9034 l 79.4700 10.5700 l 80.7300 10.4051 l 82.1700 10.2227 l 84.0600 9.9929 l 85.3200 9.8453 l 87.1200 9.6419 l 89.0100 9.4371 l 91.2600 11.5056 l 92.9700 11.2940 l 94.9500 11.0585 l 96.3000 10.9034 l 98.2800 10.6838 l 100.3500 10.4634 l 101.8800 10.3062 l 103.0500 10.1892 l 103.8600 10.1098 l 105.2100 9.9800 l 106.1100 11.8745 l 107.0100 11.7746 l 108.5400 13.5434 l 109.6200 17.2414 l 110.7000 17.0732 l 111.8700 18.7718 l 113.3100 20.3866 l 113.9400 20.2738 l 115.3800 20.0208 l 116.9100 23.3513 l 118.0800 23.1199 l 119.1600 22.9104 l 120.2400 24.4511 l 121.4100 25.9451 l 121.7700 25.8684 l 123.4800 25.5102 l 124.2900 25.3440 l 125.0100 25.1980 l 126.3600 24.9288 l 126.9900 24.8051 l 128.7000 26.1072 l 129.4200 27.5846 l 130.3200 27.3941 l 130.7700 27.2998 l 131.5800 27.1318 l 132.7500 28.4746 l 133.5600 28.3019 l 134.3700 28.1313 l 134.7300 28.0561 l 135.6300 27.8699 l 136.6200 27.6680 l 137.5200 27.4869 l 138.4200 27.3082 l 139.5900 27.0793 l 140.0400 26.9923 l 141.1200 26.7857 l 142.0200 26.6160 l 143.1000 26.4151 l 143.7300 27.7604 l 144.5400 27.6048 l 144.9900 28.9675 l 145.6200 28.8422 l 146.3400 30.1353 l 146.7900 30.0429 l 147.0600 29.9878 l 147.7800 31.2627 l 148.2300 31.1678 l 148.8600 31.0359 l 149.5800 32.2904 l 150.3000 32.1357 l 151.0200 31.9825 l 151.3800 31.9065 l 151.8300 31.8119 l 152.6400 31.6431 l 153.0900 31.5501 l 154.1700 31.3291 l 154.5300 31.2561 l 154.8900 31.1834 l 155.0700 32.5015 l 155.6100 32.3887 l 155.9700 32.3139 l 156.2400 32.2581 l 157.0500 32.0917 l 157.2300 32.0550 l 157.5900 31.9817 l 158.1300 31.8725 l 158.4900 33.1251 l 159.0300 33.0126 l 159.2100 32.9753 l 159.9300 32.8269 l 160.2000 32.7715 l 160.7400 32.6614 l 161.3700 32.5339 l 161.6400 33.7788 l 161.8200 35.0389 l 162.1800 34.9612 l 162.5400 36.1757 l 162.9000 36.0958 l 163.2600 36.0162 l 163.8000 35.8974 l 164.2500 35.7991 l 164.4300 37.0370 l 164.8800 36.9360 l 165.1500 36.8756 l 165.4200 36.8154 l 165.6000 36.7754 l 165.6900 36.7554 l 165.9600 36.6956 l 166.3200 36.6162 l 166.5900 36.5568 l 166.8600 36.4977 l 166.9500 36.4780 l 167.4000 36.3799 l 167.7600 37.5536 l 167.9400 37.5134 l 168.6600 38.5984 l 169.0200 38.5162 l 169.2900 38.4547 l 169.6500 38.3731 l 169.8300 38.3325 l 170.1000 38.2716 l 170.4600 38.1908 l 170.7300 38.1304 l 171.0000 38.0702 l 171.3600 39.2157 l 171.7200 39.1335 l 172.1700 39.0312 l 172.3500 38.9904 l 172.4400 38.9701 l 172.8000 38.8889 l 173.1600 40.0208 l 173.4300 39.9585 l 173.5200 41.1480 l 173.6100 41.1267 l 173.7900 41.0841 l 173.9700 41.0416 l 174.0600 41.0203 l 174.1500 40.9991 l 174.4200 40.9357 l 174.6000 40.8935 l 174.7800 40.8514 l 174.8700 40.8303 l 174.9600 40.8093 l 175.0500 40.7883 l 175.1400 40.7674 l 175.3200 40.7255 l 175.5000 41.8803 l 175.6800 41.8374 l 175.7700 41.8160 l 175.9500 41.7732 l 176.0400 41.7519 l 176.1300 41.7305 l 176.3100 41.6879 l 176.4000 41.6667 l 176.4900 41.6454 l 176.6700 41.6030 l 176.7600 41.5818 l 176.9400 41.5395 l 177.0300 41.5184 l 177.1200 41.4973 l 177.3000 41.4552 l 177.3900 41.4341 l 177.4800 41.4131 l 177.5700 41.3921 l 177.6600 41.3712 l 177.8400 41.3293 l 178.1100 43.6247 l 178.3800 44.7360 l 178.4700 44.7134 l 178.5600 44.6909 l 178.6500 45.8438 l 178.7400 45.8207 l 178.8300 45.7977 l 178.9200 45.7746 l 179.0100 45.7516 l 179.1000 45.7286 l 179.1900 45.7057 l 179.2800 45.6827 l 179.4600 45.6369 l 179.5500 45.6140 l 179.6400 46.7602 l 179.7300 46.7368 l 179.8200 46.7134 l 179.9100 46.6900 l 180.0000 46.6667 l S
[] 0 d 178.3 45.2667 m 181.7 48.0667 l 178.3 48.0667 m 181.7 45.2667 l S
0.71 0.22 0.18 RG 0.75 w
[] 0 d 0.0900 0.0000 m 0.7200 0.0000 l 1.7100 0.0000 l 2.7900 0.0000 l 4.2300 0.0000 l 8.1000 0.0000 l 9.1800 0.0000 l S
-0.5100 -0.6000 1.2 1.2 re S
0.1200 -0.6000 1.2 1.2 re S
1.1100 -0.6000 1.2 1.2 re S
2.1900 -0.6000 1.2 1.2 re S
3.6300 -0.6000 1.2 1.2 re S
7.5000 -0.6000 1.2 1.2 re S
8.5800 -0.6000 1.2 1.2 re S
[4 2] 0 d 0.1800 0.0000 m 0.2700 0.0000 l 0.7200 0.0000 l 0.8100 0.0000 l 3.5100 0.0000 l 4.3200 0.0000 l 5.5800 0.0000 l 6.2100 0.0000 l 7.4700 0.0000 l 7.8300 0.0000 l 8.6400 0.0000 l 8.8200 0.0000 l 9.0000 0.0000 l 9.1800 0.0000 l S
[1 1.4] 0 d 0.1800 0.0000 m 0.2700 0.0000 l 0.7200 0.0000 l 0.8100 0.0000 l 3.5100 0.0000 l 4.3200 0.0000 l 5.5800 0.0000 l 6.2100 0.0000 l 7.4700 0.0000 l 7.8300 0.0000 l 8.6400 0.0000 l 8.9100 0.0000 l 9.0900 0.0000 l 9.2700 0.0000 l S
[4 1 1 1] 0 d 0.1800 0.0000 m 0.2700 0.0000 l 0.7200 0.0000 l 0.8100 0.0000 l 3.6000 0.0000 l 4.9500 0.0000 l 7.3800 0.0000 l 11.8800 0.0000 l 16.2900 0.0000 l 20.5200 0.0000 l 26.3700 0.0000 l 30.0600 0.0000 l 32.8500 0.0000 l 35.5500 0.0000 l 38.7000 0.0000 l 41.4900 0.0000 l 45.1800 0.0000 l 47.8800 0.0000 l 51.4800 0.0000 l 53.3700 0.0000 l 55.5300 0.0000 l 58.0500 0.0000 l 61.9200 0.0000 l 65.1600 9.6685 l 68.4900 9.1984 l 70.7400 8.9059 l 72.2700 8.7173 l 74.5200 8.4541 l 77.0400 10.9034 l 79.4700 10.5700 l 80.7300 10.4051 l 82.1700 10.2227 l 84.0600 9.9929 l 85.3200 9.8453 l 87.1200 9.6419 l 89.0100 9.4371 l 91.2600 9.2045 l 92.9700 9.0352 l 94.9500 8.8468 l 96.3000 8.7227 l 98.2800 8.5470 l 100.3500 8.3707 l 101.8800 8.2450 l 103.0500 8.1514 l 103.8600 8.0878 l 105.2100 7.9840 l 106.1100 7.9163 l 107.0100 7.8497 l 108.5400 7.7391 l 109.6200 9.5785 l 110.7000 9.4851 l 111.8700 9.3859 l 113.3100 9.2666 l 113.9400 9.2154 l 115.3800 9.1004 l 116.9100 12.5738 l 118.0800 12.4492 l 119.1600 14.0987 l 120.2400 15.7186 l 121.4100 17.2968 l 121.7700 17.2456 l 123.4800 18.7075 l 124.2900 18.5856 l 125.0100 18.4785 l 126.3600 18.2811 l 126.9900 18.1904 l 128.7000 19.5804 l 129.4200 21.0941 l 130.3200 20.9484 l 130.7700 20.8763 l 131.5800 20.7478 l 132.7500 20.5650 l 133.5600 20.4403 l 134.3700 20.3170 l 134.7300 20.2627 l 135.6300 20.1283 l 136.6200 21.5195 l 137.5200 21.3787 l 138.4200 21.2397 l 139.5900 21.0617 l 140.0400 20.9940 l 141.1200 22.3214 l 142.0200 22.1800 l 143.1000 22.0126 l 143.7300 23.3772 l 144.5400 23.2462 l 144.9900 23.1740 l 145.6200 23.0738 l 146.3400 24.3952 l 146.7900 24.3205 l 147.0600 24.2758 l 147.7800 25.5786 l 148.2300 25.5009 l 148.8600 25.3930 l 149.5800 26.6747 l 150.3000 26.5469 l 151.0200 26.4203 l 151.3800 27.7447 l 151.8300 27.6625 l 152.6400 27.5157 l 153.0900 27.4348 l 154.1700 27.2427 l 154.5300 27.1792 l 154.8900 27.1160 l 155.0700 28.4388 l 155.6100 28.3401 l 155.9700 28.2747 l 156.2400 28.2258 l 157.0500 28.0802 l 157.2300 28.0481 l 157.5900 27.9840 l 158.1300 27.8884 l 158.4900 27.8251 l 159.0300 27.7306 l 159.2100 27.6993 l 159.9300 28.8876 l 160.2000 28.8390 l 160.7400 28.7421 l 161.3700 28.6299 l 161.6400 29.8812 l 161.8200 29.8480 l 162.1800 29.7817 l 162.5400 29.7158 l 162.9000 29.6501 l 163.2600 30.8710 l 163.8000 30.7692 l 164.2500 30.6849 l 164.4300 31.9285 l 164.8800 31.8413 l 165.1500 31.7893 l 165.4200 31.7374 l 165.6000 31.7029 l 165.6900 31.6857 l 165.9600 31.6341 l 166.3200 31.5657 l 166.5900 31.5145 l 166.8600 31.4635 l 166.9500 31.4465 l 167.4000 31.3620 l 167.7600 32.5465 l 167.9400 32.5116 l 168.6600 32.3728 l 169.0200 32.3039 l 169.2900 32.2523 l 169.6500 32.1839 l 169.8300 32.1498 l 170.1000 32.0988 l 170.4600 32.0310 l 170.7300 31.9803 l 171.0000 31.9298 l 171.3600 33.0882 l 171.7200 33.0189 l 172.1700 34.1523 l 172.3500 34.1166 l 172.4400 34.0988 l 172.8000 34.0278 l 173.1600 35.1698 l 173.4300 35.1150 l 173.5200 35.0968 l 173.6100 35.0786 l 173.7900 35.0423 l 173.9700 35.0060 l 174.0600 34.9879 l 174.1500 34.9699 l 174.4200 34.9157 l 174.6000 34.8797 l 174.7800 34.8438 l 174.8700 34.8259 l 174.9600 34.8080 l 175.0500 34.7901 l 175.1400 34.7722 l 175.3200 34.7365 l 175.5000 34.7009 l 175.6800 34.6653 l 175.7700 34.6476 l 175.9500 34.6121 l 176.0400 35.7873 l 176.1300 35.7690 l 176.3100 36.9236 l 176.4000 36.9048 l 176.4900 36.8859 l 176.6700 36.8484 l 176.7600 36.8296 l 176.9400 36.7921 l 177.0300 36.7734 l 177.1200 36.7547 l 177.3000 36.7174 l 177.3900 36.6988 l 177.4800 36.6802 l 177.5700 36.6616 l 177.6600 36.6430 l 177.8400 37.7868 l 178.1100 37.7295 l 178.3800 38.8496 l 178.4700 38.8301 l 178.5600 38.8105 l 178.6500 38.7909 l 178.7400 38.7714 l 178.8300 38.7519 l 178.9200 38.7324 l 179.0100 38.7129 l 179.1000 38.6935 l 179.1900 38.6740 l 179.2800 38.6546 l 179.4600 38.6158 l 179.5500 38.5965 l 179.6400 38.5772 l 179.7300 38.5578 l 179.8200 38.5385 l 179.9100 38.5193 l 180.0000 38.5000 l S
[] 0 d 178.3 37.1000 m 181.7 39.9000 l 178.3 39.9000 m 181.7 37.1000 l S} \hfill
\par\medskip
As a threshold is relaxed, the risk can rise or fall depending on which shots enter next.

\clearpage
\noindent{\large\bfseries Retention and risk on Kunlun and in the three starred samples}\par\smallskip
\noindent\curvekey\par\medskip
\noindent
\curvepanel{K4Z1}{22}{0.82 G 0.35 w 0 0 m 0 70 l 180 70 l S 0 0 m 180 0 l S 90 0 m 90 -2 l S
0.09 0.35 0.57 RG 0.75 w
[] 0 d 85.5196 8.3610 m 106.2530 13.4591 l 114.8581 14.4294 l 115.8010 14.7463 l 116.0551 14.8301 l 116.2301 14.8155 l 116.2386 14.8299 l S
84.9196 7.7610 1.2 1.2 re S
105.6530 12.8591 1.2 1.2 re S
114.2581 13.8294 1.2 1.2 re S
115.2010 14.1463 1.2 1.2 re S
115.4551 14.2301 1.2 1.2 re S
115.6301 14.2155 1.2 1.2 re S
115.6386 14.2299 1.2 1.2 re S
[4 2] 0 d 30.4649 0.0295 m 71.7764 4.3552 l 91.1236 6.2696 l 102.5180 10.2605 l 113.6808 13.4805 l 115.9196 14.6847 l 116.2245 14.8008 l 116.2386 14.8299 l S
[1 1.4] 0 d 30.4649 0.0295 m 71.7764 4.3552 l 92.3574 6.8375 l 107.9610 15.5759 l 130.1032 25.4841 l 140.5546 34.1918 l 145.8226 38.7163 l 146.9378 39.8958 l 146.9547 39.9156 l S
[4 1 1 1] 0 d 30.4649 0.0295 m 71.7764 4.3552 l 92.3574 6.8375 l 107.9610 15.5759 l 130.1032 25.4841 l 140.5546 34.1918 l 146.2941 39.2731 l 150.2437 42.1030 l 153.3859 43.9578 l 155.9070 44.8257 l 158.5241 46.5166 l 162.2507 48.7258 l 166.8073 51.7244 l 180.0000 58.7627 l S
[] 0 d 178.3 57.3627 m 181.7 60.1627 l 178.3 60.1627 m 181.7 57.3627 l S
0.71 0.22 0.18 RG 0.75 w
[] 0 d 85.5196 9.4114 m 106.2530 14.6511 l 114.8581 15.7980 l 115.8010 16.2745 l 116.0551 16.5329 l 116.2301 16.5235 l 116.2386 16.5378 l S
84.9196 8.8114 1.2 1.2 re S
105.6530 14.0511 1.2 1.2 re S
114.2581 15.1980 1.2 1.2 re S
115.2010 15.6745 1.2 1.2 re S
115.4551 15.9329 1.2 1.2 re S
115.6301 15.9235 1.2 1.2 re S
115.6386 15.9378 1.2 1.2 re S
[4 2] 0 d 30.4649 0.0295 m 71.7764 4.9935 l 91.1236 6.7723 l 102.5180 11.3909 l 113.6808 14.9107 l 115.9196 16.3585 l 116.2245 16.5089 l 116.2386 16.5378 l S
[1 1.4] 0 d 30.4649 0.0295 m 71.7764 4.9935 l 92.3574 7.3335 l 107.9610 17.8723 l 130.1032 29.4679 l 140.5546 39.6625 l 145.8226 45.1597 l 146.9378 46.3759 l 146.9547 46.3950 l S
[4 1 1 1] 0 d 30.4649 0.0295 m 71.7764 4.9935 l 92.3574 7.3335 l 107.9610 17.8723 l 130.1032 29.4679 l 140.5546 39.6625 l 146.2941 45.8370 l 150.2437 49.1281 l 153.3859 51.5184 l 155.9070 52.4541 l 158.5241 54.3364 l 162.2507 56.8919 l 166.8073 59.9260 l 180.0000 68.0150 l S
[] 0 d 178.3 66.6150 m 181.7 69.4150 l 178.3 69.4150 m 181.7 66.6150 l S} \hfill
\curvepanel{K4X1}{23}{0.82 G 0.35 w 0 0 m 0 70 l 180 70 l S 0 0 m 180 0 l S 90 0 m 90 -2 l S
0.09 0.35 0.57 RG 0.75 w
[] 0 d 83.9985 8.4515 m 103.9248 12.6910 l 110.4179 14.3050 l 113.9269 14.8119 l 114.3968 14.9504 l 114.5785 15.1871 l 114.6102 15.2212 l S
83.3985 7.8515 1.2 1.2 re S
103.3248 12.0910 1.2 1.2 re S
109.8179 13.7050 1.2 1.2 re S
113.3269 14.2119 1.2 1.2 re S
113.7968 14.3504 1.2 1.2 re S
113.9785 14.5871 1.2 1.2 re S
114.0102 14.6212 1.2 1.2 re S
[4 2] 0 d 29.5593 0.0594 m 67.7858 3.0810 l 86.6194 3.8598 l 99.4817 9.0679 l 108.3304 12.4584 l 114.0595 14.5254 l 114.4487 14.9590 l 114.6102 15.2212 l S
[1 1.4] 0 d 29.5593 0.0594 m 67.7858 3.0810 l 87.1153 4.0292 l 103.4317 11.9795 l 122.6603 21.2189 l 137.2266 30.4898 l 143.9129 36.7256 l 145.8649 38.8030 l 145.8851 38.8337 l S
[4 1 1 1] 0 d 29.5593 0.0594 m 67.7858 3.0810 l 87.1153 4.0292 l 103.4317 11.9795 l 122.6603 21.2189 l 137.2266 30.4898 l 144.1148 36.9421 l 148.2580 40.6034 l 152.2312 42.8351 l 154.7166 44.1492 l 157.7180 46.0352 l 161.1347 47.9291 l 166.5293 50.9345 l 180.0000 56.9363 l S
[] 0 d 178.3 55.5363 m 181.7 58.3363 l 178.3 58.3363 m 181.7 55.5363 l S
0.71 0.22 0.18 RG 0.75 w
[] 0 d 83.9985 8.5037 m 103.9248 12.9528 l 110.4179 14.7104 l 113.9269 15.3587 l 114.3968 15.5564 l 114.5785 15.9453 l 114.6102 15.9869 l S
83.3985 7.9037 1.2 1.2 re S
103.3248 12.3528 1.2 1.2 re S
109.8179 14.1104 1.2 1.2 re S
113.3269 14.7587 1.2 1.2 re S
113.7968 14.9564 1.2 1.2 re S
113.9785 15.3453 1.2 1.2 re S
114.0102 15.3869 1.2 1.2 re S
[4 2] 0 d 29.5593 0.0594 m 67.7858 3.0681 l 86.6194 3.8497 l 99.4817 9.0944 l 108.3304 12.5799 l 114.0595 15.0562 l 114.4487 15.6337 l 114.6102 15.9869 l S
[1 1.4] 0 d 29.5593 0.0594 m 67.7858 3.0681 l 87.1153 4.0192 l 103.4317 13.4472 l 122.6603 24.3882 l 137.2266 34.9916 l 143.9129 42.2805 l 145.8649 44.7287 l 145.8851 44.7646 l S
[4 1 1 1] 0 d 29.5593 0.0594 m 67.7858 3.0681 l 87.1153 4.0192 l 103.4317 13.4472 l 122.6603 24.3882 l 137.2266 34.9916 l 144.1148 42.5014 l 148.2580 46.9721 l 152.2312 49.7754 l 154.7166 51.3580 l 157.7180 53.3239 l 161.1347 55.7766 l 166.5293 59.2339 l 180.0000 67.1204 l S
[] 0 d 178.3 65.7204 m 181.7 68.5204 l 178.3 68.5204 m 181.7 65.7204 l S} \par
\curvepanel{K4Z2}{46}{0.82 G 0.35 w 0 0 m 0 70 l 180 70 l S 0 0 m 180 0 l S 90 0 m 90 -2 l S
0.09 0.35 0.57 RG 0.75 w
[] 0 d 33.4440 9.4187 m 53.3520 16.8398 l 59.8320 19.5024 l 63.2340 20.4891 l 63.9000 20.6185 l 64.9260 20.5458 l 65.0520 20.5902 l S
32.8440 8.8187 1.2 1.2 re S
52.7520 16.2398 1.2 1.2 re S
59.2320 18.9024 1.2 1.2 re S
62.6340 19.8891 1.2 1.2 re S
63.3000 20.0185 1.2 1.2 re S
64.3260 19.9458 1.2 1.2 re S
64.4520 19.9902 1.2 1.2 re S
[4 2] 0 d 6.4080 0.0000 m 26.3880 3.7369 l 33.6600 4.3943 l 44.3340 9.7001 l 52.8300 14.5693 l 60.5880 18.0836 l 63.8460 19.6492 l 64.9440 20.5401 l 65.0340 20.5959 l 65.0520 20.5902 l S
[1 1.4] 0 d 6.4080 0.0000 m 26.3880 3.7369 l 34.0560 4.8258 l 46.7820 12.7056 l 63.3420 22.0109 l 82.9080 31.6175 l 100.4580 40.1089 l 112.3380 45.8643 l 116.7840 48.2932 l 117.5940 48.6826 l 117.6300 48.7143 l S
[4 1 1 1] 0 d 6.4080 0.0000 m 26.3880 3.7369 l 34.0560 4.8258 l 46.7820 12.7056 l 63.3420 22.0109 l 82.9080 31.6175 l 100.7820 40.4148 l 114.9300 47.1894 l 125.3340 52.0359 l 132.0120 54.4456 l 136.4040 56.0260 l 138.5460 56.8008 l 141.1560 57.3029 l 143.8740 57.6673 l 145.7280 57.9486 l 148.1220 58.2141 l 151.7580 58.6242 l 155.7720 59.2413 l 160.4160 60.0192 l 167.3640 61.5046 l 180.0000 64.5978 l S
[] 0 d 178.3 63.1978 m 181.7 65.9978 l 178.3 65.9978 m 181.7 63.1978 l S
0.71 0.22 0.18 RG 0.75 w
[] 0 d 33.4440 11.0568 m 53.3520 18.3800 l 59.8320 21.2421 l 63.2340 22.3518 l 63.9000 22.6332 l 64.9260 22.5708 l 65.0520 22.6113 l S
32.8440 10.4568 1.2 1.2 re S
52.7520 17.7800 1.2 1.2 re S
59.2320 20.6421 1.2 1.2 re S
62.6340 21.7518 1.2 1.2 re S
63.3000 22.0332 1.2 1.2 re S
64.3260 21.9708 1.2 1.2 re S
64.4520 22.0113 1.2 1.2 re S
[4 2] 0 d 6.4080 0.0000 m 26.3880 4.4635 l 33.6600 4.9640 l 44.3340 10.9358 l 52.8300 15.6581 l 60.5880 19.7112 l 63.8460 21.5798 l 64.9440 22.5646 l 65.0340 22.6176 l 65.0520 22.6113 l S
[1 1.4] 0 d 6.4080 0.0000 m 26.3880 4.4635 l 34.0560 5.3888 l 46.7820 14.1693 l 63.3420 23.7407 l 82.9080 35.3839 l 100.4580 44.9351 l 112.3380 50.8628 l 116.7840 53.4532 l 117.5940 53.8071 l 117.6300 53.8372 l S
[4 1 1 1] 0 d 6.4080 0.0000 m 26.3880 4.4635 l 34.0560 5.3888 l 46.7820 14.1693 l 63.3420 23.7407 l 82.9080 35.3839 l 100.7820 45.2798 l 114.9300 52.4565 l 125.3340 57.8711 l 132.0120 60.6081 l 136.4040 61.9700 l 138.5460 62.6924 l 141.1560 63.1244 l 143.8740 63.3598 l 145.7280 63.7003 l 148.1220 64.0392 l 151.7580 64.4542 l 155.7720 65.0968 l 160.4160 65.7223 l 167.3640 67.0528 l 180.0000 69.7261 l S
[] 0 d 178.3 68.3261 m 181.7 71.1261 l 178.3 71.1261 m 181.7 68.3261 l S} \hfill
\curvepanel{K6Z1}{27}{0.82 G 0.35 w 0 0 m 0 70 l 180 70 l S 0 0 m 180 0 l S 90 0 m 90 -2 l S
0.09 0.35 0.57 RG 0.75 w
[] 0 d 35.1921 0.4112 m 61.3652 2.4466 l 61.8257 2.5161 l S
34.5921 -0.1888 1.2 1.2 re S
60.7652 1.8466 1.2 1.2 re S
61.2257 1.9161 1.2 1.2 re S
[4 2] 0 d 35.1921 0.4112 m 54.7951 2.1787 l 61.3652 2.4466 l 61.8257 2.5161 l S
[1 1.4] 0 d 35.1921 0.4112 m 73.7889 11.3336 l 92.8501 15.5592 l 108.1205 28.9875 l 125.4444 38.3897 l 138.8217 42.3086 l 139.0519 42.5464 l S
[4 1 1 1] 0 d 35.1921 0.4112 m 73.7889 11.3336 l 92.8501 15.5592 l 108.1205 28.9875 l 125.4444 38.3897 l 143.4032 43.6815 l 147.9057 46.2001 l 150.6314 47.9259 l 154.7548 49.5204 l 161.3714 52.6836 l 169.2252 56.3348 l 180.0000 61.4843 l S
[] 0 d 178.3 60.0843 m 181.7 62.8843 l 178.3 62.8843 m 181.7 60.0843 l S
0.71 0.22 0.18 RG 0.75 w
[] 0 d 35.1921 0.4112 m 61.3652 2.4466 l 61.8257 2.5161 l S
34.5921 -0.1888 1.2 1.2 re S
60.7652 1.8466 1.2 1.2 re S
61.2257 1.9161 1.2 1.2 re S
[4 2] 0 d 35.1921 0.4112 m 54.7951 2.1787 l 61.3652 2.4466 l 61.8257 2.5161 l S
[1 1.4] 0 d 35.1921 0.4112 m 73.7889 11.9465 l 92.8501 16.0462 l 108.1205 31.5361 l 125.4444 42.2734 l 138.8217 46.3827 l 139.0519 46.6354 l S
[4 1 1 1] 0 d 35.1921 0.4112 m 73.7889 11.9465 l 92.8501 16.0462 l 108.1205 31.5361 l 125.4444 42.2734 l 143.4032 48.1047 l 147.9057 50.7781 l 150.6314 52.6092 l 154.7548 54.5737 l 161.3714 58.2322 l 169.2252 62.2744 l 180.0000 68.2843 l S
[] 0 d 178.3 66.8843 m 181.7 69.6843 l 178.3 69.6843 m 181.7 66.8843 l S} \par
\curvepanel{K6X1}{28}{0.82 G 0.35 w 0 0 m 0 70 l 180 70 l S 0 0 m 180 0 l S 90 0 m 90 -2 l S
0.09 0.35 0.57 RG 0.75 w
[] 0 d 36.1810 0.3384 m 51.9013 1.6412 l 52.0760 1.6664 l S
35.5810 -0.2616 1.2 1.2 re S
51.3013 1.0412 1.2 1.2 re S
51.4760 1.0664 1.2 1.2 re S
[4 2] 0 d 36.1810 0.3384 m 50.0039 1.3947 l 51.9013 1.6412 l 52.0760 1.6664 l S
[1 1.4] 0 d 36.1810 0.3384 m 70.0089 12.6920 l 88.2250 14.9895 l 100.9789 26.7145 l 118.6903 36.5480 l 137.2429 40.7273 l 137.6752 41.2258 l S
[4 1 1 1] 0 d 36.1810 0.3384 m 70.0089 12.6920 l 88.2250 14.9895 l 100.9789 26.7145 l 118.6903 36.5480 l 139.1553 41.4416 l 144.0681 44.1857 l 147.1262 46.4372 l 153.1933 49.2653 l 160.0717 52.2803 l 167.3441 55.6711 l 180.0000 62.0260 l S
[] 0 d 178.3 60.6260 m 181.7 63.4260 l 178.3 63.4260 m 181.7 60.6260 l S
0.71 0.22 0.18 RG 0.75 w
[] 0 d 36.1810 0.3384 m 51.9013 1.6412 l 52.0760 1.6664 l S
35.5810 -0.2616 1.2 1.2 re S
51.3013 1.0412 1.2 1.2 re S
51.4760 1.0664 1.2 1.2 re S
[4 2] 0 d 36.1810 0.3384 m 50.0039 1.3947 l 51.9013 1.6412 l 52.0760 1.6664 l S
[1 1.4] 0 d 36.1810 0.3384 m 70.0089 12.6616 l 88.2250 14.9654 l 100.9789 28.0748 l 118.6903 39.7192 l 137.2429 43.9508 l 137.6752 44.4625 l S
[4 1 1 1] 0 d 36.1810 0.3384 m 70.0089 12.6616 l 88.2250 14.9654 l 100.9789 28.0748 l 118.6903 39.7192 l 139.1553 44.6782 l 144.0681 47.7850 l 147.1262 50.1028 l 153.1933 53.1402 l 160.0717 56.2514 l 167.3441 60.5800 l 180.0000 67.5747 l S
[] 0 d 178.3 66.1747 m 181.7 68.9747 l 178.3 68.9747 m 181.7 66.1747 l S} \hfill
\curvepanel{W3Z10$^*$}{7}{0.82 G 0.35 w 0 0 m 0 70 l 180 70 l S 0 0 m 180 0 l S 90 0 m 90 -2 l S
0.09 0.35 0.57 RG 0.75 w
[] 0 d 16.4498 0.0000 m 44.8842 2.0961 l 56.3549 5.3294 l 59.3077 7.1385 l 63.6499 8.3570 l 66.7944 9.0471 l 70.0981 9.7047 l S
15.8498 -0.6000 1.2 1.2 re S
44.2842 1.4961 1.2 1.2 re S
55.7549 4.7294 1.2 1.2 re S
58.7077 6.5385 1.2 1.2 re S
63.0499 7.7570 1.2 1.2 re S
66.1944 8.4471 1.2 1.2 re S
69.4981 9.1047 1.2 1.2 re S
[4 2] 0 d 16.4498 0.0000 m 44.7178 2.1039 l 53.5180 3.5835 l 64.1420 6.3184 l 68.1948 7.7470 l 69.6675 8.9337 l 69.9895 9.5647 l 70.0836 9.6551 l 70.0945 9.7052 l 70.0981 9.7047 l S
[1 1.4] 0 d 16.4498 0.0000 m 50.4025 5.7434 l 64.4279 8.2561 l 82.2274 17.6905 l 90.8395 24.0997 l 94.8307 28.0459 l 96.0393 29.9160 l 96.4446 30.5031 l 96.5242 30.7029 l 96.5423 30.8096 l 96.5459 30.8084 l S
[4 1 1 1] 0 d 16.4498 0.0000 m 50.4025 5.7434 l 64.4279 8.2561 l 82.2274 17.6905 l 91.4836 24.9189 l 100.3164 31.3819 l 108.9177 35.1495 l 124.0540 40.4574 l 125.4543 42.3421 l 129.3768 43.6035 l 134.6201 44.4588 l 156.9826 46.1010 l 158.2816 46.7514 l 159.8159 48.5215 l 161.8857 49.1528 l 163.7962 49.9492 l 165.9058 50.6227 l 168.0299 51.8779 l 169.9803 53.2411 l 171.4494 54.1145 l 173.1465 55.1306 l 174.4419 56.5259 l 175.5275 56.9803 l 176.3236 57.4824 l 177.0690 58.2008 l 177.6878 58.4869 l 178.0424 58.7972 l 178.3753 58.9309 l 178.6177 59.1548 l 178.8963 59.4268 l 179.1098 59.5580 l 179.2980 59.7982 l 179.4464 59.9907 l 179.5839 60.1261 l 179.6852 60.2533 l 179.7576 60.2895 l 179.7937 60.2975 l 179.8444 60.3207 l 179.8770 60.3299 l 179.8951 60.3238 l 179.9204 60.3556 l 179.9312 60.3720 l 179.9493 60.4263 l 179.9711 60.4592 l 179.9783 60.4970 l 179.9819 60.5159 l 179.9928 60.5525 l 179.9964 60.5512 l 180.0000 60.5500 l S
[] 0 d 178.3 59.1500 m 181.7 61.9500 l 178.3 61.9500 m 181.7 59.1500 l S
0.71 0.22 0.18 RG 0.75 w
[] 0 d 16.4498 0.0000 m 44.8842 1.8542 l 56.3549 4.7515 l 59.3077 6.2843 l 63.6499 6.7652 l 66.7944 7.1510 l 70.0981 7.9496 l S
15.8498 -0.6000 1.2 1.2 re S
44.2842 1.2542 1.2 1.2 re S
55.7549 4.1515 1.2 1.2 re S
58.7077 5.6843 1.2 1.2 re S
63.0499 6.1652 1.2 1.2 re S
66.1944 6.5510 1.2 1.2 re S
69.4981 7.3496 1.2 1.2 re S
[4 2] 0 d 16.4498 0.0000 m 44.7178 1.8611 l 53.5180 3.2454 l 64.1420 5.4722 l 68.1948 6.5266 l 69.6675 7.3235 l 69.9895 7.8068 l 70.0836 7.8480 l 70.0945 7.9500 l 70.0981 7.9496 l S
[1 1.4] 0 d 16.4498 0.0000 m 50.4025 5.5280 l 64.4279 7.9753 l 82.2274 15.6663 l 90.8395 21.4308 l 94.8307 24.8407 l 96.0393 26.3366 l 96.4446 26.9388 l 96.5242 27.1790 l 96.5423 27.2864 l 96.5459 27.2853 l S
[4 1 1 1] 0 d 16.4498 0.0000 m 50.4025 5.5280 l 64.4279 7.9753 l 82.2274 15.6663 l 91.4836 22.2688 l 100.3164 28.3880 l 108.9177 31.8272 l 124.0540 36.6362 l 125.4543 38.5348 l 129.3768 39.7438 l 134.6201 40.3462 l 156.9826 41.3757 l 158.2816 42.0420 l 159.8159 43.6308 l 161.8857 44.2130 l 163.7962 44.9786 l 165.9058 45.5844 l 168.0299 46.5587 l 169.9803 47.7914 l 171.4494 48.6060 l 173.1465 49.4880 l 174.4419 50.5310 l 175.5275 50.8576 l 176.3236 51.2847 l 177.0690 51.8249 l 177.6878 52.0517 l 178.0424 52.3139 l 178.3753 52.3988 l 178.6177 52.5911 l 178.8963 52.8328 l 179.1098 52.9718 l 179.2980 53.0979 l 179.4464 53.2758 l 179.5839 53.3559 l 179.6852 53.4869 l 179.7576 53.5056 l 179.7937 53.5351 l 179.8444 53.5603 l 179.8770 53.5707 l 179.8951 53.5653 l 179.9204 53.5980 l 179.9312 53.6149 l 179.9493 53.6095 l 179.9711 53.6231 l 179.9783 53.6411 l 179.9819 53.6601 l 179.9928 53.6569 l 179.9964 53.6558 l 180.0000 53.6547 l S
[] 0 d 178.3 52.2547 m 181.7 55.0547 l 178.3 55.0547 m 181.7 52.2547 l S} \par
\curvepanel{W5Z10$^*$}{4}{0.82 G 0.35 w 0 0 m 0 70 l 180 70 l S 0 0 m 180 0 l S 90 0 m 90 -2 l S
0.09 0.35 0.57 RG 0.75 w
[] 0 d 0.9877 0.0000 m 9.8154 0.6427 l 17.1616 2.2054 l 21.8980 3.7449 l 25.9172 3.6509 l 31.2917 6.0477 l 36.4318 6.5796 l S
0.3877 -0.6000 1.2 1.2 re S
9.2154 0.0427 1.2 1.2 re S
16.5616 1.6054 1.2 1.2 re S
21.2980 3.1449 1.2 1.2 re S
25.3172 3.0509 1.2 1.2 re S
30.6917 5.4477 1.2 1.2 re S
35.8318 5.9796 1.2 1.2 re S
[4 2] 0 d 0.1009 0.0000 m 3.1072 0.0000 l 5.6448 0.0000 l 12.9622 0.4867 l 17.4680 2.1667 l 25.3404 2.9872 l 27.9502 4.0624 l 31.2268 4.0402 l 32.8236 4.8045 l 34.4926 6.0351 l 35.1738 5.9182 l 35.7506 6.3521 l 36.0065 6.4821 l 36.2192 6.4441 l 36.3417 6.5959 l 36.3958 6.5861 l 36.4138 6.5829 l 36.4282 6.5802 l 36.4318 6.5796 l S
[1 1.4] 0 d 0.1009 0.0000 m 3.1072 0.0000 l 5.6448 0.0000 l 13.0199 0.4845 l 17.5869 2.1521 l 25.5675 3.2074 l 28.3106 5.3476 l 31.7747 6.5513 l 33.4869 8.1001 l 35.2784 9.6557 l 36.0425 9.9760 l 36.7094 10.4821 l 36.9905 10.7435 l 37.2321 11.1821 l 37.3762 11.4765 l 37.4447 11.7925 l 37.4772 11.7822 l 37.4916 11.7777 l 37.4952 11.7766 l 37.4988 11.7754 l S
[4 1 1 1] 0 d 0.1009 0.0000 m 3.1072 0.0000 l 5.6448 0.0000 l 13.0199 0.4845 l 17.6446 2.1450 l 26.2776 3.3608 l 30.7365 5.5412 l 43.1761 9.0583 l 52.2417 12.0748 l 62.6914 14.7913 l 73.5666 17.1493 l 85.3464 18.5518 l 89.0340 20.3340 l 93.6911 21.2758 l 98.0888 23.0872 l 101.7907 24.1687 l 105.0240 25.9473 l 108.2826 27.4384 l 110.9644 28.5376 l 113.7184 29.3996 l 116.5372 30.2041 l 118.8694 31.2566 l 121.4683 32.4055 l 123.8401 32.8545 l 126.3561 33.4484 l 128.7712 34.4866 l 131.0421 35.0924 l 133.0968 35.1668 l 135.0829 36.0507 l 136.7554 36.5785 l 138.3955 36.9654 l 139.9852 37.4469 l 141.5063 38.0251 l 142.9374 38.5711 l 144.3215 39.1191 l 145.6444 39.5001 l 147.0142 40.1189 l 148.2902 40.4543 l 149.5915 40.9458 l 150.8459 41.6089 l 152.0678 42.0627 l 153.1600 42.5453 l 154.2306 43.0271 l 155.2940 43.5449 l 156.2528 43.9236 l 157.2621 44.1632 l 158.0839 44.4922 l 159.0824 44.8474 l 159.9187 45.2046 l 160.7730 45.7491 l 161.6165 46.1348 l 162.4275 46.4481 l 163.2241 46.6466 l 163.8946 46.9176 l 164.6083 47.1357 l 165.3004 47.6634 l 165.8735 48.1453 l 166.5079 48.4543 l 167.0883 48.9656 l 167.6470 49.1787 l 168.2670 49.5223 l 168.7428 49.8312 l 169.2799 50.1203 l 169.7701 50.3843 l 170.2207 50.5103 l 170.6893 51.0369 l 171.1831 51.1845 l 171.5724 51.3992 l 172.0050 51.7100 l 172.3943 51.9226 l 172.7511 52.3266 l 173.0647 52.4504 l 173.4288 52.6677 l 173.7568 52.8224 l 174.0632 53.0556 l 174.3227 53.2661 l 174.6255 53.3904 l 174.8526 53.5736 l 175.0905 53.6810 l 175.3284 53.9319 l 175.5952 54.1015 l 175.8727 54.1954 l 176.0638 54.3516 l 176.2260 54.4448 l 176.3918 54.6082 l 176.5684 54.7322 l 176.7162 54.9006 l 176.9253 55.0853 l 177.1307 55.2350 l 177.2353 55.3092 l 177.3578 55.4133 l 177.4876 55.4794 l 177.5849 55.5556 l 177.6967 55.6271 l 177.8048 55.7707 l 177.8805 55.8888 l 177.9454 55.8684 l 178.0571 56.0459 l 178.1076 56.1009 l 178.1941 56.1090 l 178.2698 56.1914 l 178.3815 56.4744 l 178.4644 56.5542 l 178.5329 56.6032 l 178.6086 56.6852 l 178.6987 56.9037 l 178.7708 57.0924 l 178.8465 57.1741 l 178.9150 57.2580 l 178.9907 57.3043 l 179.0628 57.3516 l 179.1025 57.5150 l 179.1349 57.5046 l 179.1818 57.4896 l 179.2214 57.5473 l 179.2574 57.6765 l 179.3187 57.6919 l 179.3656 57.7472 l 179.4016 57.7707 l 179.4413 57.7580 l 179.4593 57.7522 l 179.4954 57.8460 l 179.5242 57.9421 l 179.5530 57.9680 l 179.5711 57.9621 l 179.5783 57.9598 l 179.5927 58.0254 l 179.6179 58.1226 l 179.6323 58.1180 l 179.6431 58.1847 l 179.6648 58.2128 l 179.6756 58.2093 l 179.6900 58.2046 l 179.7008 58.2713 l 179.7152 58.2666 l 179.7297 58.2620 l 179.7441 58.2924 l 179.7549 58.2889 l 179.7729 58.3181 l 179.8017 58.3789 l 179.8270 58.4058 l 179.8306 58.4047 l 179.8558 58.4666 l 179.8594 58.5005 l 179.8666 58.4982 l 179.8738 58.4958 l 179.8774 58.4946 l 179.8883 58.4911 l 179.8955 58.5239 l 179.9099 58.5542 l 179.9171 58.6220 l 179.9207 58.6559 l 179.9279 58.6535 l 179.9315 58.6524 l 179.9351 58.6862 l 179.9423 58.7190 l 179.9495 58.7867 l 179.9531 58.7855 l 179.9567 58.7844 l 179.9603 58.7832 l 179.9712 58.7796 l 179.9748 58.7785 l 179.9784 58.8123 l 179.9820 58.8112 l 179.9928 58.8076 l 179.9964 58.8064 l 180.0000 58.8053 l S
[] 0 d 178.3 57.4053 m 181.7 60.2053 l 178.3 60.2053 m 181.7 57.4053 l S
0.71 0.22 0.18 RG 0.75 w
[] 0 d 0.9877 0.0000 m 9.8154 0.6427 l 17.1616 2.2054 l 21.8980 3.7449 l 25.9172 3.8943 l 31.2917 6.4509 l 36.4318 6.7527 l S
0.3877 -0.6000 1.2 1.2 re S
9.2154 0.0427 1.2 1.2 re S
16.5616 1.6054 1.2 1.2 re S
21.2980 3.1449 1.2 1.2 re S
25.3172 3.2943 1.2 1.2 re S
30.6917 5.8509 1.2 1.2 re S
35.8318 6.1527 1.2 1.2 re S
[4 2] 0 d 0.1009 0.0000 m 3.1072 0.0000 l 5.6448 0.0000 l 12.9622 0.0000 l 17.4680 1.0834 l 25.3404 2.9872 l 27.9502 4.2881 l 31.2268 4.6462 l 32.8236 4.9967 l 34.4926 6.2180 l 35.1738 6.2769 l 35.7506 6.7050 l 36.0065 6.6573 l 36.2192 6.6182 l 36.3417 6.7695 l 36.3958 6.7594 l 36.4138 6.7561 l 36.4282 6.7534 l 36.4318 6.7527 l S
[1 1.4] 0 d 0.1009 0.0000 m 3.1072 0.0000 l 5.6448 0.0000 l 13.0199 0.0000 l 17.5869 1.0760 l 25.5675 3.2074 l 28.3106 6.0160 l 31.7747 6.7499 l 33.4869 7.9117 l 35.2784 9.4769 l 36.0425 9.9760 l 36.7094 10.4821 l 36.9905 10.5730 l 37.2321 11.1821 l 37.3762 11.3077 l 37.4447 11.6240 l 37.4772 11.6139 l 37.4916 11.6095 l 37.4952 11.6083 l 37.4988 11.6072 l S
[4 1 1 1] 0 d 0.1009 0.0000 m 3.1072 0.0000 l 5.6448 0.0000 l 13.0199 0.0000 l 17.6446 1.0725 l 26.2776 3.6008 l 30.7365 5.9517 l 43.1761 8.1817 l 52.2417 10.8673 l 62.6914 12.4770 l 73.5666 14.6626 l 85.3464 16.3344 l 89.0340 17.7126 l 93.6911 19.0539 l 98.0888 20.3219 l 101.7907 21.5659 l 105.0240 23.0643 l 108.2826 23.8266 l 110.9644 24.6151 l 113.7184 25.1284 l 116.5372 25.7655 l 118.8694 26.6398 l 121.4683 27.4720 l 123.8401 28.0155 l 126.3561 28.4062 l 128.7712 29.1471 l 131.0421 29.4122 l 133.0968 29.5743 l 135.0829 30.0734 l 136.7554 30.2591 l 138.3955 30.6298 l 139.9852 30.9128 l 141.5063 31.4275 l 142.9374 31.8631 l 144.3215 32.3880 l 145.6444 32.7435 l 147.0142 32.9104 l 148.2902 33.0951 l 149.5915 33.5241 l 150.8459 34.2071 l 152.0678 34.6789 l 153.1600 34.7611 l 154.2306 35.1742 l 155.2940 35.5427 l 156.2528 35.8898 l 157.2621 36.2611 l 158.0839 36.5913 l 159.0824 36.7186 l 159.9187 36.8816 l 160.7730 37.3918 l 161.6165 37.6260 l 162.4275 37.9818 l 163.2241 38.1443 l 163.8946 38.3731 l 164.6083 38.4367 l 165.3004 38.6955 l 165.8735 39.0182 l 166.5079 39.1347 l 167.0883 39.6028 l 167.6470 39.7342 l 168.2670 40.0002 l 168.7428 40.1117 l 169.2799 40.1708 l 169.7701 40.3149 l 170.2207 40.5417 l 170.6893 40.7260 l 171.1831 40.7928 l 171.5724 40.9944 l 172.0050 41.2580 l 172.3943 41.4210 l 172.7511 41.7006 l 173.0647 41.7708 l 173.4288 41.9377 l 173.7568 42.0764 l 174.0632 42.2560 l 174.3227 42.5188 l 174.6255 42.5173 l 174.8526 42.6425 l 175.0905 42.7286 l 175.3284 42.9225 l 175.5952 43.1088 l 175.8727 43.1842 l 176.0638 43.2806 l 176.2260 43.3482 l 176.3918 43.4863 l 176.5684 43.6214 l 176.7162 43.6563 l 176.9253 43.7117 l 177.1307 43.9815 l 177.2353 43.9911 l 177.3578 44.1030 l 177.4876 44.1418 l 177.5849 44.1532 l 177.6967 44.2319 l 177.8048 44.3824 l 177.8805 44.4344 l 177.9454 44.4182 l 178.0571 44.5321 l 178.1076 44.5903 l 178.1941 44.6748 l 178.2698 44.7266 l 178.3815 44.9815 l 178.4644 45.1020 l 178.5329 45.1200 l 178.6086 45.2069 l 178.6987 45.3606 l 178.7708 45.5187 l 178.8465 45.5700 l 178.9150 45.5878 l 178.9907 45.7095 l 179.0628 45.7968 l 179.1025 45.8218 l 179.1349 45.8135 l 179.1818 45.8368 l 179.2214 45.8618 l 179.2574 45.9230 l 179.3187 45.9425 l 179.3656 45.9656 l 179.4016 45.9564 l 179.4413 45.9814 l 179.4593 45.9768 l 179.4954 46.0027 l 179.5242 46.0656 l 179.5530 46.0582 l 179.5711 46.0536 l 179.5783 46.0517 l 179.5927 46.0480 l 179.6179 46.0767 l 179.6323 46.0730 l 179.6431 46.1053 l 179.6648 46.1700 l 179.6756 46.1672 l 179.6900 46.1635 l 179.7008 46.1958 l 179.7152 46.1921 l 179.7297 46.1884 l 179.7441 46.2198 l 179.7549 46.2170 l 179.7729 46.2475 l 179.8017 46.3102 l 179.8270 46.3037 l 179.8306 46.3028 l 179.8558 46.2963 l 179.8594 46.3304 l 179.8666 46.3286 l 179.8738 46.3618 l 179.8774 46.3609 l 179.8883 46.3581 l 179.8955 46.3913 l 179.9099 46.4577 l 179.9171 46.4909 l 179.9207 46.5250 l 179.9279 46.5232 l 179.9315 46.5222 l 179.9351 46.5564 l 179.9423 46.5895 l 179.9495 46.5877 l 179.9531 46.5867 l 179.9567 46.6209 l 179.9603 46.6199 l 179.9712 46.6171 l 179.9748 46.6162 l 179.9784 46.6503 l 179.9820 46.6494 l 179.9928 46.6466 l 179.9964 46.6456 l 180.0000 46.6447 l S
[] 0 d 178.3 45.2447 m 181.7 48.0447 l 178.3 48.0447 m 181.7 45.2447 l S} \hfill
\curvepanel{K4Z1$^*$}{22}{0.82 G 0.35 w 0 0 m 0 70 l 180 70 l S 0 0 m 180 0 l S 90 0 m 90 -2 l S
0.09 0.35 0.57 RG 0.75 w
[] 0 d 85.5332 8.3765 m 106.2659 13.4591 l 114.8628 14.4343 l 115.8020 14.7447 l 116.0566 14.8287 l 116.2320 14.8141 l 116.2405 14.8285 l S
84.9332 7.7765 1.2 1.2 re S
105.6659 12.8591 1.2 1.2 re S
114.2628 13.8343 1.2 1.2 re S
115.2020 14.1447 1.2 1.2 re S
115.4566 14.2287 1.2 1.2 re S
115.6320 14.2141 1.2 1.2 re S
115.6405 14.2285 1.2 1.2 re S
[4 2] 0 d 30.4724 0.0295 m 71.7709 4.3643 l 91.1287 6.2819 l 102.5318 10.2710 l 113.6803 13.4760 l 115.9208 14.6830 l 116.2263 14.7993 l 116.2405 14.8285 l S
[1 1.4] 0 d 30.4724 0.0295 m 71.7709 4.3643 l 92.3649 6.8507 l 107.9802 15.5877 l 130.1047 25.4936 l 140.5516 34.1973 l 145.8246 38.7196 l 146.9420 39.9014 l 146.9590 39.9213 l S
[4 1 1 1] 0 d 30.4724 0.0295 m 71.7709 4.3643 l 92.3649 6.8507 l 107.9802 15.5877 l 130.1047 25.4936 l 140.5516 34.1973 l 146.2970 39.2775 l 150.2489 42.1023 l 153.3861 43.9582 l 155.9038 44.8302 l 158.5233 46.5196 l 162.2546 48.7283 l 166.8147 51.7290 l 180.0000 58.7759 l S
[] 0 d 178.3 57.3759 m 181.7 60.1759 l 178.3 60.1759 m 181.7 57.3759 l S
0.71 0.22 0.18 RG 0.75 w
[] 0 d 85.5332 9.4289 m 106.2659 14.6619 l 114.8628 15.8135 l 115.8020 16.2837 l 116.0566 16.5427 l 116.2320 16.5333 l 116.2405 16.5475 l S
84.9332 8.8289 1.2 1.2 re S
105.6659 14.0619 1.2 1.2 re S
114.2628 15.2135 1.2 1.2 re S
115.2020 15.6837 1.2 1.2 re S
115.4566 15.9427 1.2 1.2 re S
115.6320 15.9333 1.2 1.2 re S
115.6405 15.9475 1.2 1.2 re S
[4 2] 0 d 30.4724 0.0295 m 71.7709 5.0039 l 91.1287 6.7856 l 102.5318 11.4035 l 113.6803 14.9170 l 115.9208 16.3680 l 116.2263 16.5186 l 116.2405 16.5475 l S
[1 1.4] 0 d 30.4724 0.0295 m 71.7709 5.0039 l 92.3649 7.3477 l 107.9802 17.8884 l 130.1047 29.4784 l 140.5516 39.6663 l 145.8246 45.1636 l 146.9420 46.3821 l 146.9590 46.4013 l S
[4 1 1 1] 0 d 30.4724 0.0295 m 71.7709 5.0039 l 92.3649 7.3477 l 107.9802 17.8884 l 130.1047 29.4784 l 140.5516 39.6663 l 146.2970 45.8422 l 150.2489 49.1294 l 153.3861 51.5222 l 155.9038 52.4568 l 158.5233 54.3381 l 162.2546 56.8941 l 166.8147 59.9306 l 180.0000 68.0168 l S
[] 0 d 178.3 66.6168 m 181.7 69.4168 l 178.3 69.4168 m 181.7 66.6168 l S} \par
\par\medskip
Each starred panel uses the corresponding full file after removing the shots used for initial software validation.

\clearpage
\section{Reproducibility}\label{app:repro}
From cached data, \texttt{recalcular\_comparaciones.py} reproduces the masks, timing sums, interior witnesses and Willow grid example in Section~\ref{sec:transfer}. The local class sums and threshold tests use \texttt{mlc\_estable.py}. For Kunlun, outward-rounded XOR convolution bounds each joint syndrome and class mass. At every observed one-round \([[18,4,4]]\) syndrome, the leading class's lower bound exceeds every rival's upper bound. Appendix~\ref{app:quota} uses separate evaluation and validation records. The tables below identify the five external figures and nineteen numerical records.

From the root of the archived software package, generate the matched-model shots with the cached public models (seed \(2026120203\)), then run the ancillary PyMatching script from the extracted submission source.
\begin{verbatim}
python -B -m src.stage5_deployable.control_dem --scratch DIR
python -B path/to/anc/willow_matching.py DIR
\end{verbatim}
Use the same scratch directory and hardware cache for both commands. The script verifies the model, syndrome and logical-outcome hashes before reporting the simulated ratios. The submission source includes its bibliography and builds with three runs of \texttt{pdflatex main.tex}. The archived manuscript and its numerical tables can be checked from the software package root with \verb|python -B verify_all.py --stage 6|.

\begin{table}[!htbp]
\centering\footnotesize\setlength{\tabcolsep}{5pt}
\newcommand{\externalFigNumber}[1]{\ifcase#1\relax
  \or\ref{fig:arch}\or\ref{fig:blind}\or\ref{fig:tail}\or\ref{fig:hw}\or\ref{fig:scale}\fi}
\begin{tabular}{P{\externalFigNumber}l}\toprule \multicolumn{1}{r}{Figure}&SHA-256 of external vector PDF (read both halves consecutively)\\\midrule
1 & \texttt{68ad0f2302f4dd32aa2a66aad41b08f1}\phantom{0}\texttt{1f11050c92c761ce96f69a3cd964db40} \\
2 & \texttt{82783f7f87340e2f7939b7b251e5d94d}\phantom{0}\texttt{53c1e394cad728a63f2e5c555148708c} \\
3 & \texttt{8c5a8ffed704ddfd5cc0702e19cd711b}\phantom{0}\texttt{52d937dcb39022b1d9d915dd98f0d138} \\
4 & \texttt{e68a8902a39cd107a48027fd5f420f4c}\phantom{0}\texttt{8372166344618fb52f7c2077bc26b85d} \\
5 & \texttt{06591481986f4a153a8758b969da6c61}\phantom{0}\texttt{4f36c91922f3bda78e7adfa8eea58de6} \\
\bottomrule\end{tabular}
\caption{SHA-256 hashes of the five external result PDFs.}\end{table}
\begin{table}[!htbp]
\centering\scriptsize\setlength{\tabcolsep}{3pt}\renewcommand{\arraystretch}{1.10}
\begin{tabular}{ll}\toprule Numerical record&SHA-256\\\midrule
Certified exponential, distance five & \texttt{8e2c9073e918869702605f13a01e46fc2c905513258515529c78e74465c331d2} \\
Certified exponential, distance seven & \texttt{b5743997f934a21a1fa7b8a46c442597a5190ab04ab7ff1291fef9c2b1968401} \\
Circuit likelihood ratios & \texttt{4609e86e1a53339caf4bf817ed880ebc95fa99af1374f5950bc2fed177fc9b55} \\
Vector recurrence & \texttt{18775ea758d4d0efcd4f16513e5d7b637c50472f81ddafed7520e81f03df591c} \\
Vector benchmark & \texttt{d02cf2e4e5e4ee12a83e596d8a80d04cae949830ddd63d500ebe55f6915c734a} \\
Circuit distances & \texttt{fb0732594b1a1fe08e0dcdcc9dddd4340c0e4530d44036be94642c5adb8e3cea} \\
Weight-eight distance search & \texttt{344ae4a2e54ee3769859586d8ec76f9f2d2d845b86fc5b45ecc70ac5e5d9a148} \\
Exterior projections & \texttt{118ac9ef0b6d41324862f0c34e0ff6b308a4641540ed95bdfb513400428b7a7d} \\
Heavy residual & \texttt{9b0afe2273ebd6d92436c239e3ab43049f02261813cecdf5c5b83fff817da694} \\
Class minima & \texttt{80e548b75d131cacf58db481bd1f7a61efa0d44d1c53b489626d306d1e3cddba} \\
Final-readout consolidation & \texttt{40314810eda367bc450f9d178255c6c905f8b0b2733dfef9a804a50e25ab7b9c} \\
Temporal hardware analysis & \texttt{92588eeb52ac83820fa8638d39cc51a25deb15bb2d788f6ba65662182e104e38} \\
Paired hardware validation & \texttt{978fd1a2f35b6729a6e11c7749ad0496aa7f0e03c7347c80e035c453c0109058} \\
Bicycle readout catalogue & \texttt{65c90b1041c87239ab53ea05a6c9ec8f97699577380bf71cf1fddc3a875e51e5} \\
Surface weight-five catalogue & \texttt{d2c79c3d077325e2296ec61d62e045cd8da2a0f1308c6c7bd1d335fb6b4c16c1} \\
Three-round surface catalogue & \texttt{36debd6c9805980ef45de85a66852421c9462ed65a5210475f9afadd28a53f23} \\
Blind bicycle triples & \texttt{bf0eaba66f7138958b26332c461887e58a169efa8a77154613fcd6f6b5d98131} \\
Exterior veto & \texttt{33b0901d029b6d0ba3247d6dc66ae4c7bf950e2887cee1bd6f9ce243dee2f342} \\
Surface blind strata & \texttt{2337e257b791c67dbc03274413c37d0a3416f40cd205e315f2dd98c510d63b96} \\
\bottomrule\end{tabular}
\caption{SHA-256 hashes of the nineteen numerical result files.}\end{table}
\clearpage
\begingroup
\fontsize{9.5}{11.2}\selectfont\raggedright\setlength{\bibsep}{1.6pt plus .3pt minus .2pt}

\endgroup
\end{document}